\documentclass[aps,physrev,reprint,amsmath,amssymb,floatfix,longbibliography]{revtex4-2}
\usepackage{graphicx}%

\usepackage{bm}
\usepackage[colorlinks=true,allcolors=black]{hyperref}
\usepackage{stackrel}

\newcommand{\be}{\begin{equation*}}
\newcommand{\ee}{\end{equation*}}
\newcommand{\bea}{\begin{eqnarray}}
\newcommand{\eea}{\end{eqnarray}}
\newcommand{\lb}{\label}

\newcommand{\bI}{{\bf I}}

\usepackage[T1]{fontenc}

\begin{document}



\title{Concentration Fluctuations in Free Diffusion with Buoyancy}

\author{Amir Jafari}
\email{elenceq@jhu.edu}

\affiliation {Department of Applied Mathematics and Statistics, \\
The Johns Hopkins University, Baltimore, MD, USA}

\newcommand{\kb}{k_{\mathrm B}}
\newcommand{\dd}{\mathrm d}
\newcommand{\vct}[1]{\bm{#1}}
\newcommand{\avg}[1]{\left\langle #1\right\rangle}

\begin{abstract}
We extend the nonlinear theory of reversible diffusion in liquids developed by Donev, Fai, and Vanden-Eijnden to include buoyancy and apply it to free diffusion from a planar concentration interface and from a spherical concentration blob. Linearizing the buoyancy term, after eliminating fast velocity modes at high Schmidt number, keeps the correlation equations for concentration fluctuations closed, as in the zero-gravity theory. For the planar interface, gravity leaves the early-time correlations essentially intact and suppresses the giant concentration correlations with spectrum $k^{-4}$ only beyond a crossover time, which we estimate from the condition that the growing diffusive length reaches the gravitational length. For the spherical blob, mass conservation and the motion of the center of mass give a $k^{2}$ spectrum at small wavenumbers, with $k^{-1}$ and $k^{-4}$ ranges at early times and a maximum at wavelengths comparable to the blob radius. The center of mass initially undergoes Brownian motion, crossing over to subdiffusion with a mean-square displacement growing as $t^{1/2}$, and its diffusivity and mobility satisfy an Einstein relation to leading order in weak gravity. Unlike for a planar interface, where gravity eventually takes over, weak buoyancy remains perturbative throughout the evolution of the blob. In both problems, the non-Gaussian concentration fluctuations found recently at zero gravity, which linearized fluctuating hydrodynamics cannot capture, persist under stable buoyancy in the weak-gradient limit. For the planar interface, we estimate the gravitational enhancement of three-point skewness near the interface, whereas for the spherical blob, curvature breaks the reflection symmetry that makes the skewness of tangential equilateral triangles vanish at a planar interface, producing a nonzero skewness whose gravitational correction remains small for the aqueous solutions considered.
\end{abstract}

\maketitle

\section{Introduction}

Diffusion in liquid mixtures is commonly described by the macroscopic diffusion equation with a prescribed diffusivity. For a concentration field \(c(\mathbf{x},t)\), conservation of mass, \(\partial_t c+\nabla\cdot\mathbf{J}=0\), together with Fick's law, \(\mathbf{J}=-D\nabla c\), gives 

\begin{equation}\label{Fick1}\partial_t c =D\nabla^2c,\end{equation}
where \(D\) is the macroscopic mass diffusivity. This description captures the evolution of the mean concentration but neglects fluctuations generated by thermal velocity fluctuations. These become particularly important in non-equilibrium diffusion in liquids, where the Schmidt number \(Sc:=\nu/D\), the ratio of kinematic viscosity \(\nu\) to mass diffusivity \(D\), is generally large.

Systems driven away from thermodynamic equilibrium  exhibit long-range concentration correlations substantially larger than their equilibrium counterparts. These correlations were first investigated theoretically in the context of nonequilibrium steady states with imposed concentration or temperature gradients \cite{kirkpatrick1982fluctuations,ronis1982nonlinear,dorfman1994generic}, and were subsequently observed experimentally, including in the transient process of free diffusion following the preparation of an initially sharp concentration interface \cite{vailati1997giant,vailati1998nonequilibrium,brogioli2000giant}. These giant concentration fluctuations (GCF) can exceed equilibrium fluctuations by orders of magnitude and extend over macroscopic distances. These fluctuations are limited by buoyancy under ordinary gravity~\cite{segre1993fluctuations,segre1993nonequilibrium,VailatiGiglio1996}, whereas in low-gravity conditions they can reach the system size~\cite{VailatiEtAl2011}.

The standard theoretical description of GCFs is based on linearized fluctuating hydrodynamics (FHD) \cite{LandauLifshitz1959, DeZarateSengers2006}, in which the velocity and concentration fields are decomposed into a mean and a fluctuating part; \(c=\overline c+\delta c\) and $\vct v=\overline{\vct v}+\delta \vct v$. The mean concentration obeys Eq.~\eqref{Fick1}, whereas the equation for \(\delta c\) is obtained by linearizing the fluctuating hydrodynamic equations about this evolving mean state. Neglecting equilibrium concentration noise, it can be written as
$$ \partial_t\delta c=-\delta\vct v\!\cdot\!\nabla\overline c+D\nabla^2\delta c,$$
where the nonlinear advection term \(-\delta \vct v\cdot\nabla \delta c\), describing the advection of concentration fluctuations by the thermal velocity fluctuations, has been neglected. For an imposed, spatially uniform and stationary mean concentration gradient \(\nabla\overline c\) parallel to gravity $\mathbf g$, in the high-Schmidt-number limit, linearized FHD predicts the nonequilibrium structure factor $S_{cc}(\mathbf k)=\int e^{-i\mathbf k\cdot\mathbf r}C(\mathbf r)\,d^3r$, where $C(\mathbf r)=\langle\delta c(\mathbf x)\delta c(\mathbf x+\mathbf r)\rangle$:
\begin{equation}\label{eq:structure}
\begin{gathered}
 S_{cc}(\mathbf{k})
 =\frac{k_{\mathrm B}T}{\eta D}|\nabla\overline c|^2
 \frac{1-(\widehat{\mathbf{k}}\cdot\widehat{\nabla\overline c})^2}
 {k^4+k_g^4[1-(\widehat{\mathbf{k}}\cdot\widehat{\nabla\overline c})^2]},
 \\
k_g^4=\frac{\beta\,\mathbf{g}\cdot\nabla\overline c}{\nu D},
\end{gathered}
\end{equation}
where $\mathbf g$ is the gravitational acceleration, $\widehat{\nabla\overline c}=\nabla\overline c/|\nabla\overline c|$, $\rho$ is the reference mass density, \(\eta\) is the shear viscosity and \(\beta:=(1/\rho)(\partial \rho/\partial c)_{P_0,T_0}\) is the solutal expansion coefficient
at background pressure $P_0$ and temperature $T_0$, treated as constant in the Boussinesq approximation. Stable stratification corresponds to $\beta\mathbf g\cdot\nabla\overline c>0$. In the absence of buoyancy effects, the familiar \(k^{-4}\) divergence corresponding to GCFs is recovered. Stable buoyancy suppresses this divergence at wavenumbers smaller than \(k_g\). The corresponding standard derivation is reviewed in Appendix~\ref{app_linear_fhd}. For time-dependent free diffusion, the mean concentration gradient also evolves in time, and the linearized theory predicts the corresponding transient structure factor \cite{vailati1998nonequilibrium}.

Linearized FHD neglects the nonlinear term $\delta{\mathbf v}\cdot\nabla\delta c$, which leads to Gaussian statistics for concentration fluctuations, a prediction challenged by recent work \cite{EyinkJafari2024,Bussolettietal2026}. Moreover, the linearized FHD does not resolve the origin of the macroscopic diffusivity \(D\), treating it simply as a phenomenological transport coefficient. But in fact, its relation to thermal velocity fluctuations is already explicit in the traditional Stokes--Einstein relation, \(D=k_{\mathrm B}T/(6\pi\eta\sigma)\), for a spherical solute molecule of radius \(\sigma\). In particular, the measured diffusivity in a liquid generally differs from the bare collisional diffusivity \(D_0\) predicted by kinetic theory. This distinction motivates a description in which the coupling between concentration and thermal velocity fluctuations is retained rather than linearized. 

Donev, Fai, and Vanden-Eijnden \cite{DonevFaiVandenEijnden2014} (hereafter DFV) developed such a \emph{nonlinear} description by deriving a reduced stochastic model from the fluctuating hydrodynamic equations for an isothermal, incompressible binary fluid mixture at high Schmidt numbers, the regime applicable to most liquids.{} Their central observation was that at large Schmidt numbers the velocity fluctuations relax on a much shorter time scale than the concentration field. Eliminating these rapidly relaxing velocity fluctuations using standard methods in non-equilibrium statistical mechanics and neglecting buoyancy yields a stochastic advection--diffusion equation in which the concentration is advected by a Gaussian velocity field ${\vct w(\mathbf x},t)$ that is white in time (Appendix~\ref{sec:dfv}):
\begin{equation}\label{Kraichnan1}
 \partial_t c=-\vct w\odot\nabla c+D_0\nabla^2c,
\end{equation}
with the Stratonovich product denoted by $\odot$. This is a version of the Kraichnan model of passive-scalar advection, a rare example of a turbulence model admitting an exact closed correlation hierarchy. 

Unlike linearized FHD, the DFV theory retains the advection of concentration fluctuations by thermal velocity fluctuations, represented after mode elimination by $-\vct w\cdot\nabla\delta c$. In the Itô formulation, the thermal contribution to the diffusivity, analogous to eddy diffusivity in turbulence theory, becomes explicit, and for \(D_0=0\) the Stokes--Einstein relation is recovered (Sec.~\ref{sec:dfv-theory}). In the equivalent Stratonovich formulation, this limiting dynamics is pure advection by an incompressible stochastic flow, i.e., a \emph{reversible} diffusion process. Individual realizations are reversible, while the ensemble-averaged concentration obeys the usual Fickian diffusion equation. The elimination of the fast velocity dynamics also makes the reduced model substantially more efficient for numerical simulations than the original fluctuating hydrodynamic equations.

Our previous work established the agreement between the DFV theory and linearized FHD for second-order statistics  \cite{EyinkJafari2022,EyinkJafari2024}, applied the DFV theory to the development of GCFs during free diffusion from planar concentration interfaces \cite{EyinkJafari2024,Bussolettietal2025} and demonstrated the non-Gaussian nature of higher-order concentration correlations in free liquid diffusion \cite{Bussolettietal2026}. However, all these studies neglected gravity because the quadratic buoyancy term, in the final advection-diffusion equation after mode elimination, prevents getting a Kraichnan model with exact closure of correlation functions. Nevertheless, buoyancy is crucial in most applications, as it substantially modifies long-wavelength concentration fluctuations in terrestrial free-diffusion experiments.

The aim of the present work is to incorporate buoyancy into DFV theory and apply the results to two problems of free diffusion: diffusion from a planar concentration interface, which has been studied extensively in experiments \cite{vailati1998nonequilibrium,CroccoloEtAl2007,CastelliniEtAl2023}, and diffusion from an initially spherical concentration blob. The former is an extension of  previous work \cite{Bussolettietal2025} while the latter provides an idealized representation of the spreading of a localized concentration in a quiescent liquid, as in the diffusion of a drop of dye in still water. The mean concentration of such a blob is a classical problem of diffusion and heat conduction \cite{CarslawJaeger,Crank}, with an error-function front at short times and the point-source Gaussian at late times, the latter being also the density of a cloud of independent Brownian particles \cite{Einstein}. The concentration fluctuations around this mean profile are the subject of the present work. A spherical blob presents a more challenging problem since it contains a finite amount of solute, and its mean buoyancy force cannot be balanced by a pressure gradient alone. To our knowledge, no experiments have addressed concentration fluctuations in a diffusing blob, presumably because a planar interface is statistically homogeneous along its plane and thus much easier to probe by light scattering or shadowgraph methods. On the other hand, a blob is inhomogeneous and, because of the unbalanced buoyancy force, drifts and deforms under ordinary gravity unless it is small enough for buoyancy to remain weak (Sec.~\ref{sec:spherical-gravity}). We investigate how the concentration correlations differ from those of a planar interface and whether the diffusion and buoyant drift of the center of mass satisfy an Einstein relation. We also ask whether the non-Gaussian statistics found in zero-gravity free diffusion \cite{Bussolettietal2026} survive in the presence of buoyancy in both planar interface and spherical blob cases.

The remainder of the paper is organized as follows. In Section~\ref{DFV_Theory}, we extend the DFV theory to include buoyancy, recovering the stationary structure factor of linearized FHD in Appendix~\ref{Buoyancy_DFV}. Section~\ref{Eyink-Jafari_Bussoletti} treats planar free diffusion, and Sections~\ref{sec:spherical-blob} and \ref{sec:spherical-gravity} treat spherical free diffusion without and with gravity, respectively. Section~\ref{sec:nongaussian-summary} examines non-Gaussian concentration statistics for both planar and spherical initial concentration profiles.

\section{Reversible Diffusion with Buoyancy}\label{DFV_Theory}

\subsection{DFV Theory}\label{sec:dfv-theory}

Starting from the Landau--Lifshitz FHD equations~\cite{LandauLifshitz1959}, DFV eliminate the rapidly relaxing velocity modes in the limit of large bare Schmidt number $\mathrm{Sc}_0=\nu/D_0$, with dynamic viscosity $\eta=\nu\rho$. In the absence of gravity, the resulting concentration equation is a Kraichnan model with a Gaussian velocity field that is white in time. Here we briefly review the main results of this theory; for a more detailed discussion see Appendix~\ref{sec:dfv}.

For an ideal binary mixture with equal molecular masses $m$, let $c$ denote the mass fraction. The starting FHD equations are
\begin{align}\nonumber
 \rho\left(\partial_t\vct v+\vct v\!\cdot\!\nabla\vct v\right)
 &=-\nabla p+\eta\nabla^2\vct v
   +\beta\rho c {\mathbf g} \\ \nonumber
 &\quad+\sqrt{2\eta\kb T}\,\nabla\!\cdot\!\vct{\mathcal W},
\\\nonumber
 \partial_t c+\vct u\!\cdot\!\nabla c
 &=D_0\nabla^2c
\\\nonumber
 &\quad+\nabla\!\cdot\!\left[
 \sqrt{2mD_0\rho^{-1}c(1-c)}\,\vct W_c
 \right],
\\\label{eq:DFV1}
 \nabla\!\cdot\!\vct v&=0,
\end{align}
with solutal expansion coefficient $\beta$, except for the use of the \emph{bare} diffusivity $D_0$ and the smoothed velocity $\vct u$ of solute molecules of size $\sigma$:
\begin{equation}\label{eq:DFV2}
 \vct u(\vct x,t)
 =\int \vct{\sigma}(\vct x,\vct y)\vct v(\vct y,t)\,\dd^3y
 \equiv \vct{\sigma}\star\vct v,
\end{equation}
where the smoothing kernel $\vct{\sigma}$ suppresses velocity fluctuations at scales smaller than $\sigma$. The inertial advection $\vct v\cdot\nabla\vct v$ is neglected during linearization of momentum equation in a liquid at rest. The white-noise symmetric, traceless tensor field $\boldsymbol{\mathcal W}({\bf x}, t)$ represents 
a thermal fluctuating stress, with mean zero and covariance \cite{LandauLifshitz1959,donev2011enhancement}
\begin{eqnarray}\lb{etav} 
\langle  {\mathcal W}_{ij}({\bf x}, t) {\mathcal W}_{kl}({\bf x'}, t')\rangle&=&(\delta_{ik}\delta_{jl}+\delta_{il}\delta_{jk}-{2\over 3} \delta_{ij}\delta_{kl})\cr 
&&\times \delta^3({\bf x-x'})\delta(t-t'),
\end{eqnarray} 
and ${\mathbf W}_c({\bf x}, t)$ 
is an independent Gaussian white-noise vector field representing a thermal fluctuating mass flux, with zero mean and covariance 
\begin{eqnarray}\nonumber 
&&\left\langle  {W_c}_i({\bf x}, t) {W_c}_j({\bf x'}, t') \right\rangle=\delta_{ij}\delta(t-t')\delta^3({\bf x-x'})\\\lb{etac}
\end{eqnarray}

Neglecting the equilibrium concentration fluctuations, which do not contribute to the renormalized diffusivity, a standard mode elimination procedure at high Schmidt numbers yields the Stratonovich equation 
\begin{equation}\label{eq:main1}
 \partial_t c=-\vct w\,\odot\,\nabla c 
 +D_0\nabla^2c\,
 -\frac{\rho\beta}{\eta}
 \big[(\mathsf G_\sigma\star c)\vct g\big]\!\cdot\!\nabla c,
\end{equation}

with $\mathsf G_\sigma=\boldsymbol\sigma \star\mathsf G$ and advecting thermal velocity field 
\[
\vct w(\mathbf x,t)\,dt
=\sum_\alpha\boldsymbol{\phi}_\alpha(\mathbf x)\,dB_\alpha(t),
\qquad \nabla\cdot\boldsymbol{\phi}_\alpha=0,
\]
where \(B_\alpha\) are independent Brownian motions. The velocity is Gaussian, white in time, and has zero mean and covariance

\[
\left\langle w_i(\mathbf x,t)w_j(\mathbf x',t')\right\rangle
=R_{ij}(\mathbf x,\mathbf x')\delta(t-t'),
\]

with 
$
R_{ij}(\mathbf x,\mathbf x')
=\sum_\alpha\phi_{\alpha i}(\mathbf x)\phi_{\alpha j}(\mathbf x')$  and  $
\mathbf R=(2k_BT/\eta)
\left(\boldsymbol{\sigma}\star\mathsf G\star\boldsymbol{\sigma}^{T}\right)$ in terms of the Oseen tensor $\mathsf G$. Note that a mean velocity would add \(- (\vct\sigma\star\overline{\vct v})\cdot\nabla c\).
Setting $\vct g=0$ recovers Eq.~\eqref{Kraichnan1} as expected; see \cite{DonevFaiVandenEijnden2014,EyinkJafari2022}.

To see the physical content of (\ref{eq:main1}), let us write its corresponding It\^o form:
\begin{equation}\label{eq:dfv-ito-gravity}
 \partial_t c=-\vct w\!\cdot\!\nabla c
 +\nabla\!\cdot(\vct D\nabla c)
 -\frac{\rho\beta}{\eta}
 \big[(\mathsf G_\sigma\star c)\vct g\big]\!\cdot\!\nabla c,
\end{equation}
where
\[
\mathbf D(\mathbf x)=D_0\mathbf I+\mathbf D_{\rm th}(\mathbf x),
\qquad
\mathbf D_{\rm th}(\mathbf x)=\frac12\mathbf R(\mathbf x,\mathbf x).
\]

Thus there is an enhanced, renormalized diffusivity, which results from advection by thermal fluctuations similar to turbulent eddy diffusivity in turbulence theory. For an unbounded homogeneous isotropic liquid, \(\mathbf D=D\mathbf I\), and

\[
D=D_0+D_{\rm th},
\qquad
D_{\rm th}=\frac{k_BT}{6\pi\eta\sigma},
\]
thus the renormalized diffusivity satisfies the Stokes--Einstein relation, even in the limit $D_0=0$, implying that the macroscopic diffusivity arises entirely from advection by thermal velocity fluctuations.

If the buoyancy term $\frac{\rho\beta}{\eta}
 \big[(\mathsf G_\sigma\star c)\vct g\big]\!\cdot\!\nabla c$ is neglected in (\ref{eq:main1}), or equivalently in its Itô form (\ref{eq:dfv-ito-gravity}), the result is a Kraichnan model: the concentration field $c$ satisfies an advection-diffusion equation with a Gaussian advecting velocity $\vct w({\mathbf x},t)$ that is white in time. Thus, all correlation functions for the concentration field $c$ satisfy exact, closed differential equations. The crucial implication is that the quadratic buoyancy term prevents the closure of the correlation equations, as discussed in~\cite{EyinkJafari2022}. This is the main reason why it was neglected by DFV and also in subsequent work~\cite{EyinkJafari2022,EyinkJafari2024,Bussolettietal2025,Bussolettietal2026}. A key idea in the present work is to linearize this term, retaining all contributions except the one quadratic in the fluctuations $\delta c$.

\subsection{DFV Theory with Buoyancy}\label{DFVgravity}

We linearize the buoyancy term $\frac{\rho\beta}{\eta}
 \big[(\mathsf G_\sigma\star c)\vct g\big]\!\cdot\!\nabla c$, in (\ref{eq:main1}) or equivalently (\ref{eq:dfv-ito-gravity}), about the evolving mean concentration while retaining advection by thermal velocity fluctuations; see Appendix~\ref{Buoyancy_DFV} for technical details. Decomposing $c=\overline c+\delta c$, with $\overline c=\avg{c}$ and $\avg{\delta c}=0$, gives
\[
\begin{aligned}
 \big[(\mathsf G_\sigma\star c)\vct g\big]\!\cdot\!\nabla c
 ={}&\big[(\mathsf G_\sigma\star\overline c)\vct g\big]\!\cdot\!\nabla\overline c
 \\
 &+\big[(\mathsf G_\sigma\star\overline c)\vct g\big]\!\cdot\!\nabla\delta c\\
 &+\big[(\mathsf G_\sigma\star\delta c)\vct g\big]\!\cdot\!\nabla\overline c
 \\
 &+\big[(\mathsf G_\sigma\star\delta c)\vct g\big]\!\cdot\!\nabla\delta c.
\end{aligned}
\]
Under the expansion in $\sigma/\ell$ discussed in Appendix~\ref{Buoyancy_DFV}, where $\ell\gg\sigma$ is the length scale under consideration, the last term contributes to the equation for two-point correlation function, in which we are interested here, at relative order $\sigma/\ell$. Neglecting this term and assuming a zero large scale velocity, we obtain
\begin{equation}\label{eq:dfv-mean-gravity}
 \partial_t\overline c
 =\nabla\!\cdot(\vct D\nabla\overline c)
 -\frac{\rho\beta}{\eta}
 \big[(\mathsf G_\sigma\star\overline c)\vct g\big]\!\cdot\!\nabla\overline c,
\end{equation}
 for the mean field and
\begin{equation}\label{eq:dfv-fluctuation-gravity}
\begin{aligned}
 &\partial_t\delta c={}-\vct w\!\cdot\!\nabla\overline c
 -\vct w\!\cdot\!\nabla\delta c
 +\nabla\!\cdot(\vct D\nabla\delta c)\\
 &-\frac{\rho\beta}{\eta}
 \big[(\mathsf G_\sigma\star\overline c)\vct g\big]\!\cdot\!\nabla\delta c
 -\frac{\rho\beta}{\eta}
 \big[(\mathsf G_\sigma\star\delta c)\vct g\big]\!\cdot\!\nabla\overline c,
\end{aligned}
\end{equation}
for the concentration fluctuations. Since Eq.~\eqref{eq:dfv-fluctuation-gravity} is linear in $\delta c$ and $\vct w$ is Gaussian and white in time, once again we get a Kaichnan model thus the equations for the concentration correlations remain closed analogous to the original zero gravity theory.

From Eq.~\eqref{eq:dfv-fluctuation-gravity} we get the closed equation for the two-point correlation function $C(\vct x_1,\vct x_2,t)=\avg{\delta c(\vct x_1,t)\delta c(\vct x_2,t)}$, with $\nabla_a$ acting on $\vct x_a$:

\begin{align}
 \partial_t C={}&D(\nabla_1^2+\nabla_2^2)C
 +R_{ij}(\vct x_1-\vct x_2)
  \partial_{x_1^i}\partial_{x_2^j}C
 \nonumber\\
 &+R_{ij}(\vct x_1-\vct x_2)
  \partial_{x_1^i}\overline c(\vct x_1,t)
  \partial_{x_2^j}\overline c(\vct x_2,t)
 \nonumber\\
 &-\frac{\rho\beta}{\eta}
 \big[(\mathsf G_\sigma\star\overline c)(\vct x_1,t)\vct g\big]\!\cdot\!\nabla_1 C\nonumber\\
& -\frac{\rho\beta}{\eta}
 \big[(\mathsf G_\sigma\star\overline c)(\vct x_2,t)\vct g\big]\!\cdot\!\nabla_2 C
 \nonumber\\
 &-\frac{\rho\beta}{\eta}
 \avg{\big[(\mathsf G_\sigma\star\delta c)(\vct x_1,t)\vct g\big]
       \delta c(\vct x_2,t)}\!\cdot\!\nabla_1\overline c(\vct x_1,t)
 \nonumber\\
 &-\frac{\rho\beta}{\eta}
 \avg{\big[(\mathsf G_\sigma\star\delta c)(\vct x_2,t)\vct g\big]
       \delta c(\vct x_1,t)}\!\cdot\!\nabla_2\overline c(\vct x_2,t),
 \label{eq:dfv-pair-gravity}
\end{align}
which is the main equation to estimate $C$ in different settings in the following sections. 

Higher-order correlations also satisfy closed equations, similar to the zero-gravity case, but we will only need the third-order correlation $C_{123}=\avg{\delta c(\vct x_1,t)\,\delta c(\vct x_2,t)\,\delta c(\vct x_3,t)}$ in Sec.~\ref{sec:nongaussian-summary} to discuss non-Gaussianity. Write $C_{pq}=C(\vct x_p,\vct x_q,t)$ and let
\begin{equation}
 u_i[h](\vct x)=\int\mathcal G_{\sigma,i}(\vct x-\vct y)\,h(\vct y)\,\dd^3y,
 \qquad
 \mathcal G_{\sigma,i}=\frac{\rho\beta}{\eta}\,\mathsf G_{\sigma,ij}\,g_j ,
\end{equation}
be the buoyancy-driven velocity produced by a concentration field $h$. In this notation the two buoyancy terms of Eq.~\eqref{eq:dfv-pair-gravity} are $-\vct u[\overline c](\vct x_a)\cdot\nabla_aC$ and $-\partial_{x_a^i}\overline c(\vct x_a)\int\mathcal G_{\sigma,i}(\vct x_a-\vct y)\,C(\vct y,\vct x_b)\,\dd^3y$, with $b\neq a$. Applying It\^o's product rule to $\delta c_1\delta c_2\delta c_3$ in the same way gives
\begin{align}
 \partial_tC_{123}={}&D\sum_{p=1}^{3}\nabla_p^2C_{123}
 \nonumber\\
 &+\sum_{p<q}R_{ij}(\vct x_p-\vct x_q)\Big[
 \partial_{x_p^i}\partial_{x_q^j}C_{123}
 \nonumber\\
 &\qquad+\partial_{x_p^i}\overline c(\vct x_p,t)\,\partial_{x_q^j}C_{qr}
 +\partial_{x_q^j}\overline c(\vct x_q,t)\,\partial_{x_p^i}C_{pr}\Big]
 \nonumber\\
 &-\sum_{p=1}^{3}\vct u[\overline c](\vct x_p)\cdot\nabla_pC_{123}
 \nonumber\\
 &-\sum_{p=1}^{3}\partial_{x_p^i}\overline c(\vct x_p,t)
 \int\mathcal G_{\sigma,i}(\vct x_p-\vct y)\,
 C_{123}\big|_{\vct x_p\to\vct y}\,\dd^3y
 \nonumber\\
 &+\mathcal Q^{\rm b}_{123},
 \label{eq:dfv-triple-gravity}
\end{align}
where in the second sum $r$ is the index not in the pair $(p,q)$, and $C_{123}|_{\vct x_p\to\vct y}$ is $C_{123}$ with $\vct x_p$ replaced by $\vct y$. The first line is diffusion. The second and third lines are the zero-gravity Kraichnan terms (the six thermal sources and the mixed derivative term). The fourth and fifth lines are advection by the mean buoyancy flow and the linear buoyancy term, as in Eq.~\eqref{eq:dfv-pair-gravity}. The last term $\mathcal Q^{\rm b}_{123}$ comes from the contribution quadratic in $\delta c$, $\big[(\mathsf G_\sigma\star\delta c)\vct g\big]\!\cdot\!\nabla\delta c$, which we dropped in Eq.~\eqref{eq:dfv-fluctuation-gravity}. In the approximation of this section, therefore, $\mathcal Q^{\rm b}_{123}=0$ and Eq.~\eqref{eq:dfv-triple-gravity} is closed: it involves only $\overline c$, $C_{pq}$ and $C_{123}$. For reference, if this term is kept, it is
\begin{eqnarray}\nonumber
 \mathcal Q^{\rm b}_{123}=&&-\sum_{p=1}^{3}\int\mathcal G_{\sigma,i}(\vct x_p-\vct y)
 \partial_{x_p^i}\\
 &&\times\Big[\avg{\delta c(\vct y)\,\delta c_1\delta c_2\delta c_3}
 -C(\vct y,\vct x_p)\,C_{qr}\Big]\dd^3y ,
\end{eqnarray}
where $q,r$ are the two indices other than $p$. It involves a fourth moment, so the hierarchy is no longer closed. Its leading part, obtained by splitting the fourth moment into products of pair correlations and neglecting the connected fourth cumulant, is retained for the skewness in Sec.~\ref{sec:nongaussian-summary} and Appendices~\ref{sec:nongaussian-planar-gravity} and \ref{app:blob-ng-finite-gravity}.

\section{Free diffusion from a planar interface}\label{Eyink-Jafari_Bussoletti}

Before extending the previous analysis of zero-gravity planar free diffusion~\cite{Bussolettietal2025} to include buoyancy, we recall its main results. In Appendix~\ref{sec:bussoletti} we also show that the late-time correlation decay obtained there using numerical data and a self-similarity assumption can be derived analytically, with a numerical factor $0.188$ consistent with their numerical estimate of $0.19$.

Let $\tau$ be the virtual diffusion time (a sharp step allowed to diffuse from time $-\tau$ to $0$), with the interface centered at $z=0$ and take $D_0=0$. The zero-gravity mean profile is
\[
\begin{gathered}
 \overline c(z,t)=\frac{c_0}{2}\left[1+\operatorname{erf}\!\left(
 \frac{z}{2\sqrt{D(t+\tau)}}\right)\right],
 \\
 \partial_z\overline c(0,t)=\frac{c_0}{\sqrt{4\pi D(t+\tau)}}.
\end{gathered}
\]


For a pair centered on the interface, $\vct r=\vct x_1-\vct x_2$, $r=|\vct r|$, and $\theta$ is the angle between $\vct r$ and $\widehat{\vct z}$. For an initially smooth concentration profile of thickness $\sqrt{D\tau}$, the zero-gravity correlation exhibits two regimes \cite{Bussolettietal2025}. At early times,
\[
\begin{gathered}
C(\vct r,t)\simeq
\frac{\kb T}{4\pi\eta}
\frac{t|\nabla\overline c(0,0)|^2}{r}
(1+\cos^2\theta),
\\
Dt\lesssim\sigma^2\ll r^2\ll D\tau,
\end{gathered}
\]
which gives the transient \(k^{-2}\) spectrum (Appendix~\ref{sec:bussoletti}). At later times, for \(\sigma\ll r\ll\sqrt{Dt}\), the correlation takes the quasi-steady form
\[
 C(\vct r,t)\simeq C_{\rm out}(\vct0,t)
 -\frac{3}{16}\sigma|\nabla\overline c(0,t)|^2
 r\left(2+\sin^2\theta\right),
\]
where $C_{\rm out}(\vct0,t)$ is the extrapolation of this expression to $r=0$. The corresponding spectrum scales as \(k^{-4}\). For separations parallel to the interface with \(r\gtrsim\sqrt{Dt}\), the correlation decays as \(1/r\). When \(t\ll\tau\), the range \(\sqrt{Dt}\ll r\ll\sqrt{D(t+\tau)}\) corresponds to a \(k^{-2}\) spectrum. At fixed separation, the correlation eventually decays as \(t^{-1/2}\).

For a sharp initial interface ($\tau=0$), or at late times $t\gg\tau$, the calculation in Appendix~\ref{sec:bussoletti} gives analytically
\[
 C_{\rm out}(\vct0,t)
 \simeq
 \frac{3(4\ln2-1)}{16\sqrt{\pi}}
 \frac{c_0^2\sigma}{\sqrt{2Dt}}
 \simeq0.188\,\frac{c_0^2\sigma}{\sqrt{2Dt}},
\]
in agreement with the numerical value $0.19$ found in the previous study~\cite{Bussolettietal2025}.
\subsection{Gravitational crossover}\label{sec:planar-gravity}
\begin{figure*}[t]
 \centering
 \includegraphics[width=0.9\textwidth]{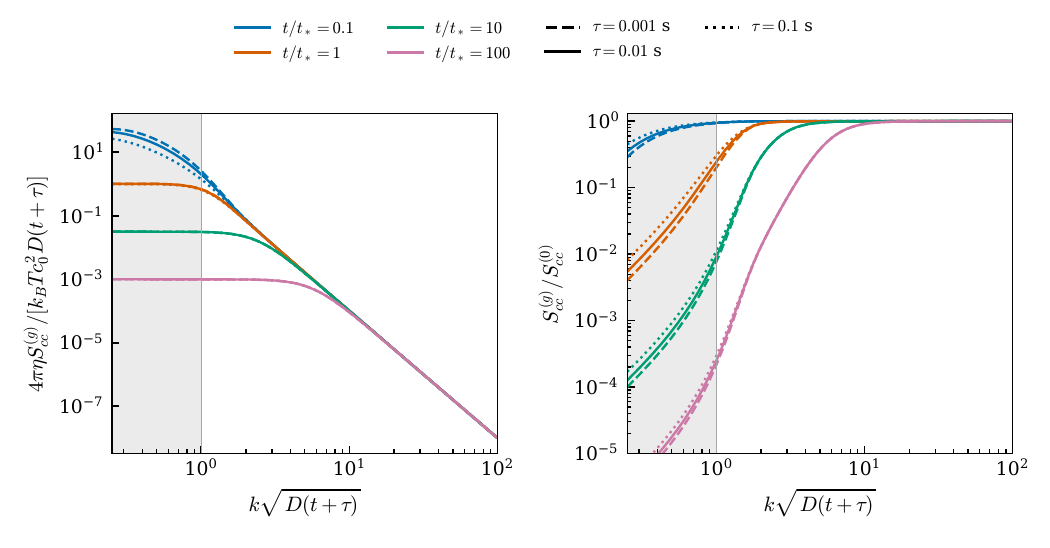}
 \caption{\footnotesize Numerical evaluation of Eq.~\eqref{eq:planar-gravity-spectrum-solution} for horizontal wave vectors. Colors denote elapsed times $t/t_*$ and line styles denote the initial virtual diffusion time $\tau$. Left: normalized spectra with gravity. Right: ratio of spectra with and without gravity. The shaded region, $k\sqrt{D(t+\tau)}\leq1$, lies outside the approximation of a nearly constant mean concentration gradient over the scale $1/k$.}
 \label{fig:planar-gravity}
\end{figure*}
Transient structure factors during free diffusion, including the behavior for $k\ll k_g(t)$, have been calculated within linearized FHD~\cite{vailati1998nonequilibrium}. The crossover from diffusive to buoyancy-dominated relaxation as a function of wavenumber has also been observed experimentally~\cite{CroccoloEtAl2007}. Here we derive the equation for the local structure factor from the DFV theory and estimate when the growing diffusive length reaches the gravitational length, for comparison with the finite blob in Sec.~\ref{sec:spherical-gravity}.

For gravity normal to the interface, i.e., $\mathbf g$ parallel or anti-parallel to $\nabla \overline c$ corresponding to stable and unstable configurations respectively, the mean buoyancy force is hydrostatic, leaving the mean concentration profile unchanged when the buoyancy term is linearized.
For the local structure factor at the mid-plane
\[
 S_{cc}(\vct k,t)=\int e^{-i\vct k\cdot\vct y}
 C(\vct y/2,-\vct y/2,t)\,\dd^3y,
\]
applying the spectral evolution equation derived in Appendix~\ref{Buoyancy_DFV} locally near the mid-plane, where \(k\sigma\ll1\) and \(k\sqrt{D(t+\tau)}\gg1\), gives
\begin{equation}
\begin{aligned}
 \partial_t S_{cc}(\vct k,t)={}&-2D\left[k^2+
 \frac{k_g^4(t)}{k^2}\left(1-\widehat k_z^{\,2}\right)\right]S_{cc}(\vct k,t)\\
 &+\frac{2\kb T}{\eta k^2}
 \left[\partial_z\overline c(0,t)\right]^2
 \left(1-\widehat k_z^{\,2}\right),
\end{aligned}
\label{eq:planar-gravity-spectrum-evolution}
\end{equation}
where \(\widehat k_z=\widehat{\vct k}\cdot\widehat{\vct z}\) and, for stable stratification,
\[
 k_g^4(t)=
 \frac{\beta(\vct g\cdot\widehat{\vct z})\,\partial_z\overline c(0,t)}{\nu D}
 =\frac{\beta(\vct g\cdot\widehat{\vct z})c_0}
 {\nu D\sqrt{4\pi D(t+\tau)}}>0.
\]
with the solution  
\begin{align}
 S_{cc}(\vct k,t)={}&\frac{2\kb T}{\eta k^2}
 \left(1-\widehat k_z^{\,2}\right)
 \int_0^t\!\dd s\,
 \left[\partial_z\overline c(0,s)\right]^2
 \nonumber\\
 &\times\exp\!\Bigl[-2Dk^2(t-s)
 \nonumber\\
 &\qquad-\frac{2D(1-\widehat k_z^{\,2})}{k^2}
 \int_s^t k_g^4(u)\,\dd u\Bigr].
\label{eq:planar-gravity-spectrum-solution}
\end{align}
For $\tau>0$, at sufficiently early times the exponential containing the gravitational wavenumber differs from unity only by
\(O[Dk_g^4(0)t/k^2]\).  The short-time \(t/r\) correlation and the transient \(tk^{-2}\) spectrum are therefore unchanged at leading order.

Comparing the buoyancy and diffusion terms at \(k\sim(Dt)^{-1/2}\) gives
\[
 \frac{k_g^4(t)}{k^4}
 \sim \left[k_g(t)\sqrt{Dt}\right]^4
 =\frac{\beta(\vct g\cdot\widehat{\vct z})c_0D t^2}
 {\nu\sqrt{4\pi D(t+\tau)}}.
\]
which grows as \(t^{3/2}\) for $t\gg\tau$ reaching unity at the crossover time
\[
 t_*=\left[\frac{\sqrt{4\pi}\,\nu}
 {\beta(\vct g\cdot\widehat{\vct z})\,c_0\sqrt{D}}\right]^{2/3},
\]
provided \(t_*\gg\tau\). The gravitational wavenumber decreases as $k_g(t)\propto(t+\tau)^{-1/8}$, so the diffusive length grows faster than the gravitational length. For instance, with \(\nu=10^{-6}\,{\rm m^2/s}\), \(D=5.2\times10^{-10}\,{\rm m^2/s}\), \(|\beta|c_0=10^{-3}\), and \(g=9.81\,{\rm m/s^2}\), this estimate gives \(t_*\approx6.3\) s and a diffusion-layer thickness of about \(57\,\mu{\rm m}\). Similar transport coefficients were used in \cite{EyinkJafari2022}.  This estimates the time at which buoyancy becomes important for fluctuations at the diffusion length. Resolving the crossover quantitatively requires the full inhomogeneous two-point equation, since the local approximation breaks down at \(k\sqrt{D(t+\tau)}=O(1)\).   

For \(t\gg t_*\), the gravitational wavenumber \(k_g(t)\) is larger than \((Dt)^{-1/2}\), so the range \((Dt)^{-1/2}\ll k\ll k_g(t)\) lies inside the validity range of Eq.~\eqref{eq:planar-gravity-spectrum-evolution}.  On these scales, gravitational relaxation is much faster than the evolution of the mean gradient, hence Eq.~\eqref{eq:planar-gravity-spectrum-solution} takes the quasi-steady form
\[
 S_{cc}(\vct k,t)\simeq
 \frac{\kb T}{\eta D}
 \left[\partial_z\overline c(0,t)\right]^2
 \frac{1-\widehat k_z^{\,2}}
 {k^4+k_g^4(t)\left(1-\widehat k_z^{\,2}\right)}.
\]
For wavevectors that are not nearly vertical, therefore, the gravitational term dominates the denominator and the spectrum becomes independent of $k$:
\[
 S_{cc}\simeq
 \frac{\kb T\,\partial_z\overline c(0,t)}{\rho\beta(\vct g\cdot\widehat{\vct z})}
 =\frac{\kb T\,c_0}
 {\rho\beta(\vct g\cdot\widehat{\vct z})\sqrt{4\pi D(t+\tau)}}.
\]
In the range $(Dt)^{-1/2}\ll k\ll k_g(t)$, for wavevectors that are not nearly vertical, the structure factor (Appendix~\ref{app_linear_fhd}) decays as \((t+\tau)^{-1/2}\), with \(k_g^{-1}(t)\) setting the characteristic cutoff length.
Figure~\ref{fig:planar-gravity} shows the time-dependent spectra and their suppression by gravity for $\tau=10^{-3},10^{-2},10^{-1}\,\mathrm{s}$.

\section{Diffusion of a spherical blob without gravity}
\label{sec:spherical-blob}

Let us now consider free diffusion from a spherical concentration blob of initial radius $a$, initially neglecting gravity. Following the previous work~\cite{Bussolettietal2025}, in which an initially sharp interface was smoothed by introducing a virtual time $\tau$, we replace the sharp boundary of the blob by an error-function concentration profile with a layer of thickness $\sqrt{D\tau}$,
\begin{equation}
 \overline c(r,0)
 =\frac{c_0}{2}\operatorname{erfc}\!\left(
 \frac{r-a}{2\sqrt{D\tau}}\right),
 \qquad
 C(\vct x_1,\vct x_2,0)=0.
 \label{eq:sphere-initial}
\end{equation}
For $\sqrt{D\tau}\ll a$, the mass fraction is approximately $c_0$ inside $r<a$ and zero outside, except within the diffusion layer, with $0\leq c_0\leq1$.  All results below that use the Oseen tensor assume an effectively unbounded liquid, so if $L$ is the container size, we require
$
 a\ll L,
 \quad
 \sqrt{D(t+\tau)}\ll L,
$
and the separations and wavelengths to which the Oseen formulas are applied must also remain small compared with $L$.  Otherwise the free-space Oseen tensor and the associated diffusion renormalization must be replaced by their confinement-dependent forms.

\subsection{Two-point correlation}\label{sec:sphere-additive}

Spherical symmetry is preserved by the zero-gravity mean equation, therefore, $\overline c=\overline c(r,t)$ and
\begin{equation*}
 \partial_t\overline c
 =D\left(\partial_r^2\overline c+\frac{2}{r}\partial_r\overline c\right),
 \qquad \partial_r\overline c(0,t)=0\quad(t>0).
\end{equation*}
For $r>0$ the exact mean is
\begin{equation}
\begin{split}
 \overline c(r,t)
 ={}&\frac{1}{r\sqrt{4\pi Dt}}
 \int_0^\infty r'\overline c(r',0)
 \\
 &\times\left[
 e^{-(r-r')^2/(4Dt)}-e^{-(r+r')^2/(4Dt)}
 \right]\,\dd r',
\end{split}
 \label{eq:sphere-mean-exact}
\end{equation}
with the value at $r=0$ obtained by taking the regular limit.  This expression, obtained from the three-dimensional heat kernel using spherical symmetry, will be used in the correlation source.

While the diffusive layer remains thin compared with the radius,
$\sqrt{D(t+\tau)}\ll a$, the planar approximation near $r=a$ is valid to leading order in $\sqrt{D(t+\tau)}/a$:
\begin{align*}
 \overline c(r,t)&=\frac{c_0}{2}\operatorname{erfc}\!\left(
 \frac{r-a}{2\sqrt{D(t+\tau)}}\right)\\
 &+O\!\left(c_0\frac{\sqrt{D(t+\tau)}}{a}\right),\\
 \partial_r\overline c(r,t)&\simeq
 -\frac{c_0}{2\sqrt{\pi D(t+\tau)}}
 \exp\!\left[-\frac{(r-a)^2}{4D(t+\tau)}\right].
\end{align*}
Thus we recover the planar error-function profile locally. At times $t\gg a^2/D$, the original boundary is no longer distinguishable.  If
\[
 M=4\pi\int_0^\infty r^2\overline c(r,0)\,\dd r
\]
is the total amount of solute, then
\begin{equation*}
 \overline c(r,t)\simeq
 \frac{M}{(4\pi Dt)^{3/2}}
 \exp\!\left(-\frac{r^2}{4Dt}\right).
\end{equation*}
The finite amount of solute changes the spectrum at small wavenumbers.

With $D_0=0$, the diagonal part of the thermal-velocity covariance gives the Stokes--Einstein diffusivity $D$. The zero-gravity correlation obeys Eq.~\eqref{eq:dfv-pair-gravity} with $\vct g=0$. The covariance is regularized at separations of order $\sigma$. Let $r_1=|\vct x_1|$, $r_2=|\vct x_2|$, and denote by $\theta$ the angle between $\vct x_1$ and $\vct x_2$, so that
\[
 r_{12}=|\vct x_1-\vct x_2|
 =\left(r_1^2+r_2^2-2r_1r_2\cos\theta\right)^{1/2}.
\]
Spherical symmetry implies that $C$ depends only on $r_1$, $r_2$, $\theta$, and $t$.  In these variables the ordinary diffusion term is
\[
\begin{aligned}
 (\nabla_1^2+\nabla_2^2)C
 ={}&\partial_{r_1}^2C+\frac{2}{r_1}\partial_{r_1}C
 \\
  &+\partial_{r_2}^2C+\frac{2}{r_2}\partial_{r_2}C
 \\
  &+\left(\frac{1}{r_1^2}+\frac{1}{r_2^2}\right)
   \frac{1}{\sin\theta}\partial_\theta
   \left(\sin\theta\,\partial_\theta C\right).
\end{aligned}
\]
For $r_{12}\gg\sigma$, insertion of the Oseen covariance into the thermal source (second line) of Eq.~\eqref{eq:dfv-pair-gravity} gives
\begin{equation*}
\begin{split}
 &\frac{\kb T}{4\pi\eta r_{12}}
 \partial_{r_1}\overline c(r_1,t)
 \partial_{r_2}\overline c(r_2,t)
 \\
 &\times\left[
 \cos\theta+
 \frac{(r_1-r_2\cos\theta)(r_1\cos\theta-r_2)}{r_{12}^2}
 \right].
\end{split}
\end{equation*}
For two nearby points on the same part of the boundary, the square bracket reduces to $1+\cos^2\alpha$, where $\alpha$ is the angle between their separation and the local radial direction.  The planar source is recovered locally.  For points on opposite sides of the blob, $\partial_r\overline c$ has the same sign at both points, but the radial unit vectors, and hence the gradient vectors, are antiparallel.  The square bracket can then be negative, with the sign change due to the spherical geometry. Note that equations~\eqref{eq:sphere-mean-exact} and \eqref{eq:dfv-pair-gravity} with $\vct g=0$, together with the regularized covariance, are the complete zero-gravity problem.  For a direct numerical solution one may expand
\[
 C(r_1,r_2,\theta,t)
 =\sum_{\ell\geq0}C_\ell(r_1,r_2,t)P_\ell(\cos\theta),
\]
which reduces the angular dependence to coupled radial equations.

To leading order in $\sigma/r_{12}$ (Sec.~\ref{DFVgravity}), the fluctuation equation reduces to
\[
 \partial_t\delta c
 =D\nabla^2\delta c-\vct w\!\cdot\!\nabla\overline c.
\]
The corresponding Duhamel solution is
\begin{align}
 C(\vct x_1,\vct x_2,t)&\simeq{}
 \int_0^t\!\dd u\int\!\dd^3y_1\dd^3y_2\,
 \nonumber\\
 &\times\frac{\exp\!\left[-\frac{|\vct x_1-\vct y_1|^2+|\vct x_2-\vct y_2|^2}
 {4D(t-u)}\right]}
 {[4\pi D(t-u)]^3}
 \nonumber\\
 &\times R_{ij}(\vct y_1-\vct y_2)
 \partial_{y_1^i}\overline c(\vct y_1,u)
 \partial_{y_2^j}\overline c(\vct y_2,u).
 \label{eq:sphere-duhamel}
\end{align}
This representation uses the exact spherical mean without assuming self-similarity.

\subsubsection{Regime $\sqrt{D(t+\tau)}\ll a$}
The short-time approximation used in the previous work~\cite{Bussolettietal2025} is obtained by also neglecting diffusion of $C$. The diffusion distance $\sqrt{Dt}$ must then be small compared with every scale on which the source varies.  Thus, in addition to $Dt\ll r_{12}^2$, we require $t\ll\tau$ for the initially smooth concentration profile.  The stronger conditions used in the planar calculation, $Dt\lesssim\sigma^2\ll r_{12}^2\ll D\tau$, are sufficient.  In this regime,
\begin{align}
 C(\vct x_1,&\vct x_2,t)\simeq{}
 \frac{\kb T}{4\pi\eta r_{12}}
 \nonumber\\
 &\times\left[
 \cos\theta+
 \frac{(r_1-r_2\cos\theta)(r_1\cos\theta-r_2)}{r_{12}^2}
 \right]
 \nonumber\\
 &\times\int_0^t
 \partial_{r_1}\overline c(r_1,u)
 \partial_{r_2}\overline c(r_2,u)\,\dd u.
 \label{eq:sphere-source-integral}
\end{align}
To first order in $t/\tau$, the gradients may be evaluated at $u=0$, giving
\begin{align*}
 C(\vct x_1&,\vct x_2,t)\simeq{}
 \frac{3c_0^2\sigma}{8\pi r_{12}}\frac{t}{\tau}
 \exp\!\left[-\frac{(r_1-a)^2+(r_2-a)^2}{4D\tau}\right]
 \\
 &\times\left[
 \cos\theta+
 \frac{(r_1-r_2\cos\theta)(r_1\cos\theta-r_2)}{r_{12}^2}
 \right].
\end{align*}
For $|r_1-a|,|r_2-a|\ll\sqrt{D\tau}$ and a tangential separation $r_{12}\ll a$, the Gaussian factor and the square bracket both tend to one.  Equation~\eqref{eq:sphere-source-integral} then gives, to first order,
\begin{equation}
 C(\vct x_1,\vct x_2,t)
 \simeq\frac{3c_0^2\sigma}{8\pi r_{12}}\frac{t}{\tau},
 \qquad t\ll\tau.
 \label{eq:sphere-tangential-short}
\end{equation}

For $t$ comparable with or larger than $\tau$, diffusion in Eq.~\eqref{eq:sphere-duhamel} must be retained.  When $\sqrt{D(t+\tau)}\ll r_{12}$, the Oseen tensor varies negligibly over the heat kernels.  The Cartesian gradient commutes with the heat semigroup, so the two convolutions carry the mean gradients from time $u$ to time $t$, and the remaining time integral gives a factor $t$:
\begin{align*}
 C&(\vct x_1,\vct x_2,t)\simeq{}
 \frac{\kb Tt}{4\pi\eta r_{12}}
 \partial_{r_1}\overline c(r_1,t)
 \partial_{r_2}\overline c(r_2,t)
 \\
 &\times\left[
 \cos\theta+
 \frac{(r_1-r_2\cos\theta)(r_1\cos\theta-r_2)}{r_{12}^2}
 \right]
 \\
 &\qquad\qquad\simeq{}
 \frac{3c_0^2\sigma}{8\pi r_{12}}\frac{t}{t+\tau}
 \\
 &\times\exp\!\left[-\frac{(r_1-a)^2+(r_2-a)^2}{4D(t+\tau)}\right]
 \\
 &\times\left[
 \cos\theta+
 \frac{(r_1-r_2\cos\theta)(r_1\cos\theta-r_2)}{r_{12}^2}
 \right],
\end{align*}
where the second approximation uses the form of the mean gradient for $\sqrt{D(t+\tau)}\ll a$.  For $|r_1-a|,|r_2-a|\ll\sqrt{D(t+\tau)}$ and a tangential separation with $\sqrt{D(t+\tau)}\ll r_{12}\ll a$, this becomes
\[
 C(\vct x_1,\vct x_2,t)
 \simeq\frac{3c_0^2\sigma}{8\pi r_{12}}\frac{t}{t+\tau}.
\]
For $t\ll\tau$, we recover Eq.~\eqref{eq:sphere-tangential-short}. For $\tau\ll t\ll r_{12}^2/D$ and $r_{12}\ll a$, the correlation approaches $3c_0^2\sigma/(8\pi r_{12})$ and remains finite when $\tau\to0$.  Since $3/(8\pi)=0.119$, this gives $C/c_0^2\simeq0.12\sigma/r_{12}$, the large-separation tail found in the planar Monte Carlo calculation of~\cite{Bussolettietal2025}.

For $\sigma\ll r_{12}\ll\sqrt{Dt}$ and $r_{12}\ll a$, the correlation takes the local quasi-steady form since the mean gradient varies little over the separation.  If $\vct x=(\vct x_1+\vct x_2)/2$ and $\alpha$ is the angle between $\vct x_1-\vct x_2$ and the radial direction at $\vct x$, then
\begin{equation*}
\begin{split}
 C(\vct x_1,\vct x_2,t)
 &\simeq{} C_{\rm out}(\vct x,t)
 \\
 &-\frac{3}{16}\sigma
 \left[\partial_r\overline c(|\vct x|,t)\right]^2
 r_{12}\left(2+\sin^2\alpha\right).
\end{split}
\end{equation*}
Here $C_{\rm out}(\vct x,t)$ is obtained by extrapolating the solution valid for $r_{12}\gg\sigma$ to $r_{12}=0$. It differs from $\avg{(\delta c)^2}$.  The quasi-steady equation determines the term proportional to $r_{12}$.  Equation~\eqref{eq:sphere-duhamel} determines $C_{\rm out}$ from $\nabla\overline c(\vct x,u)$ for $0\leq u\leq t$, and it is independent of the regularization at separations of order $\sigma$ to leading order in $\sigma/r_{12}$.

Since we set $D_0=0$, all one-point moments obey Fick's equation, and for the deterministic initial profile in Eq.~\eqref{eq:sphere-initial},
$$
\begin{gathered}
 \avg{c(\vct x,t)^2}
 =\int\frac{\exp[-|\vct x-\vct y|^2/(4Dt)]}{(4\pi Dt)^{3/2}}
 [\overline c(|\vct y|,0)]^2\,\dd^3y,
 \\
 \avg{\delta c(\vct x,t)^2}=\avg{c(\vct x,t)^2}-\overline c(\vct x,t)^2.
\end{gathered}
$$
For a spherical blob with  sharp boundary, $\tau=0$, this reduces to $\avg{\delta c^2}=\overline c(c_0-\overline c)$.  The exact correlation must therefore connect $\avg{(\delta c)^2}$ to the correlation obtained for $r_{12}\gg\sigma$, through a region of separations of order $\sigma$ where the regularized velocity covariance is required.

\subsubsection{Regime $t\gg a^2/D$}

At late times, the leading contribution to Eq.~\eqref{eq:sphere-duhamel}
is obtained by using the Gaussian mean concentration given above, i.e.,
replacing the initial mean by $M\delta^3(\vct x)$. The product of the
heat kernel in Eq.~\eqref{eq:sphere-duhamel} and the Gaussian mean at
time $u$, divided by the mean at time $t$, is a Gaussian in $\vct y_p$
with mean $(u/t)\vct x_p$ and covariance $2Du(1-u/t)\vct I$.
Integration by parts using $\partial_i R_{ij}=0$ then gives
\begin{align*}
 C(\vct x_1,\vct x_2,t)&\simeq H_{ij}(\vct r,t)
 \partial_{x_1^i}\overline c(\vct x_1,t)
 \partial_{x_2^j}\overline c(\vct x_2,t),\\
 H_{ij}(\vct r,t)&=\int_0^t
 \left[e^{2Du(1-u/t)\nabla^2}R_{ij}\right]
 \left(\frac{u}{t}\vct r\right)\dd u,
\end{align*}
where $\vct r=\vct x_1-\vct x_2$ and $r=|\vct r|$.
With the Oseen covariance, extrapolation of this expression to $r=0$
gives
\[
 C_{\rm out}(\vct x,t)\simeq
 \sqrt{2\pi}\,\sigma\sqrt{Dt}\,
 |\nabla\overline c(\vct x,t)|^2.
\]

To compare with the structure factor of the spherical blob,
we integrate the correlation over the midpoint,
\[
 C_{\rm blob}(r,t)=
 \int C\left(\vct x+\frac{\vct r}{2},
              \vct x-\frac{\vct r}{2},t\right)\dd^3x.
\]
By spherical symmetry, the inverse Fourier transform of the
structure factor defined in Sec.~\ref{sec:sphere-structure} is
\[
 C_{\rm blob}(r,t)=\frac{1}{2\pi^2r}
 \int_0^\infty k\sin(kr)S_{cc}^{\rm blob}(k,t)\,\dd k.
\]
Writing $z=r/\sqrt{8Dt}$ and
\[
 F(z)=2\sqrt{\pi}\int_0^z e^{s^2}\operatorname{erfc}(s)\,\dd s,
\]
the trace of $H_{ij}$ is $\kb Tt F(z)/(\pi\eta r)$; its longitudinal
component follows from $\partial_i H_{ij}=0$. Integration of the
product of the two Gaussian concentration gradients over $\vct x$
gives
\begin{align*}
 C_{\rm blob}(r,t)&\simeq
 \frac{3M^2\sigma e^{-z^2}}{2r(8\pi Dt)^{3/2}}
 \\
 &\times\left[
 \left(\frac12-z^2\right)F(z)
 +\sqrt{\pi}ze^{z^2}\operatorname{erfc}(z)+z^2
 \right].
\end{align*}
For $\sigma\ll r\ll\sqrt{Dt}$, this becomes
\[
 C_{\rm blob}(r,t)\simeq
 \frac{3M^2\sigma}{64\pi(Dt)^2}
 \left[1-\frac{r}{2\sqrt{2\pi Dt}}
 +O\left(\frac{r^2}{Dt}\right)\right].
\]
The constant term is the extrapolated value and the linear term in $r$
gives the $k^{-4}$ spectrum in Eq.~\eqref{eq:sphere-late-spectrum},
using the three-dimensional Fourier transform of $r$, $-8\pi/k^4$
for $k\ne0$.
Furthermore,
\begin{align*}
 \int C_{\rm blob}(r,t)\,\dd^3r&=0,\\
 \int r^2 C_{\rm blob}(r,t)\,\dd^3r&\simeq
 -12\sqrt{\frac{2}{\pi}}M^2\sigma\sqrt{Dt}.
\end{align*}
The first equality follows from mass conservation, and the second
gives the coefficient of $k^2$ in Eq.~\eqref{eq:sphere-late-spectrum}
as $-\frac16\int r^2 C_{\rm blob}(r,t)\,\dd^3r$.

\subsection{Structure factor}\label{sec:sphere-structure}

In the planar problem considered before~\cite{Bussolettietal2025}, there is translational invariance along the interface but for a finite spherical blob, the Fourier transform with respect to the separation must retain the midpoint $\vct x$.  Let us define
\begin{equation*}
 S_{cc}(\vct x,\vct k,t)
 =\int e^{-i\vct k\cdot\vct y}
 C\!\left(\vct x+\frac{\vct y}{2},
          \vct x-\frac{\vct y}{2},t\right)\dd^3y.
\end{equation*}
For wavelengths long compared with $\sigma$ but short compared with both $a$ and $\sqrt{D(t+\tau)}$, Eq.~\eqref{eq:sphere-duhamel} gives
\begin{equation}
\begin{split}
 S_{cc}(\vct x,\vct k,t)
 \simeq{}&
 \frac{2\kb T}{\eta}\,
 \frac{1-(\widehat{\vct k}\!\cdot\!\widehat{\vct x})^2}{k^2}
 \\
 &\times\int_0^t e^{-2Dk^2(t-u)}
 \left[\partial_r\overline c(|\vct x|,u)\right]^2\dd u.
\end{split}
 \label{eq:sphere-local-spectrum}
\end{equation}
For $t\ll\tau$, $Dk^2t\ll1$, and $Dk^2\tau\gg1$, the mean gradient is nearly constant while the wavelength is still short compared with the shell thickness.  One then obtains the transient position-dependent spectrum
\[
 S_{cc}\simeq
 \frac{2\kb T}{\eta}\,t
 \left[\partial_r\overline c(|\vct x|,0)\right]^2
 \frac{1-(\widehat{\vct k}\!\cdot\!\widehat{\vct x})^2}{k^2}.
\]
When $Dk^2t\gg1$ and $1/(Dk^2)$ is short compared with the evolution time of the mean gradient, the time integral is local in time and
\begin{equation*}
 S_{cc}(\vct x,\vct k,t)
 \simeq
 \frac{\kb T}{\eta D}
 \left[\partial_r\overline c(|\vct x|,t)\right]^2
 \frac{1-(\widehat{\vct k}\!\cdot\!\widehat{\vct x})^2}{k^4}.
\end{equation*}
Equation~\eqref{eq:sphere-local-spectrum} requires $k\gg[D(t+\tau)]^{-1/2}$, and the $k^{-4}$ limit also requires $k\gg(Dt)^{-1/2}$.  These local formulas do not describe the $1/r$ correlation along the interface at separations larger than the diffusion-layer thickness. For the entire spherical blob, we obtain the contribution of these correlations to the spectrum below. The structure factor of the entire blob is
\[
\begin{aligned}
 S_{cc}^{\rm blob}(k,t)
 &=\left\langle\left|
 \int e^{-i\vct k\cdot\vct x}\delta c(\vct x,t)\,\dd^3x
 \right|^2\right\rangle
 \\
 &=\int S_{cc}(\vct x,\vct k,t)\,\dd^3x
 \\
 &=4\pi\int_0^\infty r^2 C_{\rm blob}(r,t)
 \frac{\sin(kr)}{kr}\,\dd r,
\end{aligned}
\]
and depends only on $k=|\vct k|$.  Let
\[
 \widehat{\overline c}(p,0)
 =4\pi\int_0^\infty r^2\overline c(r,0)
 \frac{\sin(pr)}{pr}\,\dd r.
\]
To obtain the spectrum, Fourier-transform Eq.~\eqref{eq:sphere-duhamel}, use
$\widehat{\overline c}(p,u)=\widehat{\overline c}(p,0)e^{-Dp^2u}$, perform the time integral, and then integrate over the angle between the two wave vectors.  This gives the one-dimensional quadrature
\begin{eqnarray}\nonumber
 &&S_{cc}^{\rm blob}(k,t) \simeq{}\frac{\kb T}{8\pi^2\eta D}\\\nonumber
&\times&
 \int_0^\infty p^2\,\dd p
 \left[
 \frac{k^2+p^2}{kp}\ln\left|\frac{k+p}{k-p}\right|-2
 \right]
 \\\label{eq:sphere-global-spectrum}
 &\times&
 \left|\widehat{\overline c}(p,0)\right|^2
 \frac{e^{-2Dk^2t}-e^{-2Dp^2t}}{p^2-k^2}.
\end{eqnarray}
At $p=k$, the last quotient has the finite limit $2Dt\,e^{-2Dk^2t}$, leaving only an integrable logarithmic singularity in the angular factor. We obtain the asymptotic forms of Eq.~\eqref{eq:sphere-global-spectrum} in different ranges of $k$. The regularized velocity covariance must replace the Oseen form when $k$ or $p$ approaches $\sigma^{-1}$.

The finite blob has a constraint imposed by mass conservation in contrast to infinite planar interface and in every realization, $
 \widehat{\delta c}(\vct 0,t)=0$. Expanding about $k=0$ then yields
$$
 \widehat{\delta c}(\vct k,t)=-i\vct k\cdot\vct P+O(k^2),
 \qquad
 \vct P=\int\vct x\,\delta c(\vct x,t)\,\dd^3x.
$$
Consequently, under isotropy and sufficient moment integrability for the expansion,
$$
 S_{cc}^{\rm blob}(k,t)=\frac{k^2}{3}\avg{|\vct P|^2}+O(k^4).
$$
Mass conservation eliminates the zero-wave-number mode, while random motion of the center of mass produces a nonzero dipole variance and hence a spectrum proportional to $k^2$ at small wavenumbers. This mechanism differs from the $k^2$ spectrum of nonequilibrium temperature fluctuations arising from rigid boundaries~\cite{zarate2002boundary}. In a finite container, the coefficient of $k^2$ depends on the Oseen tensor satisfying the boundary conditions.

\subsubsection{Regime $\sqrt{D(t+\tau)}\ll a$}

While the diffusion layer is thin, $\sqrt{D(t+\tau)}\ll a$, Eq.~\eqref{eq:sphere-global-spectrum} reduces to three simple ranges:
\begin{widetext}
\begin{equation}
 S_{cc}^{\rm blob}(k,t)\simeq
 \begin{cases}
 2M^2D_{\rm HR}\,t\,k^2,
 & ka\ll1,\\[2mm]
 \pi^2\dfrac{\kb T}{\eta}\,c_0^2a^2\,\dfrac{t}{k},
 & 1\ll ka,\quad k\sqrt{D(t+\tau)}\ll1,\\[3mm]
 \dfrac{8\pi a^2}{3}\,\dfrac{\kb T}{\eta D}\,
 \dfrac{c_0^2}{\sqrt{8\pi D(t+\tau)}\,k^4},
 & k\sqrt{Dt}\gg1,\quad k\sqrt{D(t+\tau)}\gg1,\quad k\sigma\ll1,
 \end{cases}
 \label{eq:sphere-thin-shell-spectrum}
\end{equation}
\end{widetext}
where $
 D_{\rm HR}=\frac{\kb T}{5\pi\eta a}$. At small wavenumbers, $ka\ll1$, the spectrum is determined by the random motion of the center of mass of the blob.  Multiplying the leading linearized equation for $\delta c$ by $\vct x$ and integrating over space shows that the fluctuation dipole $\vct P$ changes only through the thermal velocity averaged over the blob, $\dd\vct P/\dd t=\int\overline c\,\vct w\,\dd^3x$; the diffusion term drops out.  The variance of $\vct P$ therefore grows linearly in time,
\[
\begin{gathered}
 \frac{\dd}{\dd t}\avg{|\vct P|^2}
 =\int\!\!\int\overline c(\vct x)\,\overline c(\vct y)\,
 {\rm tr}\,\vct R(\vct x-\vct y)\,\dd^3x\,\dd^3y,
 \\
 {\rm tr}\,\vct R(\vct r)=\frac{\kb T}{\pi\eta r}.
\end{gathered}
\]
For a nearly uniform sphere the double integral of $1/|\vct x-\vct y|$ over the blob equals $(32\pi^2/15)a^5$, which gives $\avg{|\vct P|^2}=6M^2D_{\rm HR}t$ and hence the first line.  The center of mass $\vct P/M$ diffuses with coefficient $D_{\rm HR}$.  This is the Stokes--Einstein diffusivity of a spherical drop of radius $a$ whose viscosity equals that of the surrounding liquid; for such a drop the Hadamard--Rybczynski mobility is $1/(5\pi\eta a)$ instead of the rigid-sphere value $1/(6\pi\eta a)$.

At intermediate wavenumbers, the wavelength is short compared with the radius but long compared with the layer thickness, so the shell looks like a thin sheet.  For two points of the sheet separated by more than the layer thickness, Sec.~\ref{sec:sphere-additive} gives $C\simeq t\,R_{ij}\,\partial_i\overline c\,\partial_j\overline c$.  The gradients point along the local normal $\widehat{\vct x}$, and for a separation $r$ along the sheet the Oseen form gives $R_{ij}\widehat x_i\widehat x_j=\kb T/(4\pi\eta r)$.  Integrating across the thickness at each point replaces each gradient by $c_0$, exactly, independent of the shape of the layer.  After this integration, the correlation between two area elements of the sheet a distance $r$ apart is $\kb Tc_0^2t/(4\pi\eta r)$.  The two-dimensional Fourier transform of $1/r$ is $2\pi/k_t$, where $k_t$ is the component of $\vct k$ along the sheet.  Averaging $1/k_t$ over the orientations of the sheet around the sphere gives $\pi/(2k)$, and multiplying by the area $4\pi a^2$ gives the second line.  The $1/r$ correlation along the interface thus gives a $k^{-1}$ spectrum for the entire blob in this range: integration across the diffusion layer reduces the Fourier transform to a two-dimensional one on each locally planar part of the layer.

At large wavenumbers, each part of the shell contributes its local quasi-steady $k^{-4}$ spectrum.  Integrating that spectrum over the shell gives the third line.  The factor $2/3$ is the average of $1-(\widehat{\vct k}\cdot\widehat{\vct x})^2$ over directions, and $\int[\partial_r\overline c]^2\,\dd r=c_0^2/\sqrt{8\pi D(t+\tau)}$ across the layer.  For $t\ll\tau$ and $(D\tau)^{-1/2}\ll k\ll(Dt)^{-1/2}$, the third line is replaced in the same way by the shell integral of the transient $k^{-2}$ spectrum.

In Eq.~\eqref{eq:sphere-thin-shell-spectrum}, the $k^2$ and $k^{-1}$ ranges meet at $ka\sim1$, so the spectrum of the entire blob is largest at wavelengths comparable with the blob radius.  Both ranges grow linearly in time and depend only on $c_0$, independently of $\tau$ and the shape of the layer.  This maximum therefore keeps growing for $t\ll a^2/D$.

\subsubsection{Regime $t\gg a^2/D$}

\begin{figure*}[t]
 \centering
 \includegraphics[width=0.9\textwidth]{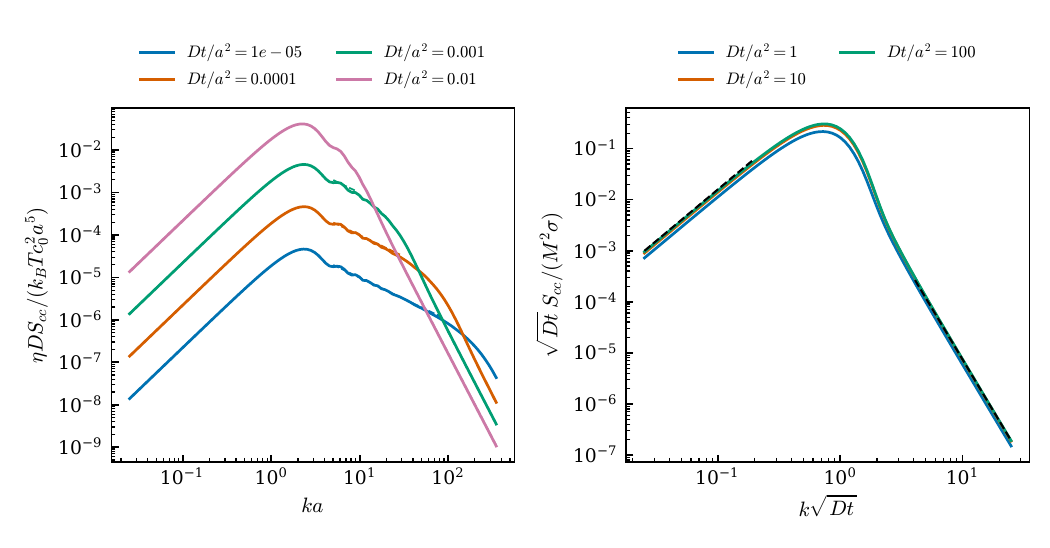}
 \caption{\footnotesize Numerical evaluation of Eq.~\eqref{eq:sphere-global-spectrum} with $D\tau/a^2=10^{-6}$. Left: normalized spectra for $\sqrt{D(t+\tau)}\ll a$. Right: normalized spectra for $t\gg a^2/D$. The axis labels use $S_{cc}$ for the spectrum of the entire blob $S_{cc}^{\rm blob}$. Dashed curves denote the asymptotes in Eqs.~\eqref{eq:sphere-thin-shell-spectrum} and \eqref{eq:sphere-late-spectrum}, respectively.}
 \label{fig:sphere-spectrum}
\end{figure*}

Only at times $t\gg a^2/D$, after the spherical interface has disappeared and the mean concentration has approached the late-time point-source Gaussian profile, do the wavenumbers contributing to Eq.~\eqref{eq:sphere-global-spectrum} become of order $(Dt)^{-1/2}$ with $\widehat{\overline c}(p,0)\simeq M$.  With $q=k\sqrt{Dt}$ and $s=p\sqrt{Dt}$, Eq.~\eqref{eq:sphere-global-spectrum} becomes
\begin{align*}
 S_{cc}^{\rm blob}(k,t)&\simeq\frac{\kb T M^2}{8\pi^2\eta D\sqrt{Dt}}
 \int_0^\infty s^2\,\dd s\\
 &\times\left[\frac{q^2+s^2}{qs}\ln\left|\frac{q+s}{q-s}\right|-2\right]
 \frac{e^{-2q^2}-e^{-2s^2}}{s^2-q^2}.
\end{align*}
Expanding for $q\ll1$ and $q\gg1$ gives
\begin{equation}
 S_{cc}^{\rm blob}(k,t)\simeq
 \begin{cases}
 2\sqrt{\dfrac{2}{\pi}}\,M^2\sigma\sqrt{Dt}\,k^2,
 & k\sqrt{Dt}\ll1,\\
 \dfrac{3M^2\sigma}{16\sqrt{2\pi}\,(Dt)^{5/2}k^4},
 & \substack{1\ll k\sqrt{Dt}\\ k\sigma\ll1}.
 \end{cases}
 \label{eq:sphere-late-spectrum}
\end{equation}
Equation~\eqref{eq:sphere-late-spectrum} applies as long as the cloud remains small compared with the container; Figure~\ref{fig:sphere-spectrum} shows both regimes. Writing $A(t)$ for the coefficient of $k^2$, the dipole relation gives $A(t)=\avg{|\vct P|^2}/3$ and, therefore, the instantaneous center-of-mass diffusivity is 
\[
 D_{\rm blob}(t)=\frac{1}{6M^2}\frac{\dd}{\dd t}\avg{|\vct P|^2}
 =\frac{1}{2M^2}\frac{\dd A}{\dd t}.
\]
For $\sqrt{D(t+\tau)}\ll a$, the coefficient gives $D_{\rm blob}=D_{\rm HR}$, whereas the first line of Eq.~\eqref{eq:sphere-late-spectrum} gives $D_{\rm blob}=\kb T/(6\pi\eta\sqrt{2\pi Dt})$. The center-of-mass mean-square displacement thus grows as $t^{1/2}$ for $t\gg a^2/D$.

\section{Diffusion of a spherical blob with gravity}
\label{sec:spherical-gravity}

In this section, we will use the equations obtained by linearizing the buoyancy term in Sec.~\ref{DFVgravity} and the spherical initial condition in Eq.~\eqref{eq:sphere-initial} with the pair correlation satisfying Eq.~\eqref{eq:dfv-pair-gravity} with $C(\vct x_1,\vct x_2,0)=0$.
Because the mean buoyancy force of a spherical blob is not a pressure gradient, the initially spherical profile becomes axisymmetric about \(\vct g\), translates, and generally deforms. The solutal Rayleigh number
$$\mathrm{Ra}_a=\frac{|\beta|\,|\vct g|\,c_0a^3}{\nu D}
$$
compares buoyancy-driven transport across the radius $a$ with diffusion across the same distance.  A nearly uniform blob moves through the liquid like a drop of the same viscosity, at the Hadamard--Rybczynski velocity
\[
 U=\frac{4}{15}\,\frac{\rho|\beta||\vct g|c_0a^2}{\eta}
\]
(Sec.~\ref{sec:weak-gravity}).  The corresponding Reynolds and P\'eclet numbers are
\[
 \mathrm{Re}=\frac{Ua}{\nu}=\frac{4}{15}\,\frac{\mathrm{Ra}_a}{\mathrm{Sc}},
 \qquad
 \mathrm{Pe}=\frac{Ua}{D}=\frac{4}{15}\,\mathrm{Ra}_a,
\]
with \(\mathrm{Sc}=\nu/D\).  The DFV reduction neglects the inertial term \(\vct v\cdot\nabla\vct v\) and treats the flow due to buoyancy as a steady Stokes flow, so it requires \(\mathrm{Re}\ll1\).  In liquids with large Schmidt numbers \(\mathrm{Ra}_a\) can nevertheless be much larger than unity, provided \(\mathrm{Ra}_a\ll(15/4)\,\mathrm{Sc}\).  For \(\mathrm{Ra}_a\gg1\), the P\'eclet number is also large and the transport of solute across the blob is dominated by the mean flow.  In this regime, we cannot  expand Eq.~\eqref{eq:dfv-mean-gravity} about the zero-gravity spherical solution.  Except for very small blobs, very weak concentration gradients, or microgravity, the mean must be obtained nonperturbatively from the axisymmetric Stokes--advection--diffusion equation.  Because a finite blob has a nonzero total buoyancy force, the mean flow and translation also depend on the container and its buoyancy driven flow; the free-space Oseen tensor is reliable only while the blob, its diffusion layer, and its displacement remain well separated from the boundaries.  Inertial effects may become important at distances of order \(\nu/U\) from the translating blob.

\subsection{Two-point correlation}\label{sec:sphere-gravity-correlation}

For $\mathrm{Ra}_a\ll1$, we write
\[
 \overline c=\overline c^{(0)}+\overline c^{(1)}+\cdots,
 \qquad C=C^{(0)}+C^{(1)}+\cdots,
\]
where the superscript $(1)$ denotes the term linear in gravity.
Let
\[
 \vct u[h]=\frac{\beta}{\nu}(\mathsf G_\sigma\star h)\vct g,
 \qquad \vct b_p^{(n)}=\nabla_p\overline c^{(n)}.
\]
Expanding Eqs.~\eqref{eq:dfv-mean-gravity} and
\eqref{eq:dfv-pair-gravity} gives
\begin{align*}
 (\partial_t-D\nabla^2)\overline c^{(1)}
 &=-\vct u[\overline c^{(0)}]\cdot\nabla\overline c^{(0)},\\
 (\partial_t-\mathcal L_0)C^{(1)}&=Q^{(1)},
\end{align*}
where
\begin{align*}
 \mathcal L_0&=D(\nabla_1^2+\nabla_2^2)
 +R_{ij}(\vct r_{12})\partial_{x_1^i}\partial_{x_2^j},\\
 Q^{(1)}&=R_{ij}(\vct r_{12})
 \big(b_{1i}^{(1)}b_{2j}^{(0)}+b_{1i}^{(0)}b_{2j}^{(1)}\big)\\
 &\quad-\sum_{p=1}^2\vct u[\overline c^{(0)}](\vct x_p)
                 \cdot\nabla_p C^{(0)}\\
 &\quad-\sum_{p=1}^2\vct b_p^{(0)}\cdot
                 \vct u[C_p^{(0)}](\vct x_p),
\end{align*}
with $\vct r_{12}=\vct x_1-\vct x_2$ and
$C_p^{(0)}(\vct y,t)=C^{(0)}(\vct y,\vct x_{3-p},t)$.
The three terms in $Q^{(1)}$ arise from the change in the mean
concentration gradient, advection by the mean buoyancy flow, and
the linear buoyancy term, respectively.
Since $\overline c^{(1)}$ and $C^{(1)}$ vanish initially,
\begin{align*}
 \overline c^{(1)}(t)&=-\int_0^t e^{D(t-s)\nabla^2}
 [\vct u[\overline c^{(0)}]\cdot\nabla\overline c^{(0)}](s)\,\dd s,\\
 C^{(1)}(t)&=\int_0^t e^{(t-s)\mathcal L_0}Q^{(1)}(s)\,\dd s.
\end{align*}
In the approximation used in Eq.~\eqref{eq:sphere-duhamel}, the
propagator in the second integral is the product of the two heat
kernels appearing there. The zero-gravity mean and correlation
are given in Sec.~\ref{sec:sphere-additive}, for both
$\sqrt{D(t+\tau)}\ll a$ and $t\gg a^2/D$.
For the radial zero-gravity mean, $\overline c^{(1)}$ is proportional
to $\widehat{\vct x}\cdot\vct e$, with
$\vct e=\beta\vct g/|\beta\vct g|$. The required mean velocity is
obtained by the radial Stokes integrals in
Appendix~\ref{app:blob-ng-finite-gravity}.

At short times, let $f(\vct x)=\overline c(\vct x,0)$,
$\dot f_g=-\vct u[f]\cdot\nabla f$, and
\[
 \Pi_{12}=R_{ij}(\vct r_{12})\partial_{1i}f_1\partial_{2j}f_2.
\]
For a smooth initial profile and fixed regularization,
$C^{(0)}=t\Pi_{12}+O(t^2)$ and
$\overline c^{(1)}=t\dot f_g+O(t^2)$. It follows that
\[
 C^{(1)}=\tfrac12 t^2 Q_*+O(t^3),
\]
where $Q_*$ is obtained from $Q^{(1)}$ by replacing
$\overline c^{(0)},\overline c^{(1)},C^{(0)}$ by
$f,\dot f_g,\Pi_{12}$, respectively. Thus $Q_*=H_{12}$ in
Appendix~\ref{app:blob-ng-finite-gravity}. For two fixed points in the
plane tangent to the sphere at the unstable pole
($\beta\vct g\cdot\nabla\overline c^{(0)}<0$), with midpoint
$a\vct e$, $\sqrt{D\tau}/a=0.1$ and $r_{12}/a=0.0125$,
evaluation with the Oseen tensor gives
\[
 \frac{C^{(1)}}{C^{(0)}}\simeq
 0.167\,\mathrm{Ra}_a\frac{Dt}{a^2}.
\]
The three contributions to the numerical coefficient are
$0.127$, $0.0319$ and $0.00835$, respectively. For the Stokes convolution we used the partition and quadrature
described in Appendix~\ref{app:blob-ng-finite-gravity}; increasing
the number of radial and polar nodes from 80 to 160 leaves the
coefficient unchanged to the displayed precision. The correction
has the opposite sign at the stable pole. The short-time
approximation requires $Dt\ll r_{12}^2$ and $t\ll\tau$, with
$r_{12}\gg\sigma$ for the Oseen approximation.

As $r_{12}/a\to0$ within $\sigma\ll r_{12}\ll\sqrt{D\tau}$,
the first two contributions approach $2B_0$ and $B_0/2$,
respectively, due to compression normal to the layer and
tangential stretching. Their sum approaches $5B_0/2\simeq0.158$.
The third contribution behaves as $|f'(1)|v_0r_{12}/a$, where
$B_0$, $v_0$ and the dimensionless initial profile $f$ are defined
in Appendix~\ref{app:blob-ng-finite-gravity}. In this limit at the
center of the diffusion layer, the contribution from uniform
translation vanishes; away from the center, translation can
dominate the correction at fixed observation points.

For separations $r=r_{12}\gg\sigma$ much smaller than the length
on which the mean gradient varies, with $r^2\ll Dt$, the
quasi-steady correlation of Sec.~\ref{sec:sphere-additive},
written for an arbitrary direction of the mean gradient, gives
\begin{align*}
 C^{(1)}(\vct x_1,\vct x_2,t)&\simeq C_{\rm out}^{(1)}(\vct x,t)\\
 &\quad-\frac{3\sigma r}{8}\Big[3\vct b^{(0)}\cdot\vct b^{(1)}\\
 &\qquad-(\widehat{\vct r}\cdot\vct b^{(0)})
           (\widehat{\vct r}\cdot\vct b^{(1)})\Big],
\end{align*}
where $\vct b^{(n)}=\nabla\overline c^{(n)}$ is evaluated at the
midpoint $\vct x=(\vct x_1+\vct x_2)/2$ and
$\widehat{\vct r}=\vct r_{12}/r$. The term proportional to $r$
follows from the first term of $Q^{(1)}$, which varies as $1/r$
at these separations. The other two terms are nonsingular as
$r$ decreases in this approximation. All three terms are needed
to determine $C_{\rm out}^{(1)}$.

\subsection{Structure factor}\label{sec:local-gravity-spectrum}

We can obtain an analytical result for fluctuations whose wavelength is much larger than \(\sigma\) but much smaller than the local scale on which the mean concentration varies in the presence of gravity.  These fluctuations are advected by the mean buoyancy flow
\begin{equation}
 \overline{\vct u}=\frac{\rho\beta}{\eta}\,
 (\mathsf G_\sigma\star\overline c)\,\vct g .
\label{eq:blob-buoyancy-velocity}
\end{equation}
In a frame moving with the local mean velocity, the structure factor obeys
\begin{align}
 \partial_t S_{cc}(\vct x,\vct k,t)={}&-2\Bigl\{Dk^2+
 \frac{\beta}{\nu k^2}\Bigl[
 \nabla\overline c\!\cdot\!\vct g
 \nonumber\\
 &\qquad-(\widehat{\vct k}\!\cdot\!\nabla\overline c)
  (\widehat{\vct k}\!\cdot\!\vct g)
 \Bigr]\Bigr\}S_{cc}(\vct x,\vct k,t)
 \nonumber\\
 &+\frac{2\kb T}{\eta k^2}\left[
 |\nabla\overline c|^2
 -(\widehat{\vct k}\!\cdot\!\nabla\overline c)^2
 \right].
 \label{eq:sphere-local-gravity-spectrum}
\end{align}
All mean quantities in this equation are evaluated at \((\vct x,t)\). In this moving frame, a spatial velocity gradient still tilts and stretches the fluctuations, i.e., along a mode trajectory the wave vector obeys
$$
 \dot{\vct k}=-(\nabla\overline{\vct u})^T\vct k.
$$
Equation~\eqref{eq:sphere-local-gravity-spectrum} neglects this change of wave vector.  It is therefore valid only when diffusion relaxes the mode before the mean flow can appreciably distort it:
\[
 \|\nabla\overline{\vct u}\|\ll Dk^2 .
\]
We note that if the nonuniform part of the Stokes flow changes over the blob radius, then \(\|\nabla\overline{\vct u}\|\sim U/a\), and the condition becomes \((ka)^2\gg\mathrm{Pe}\).  When this inequality is not satisfied, one must follow the time-dependent wave vector above rather than use Eq.~\eqref{eq:sphere-local-gravity-spectrum} at fixed \(\vct k\).  For weak gravity, \(\mathrm{Pe}\ll1\), the condition holds for wavelengths shorter than the blob.  At large \(\mathrm{Pe}\), it is an additional short-wavelength requirement.

If the coefficients vary slowly over the relaxation time of the Fourier mode and the denominator is positive, the local quasi-steady spectrum is
\[
 S_{cc}(\vct x,\vct k,t)
 \simeq\frac{\kb T}{\eta D}
 \frac{|\nabla\overline c|^2
 -(\widehat{\vct k}\!\cdot\!\nabla\overline c)^2}
 {k^4+\dfrac{\beta}{\nu D}\left[
 \nabla\overline c\!\cdot\!\vct g
 -(\widehat{\vct k}\!\cdot\!\nabla\overline c)
  (\widehat{\vct k}\!\cdot\!\vct g)
 \right]}.
\]
The direct gravitational correction to a given mode is small only when
\begin{equation*}
 \left|\frac{\beta}{\nu D k^4}\left[
 \nabla\overline c\!\cdot\!\vct g
 -(\widehat{\vct k}\!\cdot\!\nabla\overline c)
  (\widehat{\vct k}\!\cdot\!\vct g)
 \right]\right|\ll1.
\end{equation*}
For \(k\sim1/\ell\) and \(|\nabla\overline c|\sim c_0/\ell\), the left-hand side is of order \(\mathrm{Ra}_a(\ell/a)^3\). The buoyancy term in the local spectrum can therefore be small even for \(\mathrm{Ra}_a\gg1\). As an example, suppose at large \(\mathrm{Pe}\) the mean flow near the blob remains close to that around a translating clean drop. Then the usual high-P\'eclet mass-transfer estimate gives \(\delta\sim a\,\mathrm{Pe}^{-1/2}\) for the thickness of the concentration layer on the front and sides.  Under this additional assumption, \(\mathrm{Ra}_a(\delta/a)^3\sim(15/4)^{3/2}\mathrm{Ra}_a^{-1/2}\) (about $0.59$ for $\mathrm{Ra}_a=151$), and the shear condition \((ka)^2\gg\mathrm{Pe}\) becomes \(k\delta\gg1\).

If the denominator approaches zero on a locally unstable part of the blob, the quasi-steady expression is invalid and the time-dependent equation~\eqref{eq:sphere-local-gravity-spectrum} must be used, provided the change of the wave vector due to the mean velocity gradient remains negligible. Near marginal stability, the slow relaxation can make distortion of the wave vector by the mean flow important.  The denominator can become negative only for wavenumbers below the local gravitational wavenumber, whereas Eq.~\eqref{eq:sphere-local-gravity-spectrum} applies only to wavelengths shorter than the layer thickness \(\ell\).  A local instability within the range of Eq.~\eqref{eq:sphere-local-gravity-spectrum} therefore requires \(\mathrm{Ra}_a(\ell/a)^3\gg1\).  In the high-P\'eclet boundary-layer regime described above, this number tends to zero as $\mathrm{Ra}_a$ increases.

For \(\mathrm{Ra}_a\ll1\), the ratio of the buoyancy term to the diffusion term in the condition of Sec.~\ref{sec:local-gravity-spectrum} grows as \(\mathrm{Ra}_a(\ell/a)^3\) while the layer thickens and then stops growing once the mean concentration has a Gaussian profile, remaining at most of order \(\mathrm{Ra}_a\).  For the planar interface considered in Sec.~\ref{sec:planar-gravity}, the corresponding ratio grows as \(t^{3/2}\).  That ratio compares the concentration gradient with the fourth power of the wavenumber, which decreases as \(t^{-2}\) in both problems.  In the spreading spherical profile the gradients also decay as \(t^{-2}\), so the ratio stays fixed; at a planar interface they decay only as \(t^{-1/2}\).


The structure factor of the entire blob is
\[
 S_{cc}^{\rm blob}(\vct k,t)=
 \avg{\left|\int e^{-i\vct k\cdot\vct x}\delta c(\vct x,t)\,\dd^3x\right|^2}.
\]
In the presence of gravity, it is axisymmetric and depends on the angle between \(\vct k\) and \(\vct g\).  Total concentration is nevertheless conserved in every realization, so
\begin{eqnarray}\nonumber
 S_{cc}^{\rm blob}(\vct k,t)&=&
 k_i k_j\avg{\left[\int x_i\delta c\,\dd^3x\right]
                    \left[\int x_j\delta c\,\dd^3x\right]}\\\nonumber
 &+&O(k^4)
\end{eqnarray}
as \(k\to0\).  Thus gravity enters the anisotropic coefficient of the \(k^2\) spectrum at small wavenumbers.  Calculating the structure factor of the entire blob requires solving Eq.~\eqref{eq:dfv-mean-gravity} and then Eq.~\eqref{eq:dfv-pair-gravity} with the appropriate confined Oseen tensor.

Gravity changes the spectrum of the entire blob only at second order.  Reversing the direction of \(\vct g\) is equivalent to reflecting space through the center of the initial sphere.  The spectrum of the entire blob is unchanged by this reflection, because \(S_{cc}^{\rm blob}(\vct k,t)=S_{cc}^{\rm blob}(-\vct k,t)\) for a real field.  The spectrum is therefore an even function of \(\vct g\), and its first gravitational correction is of order \(\mathrm{Ra}_a^2\), assuming a regular perturbation expansion. Inversion symmetry of the domain, initial condition and stochastic dynamics establishes this result independently of the linearization of the buoyancy term.  The first-order correction to the position-dependent spectrum is odd under spatial inversion and therefore integrates to zero.

\subsection{Motion of the center of mass}
\label{sec:weak-gravity}

In this subsection we consider \(\mathrm{Ra}_a\ll1\), as in Sec.~\ref{sec:sphere-gravity-correlation}. With the liquid parameters quoted in Sec.~\ref{sec:planar-gravity}, \(\mathrm{Ra}_a<1\) requires a radius below about \(38\,\mu{\rm m}\). At first order in gravity, the center-of-mass velocity is the Stokes velocity averaged over the zero-gravity concentration,
\[
 \vct U=\frac{1}{M}\int\overline c\,\overline{\vct u}\,\dd^3x,
\]
with \(\overline{\vct u}\) given by Eq.~\eqref{eq:blob-buoyancy-velocity}.
Since \(a\gg\sigma\), the molecular filter changes this mobility only by a relative correction of order \(\sigma/a\).  At leading order, the angular average of the Oseen tensor is \(\bI/(6\pi r)\), so that
\[
 \vct U=\frac{\rho\beta M}{6\pi\eta}\avg{\frac{1}{r}}\vct g ,
\]
where the mean inverse distance, weighted by concentration, is
\[
 \avg{1/r}=\frac{1}{M^2}\iint\frac{\overline c(\vct x,t)\overline c(\vct y,t)}{|\vct x-\vct y|}\,\dd^3x\,\dd^3y.
\]  For $\sqrt{D(t+\tau)}\ll a$, \(\avg{1/r}=6/(5a)\), and the blob moves at the Hadamard--Rybczynski speed of a drop with the same viscosity as the liquid, \(U=4\rho|\beta| c_0|\vct g|a^2/(15\eta)\).  The corresponding flow also occurs in a uniform spherical cloud of sedimenting particles~\cite{NitscheBatchelor1997}. At late times, when the mean concentration has a Gaussian profile, \(\avg{1/r}=1/\sqrt{2\pi Dt}\).

The growth rate of the dipole variance obtained in Sec.~\ref{sec:sphere-structure} involves the same Oseen average.  Writing \(D_{\rm blob}\) for the instantaneous diffusivity of the center of mass, one finds \(D_{\rm blob}=\kb T\avg{1/r}/(6\pi\eta)\). This is the continuum form of the Kirkwood diffusivity of macromolecules~\cite{KirkwoodRiseman1948,Kirkwood1954}, here evaluated for a freely spreading concentration profile. Since both the thermal covariance and the buoyancy response involve the same Oseen tensor at this order,
\[
 \vct U=\frac{D_{\rm blob}}{\kb T}\,\vct F,
 \qquad
 \vct F=\rho\beta M\vct g ,
\]
where \(\vct F\) is the total buoyancy force on the blob.  Thus the time-dependent diffusivity and mobility satisfy the Einstein relation.  The corresponding expressions for $D_{\rm blob}$ for $\sqrt{D(t+\tau)}\ll a$ and $t\gg a^2/D$ were obtained in Sec.~\ref{sec:sphere-structure}.

For \(\mathrm{Ra}_a\ll1\), the gravitational correction remains small at the characteristic length of the concentration profile throughout diffusion.  The displacement of the blob relative to its size stays of order \(\mathrm{Ra}_a\).  It is about \((4/15)\mathrm{Ra}_a\) at \(t\sim a^2/D\).  At late times both the displacement and the characteristic size of the concentration profile \(\sqrt{Dt}\) grow as \(\sqrt t\), and their ratio approaches \(4\mathrm{Ra}_a/(9\sqrt{2\pi})\approx0.18\,\mathrm{Ra}_a\).

\section{Statistics of concentration fluctuations}
\label{sec:nongaussian-summary}

\subsection{Non-Gaussianity of a planar interface without gravity}

Previous work~\cite{Bussolettietal2026} showed that concentration fluctuations in planar free diffusion, in the absence of gravity, are non-Gaussian even when the initial mean gradient becomes arbitrarily weak. For three points in the diffusing layer we considered the normalized third cumulant (skewness)
\begin{equation}
 \mathcal S_{123}
 =\frac{C_{123}}{(C_{12}C_{13}C_{23})^{1/2}},
 \qquad
 C_{123}=\avg{\delta c_1\delta c_2\delta c_3}.
 \label{eq:nongaussian-summary-skewness}
\end{equation}
The pair correlations scale as $|\nabla\overline c(0,0)|^2$ and the third cumulant as $|\nabla\overline c(0,0)|^3$, so that $\mathcal S_{123}$ remains finite as $|\nabla\overline c(0,0)|\to0$. Appendix~\ref{sec:nongaussian-planar-gravity} distinguishes the limit $|\nabla\overline c(0,0)|\to0$ at fixed profile shape from the limit $\tau\to\infty$ with $c_0$ fixed used in previous simulations.

\subsection{Non-Gaussianity of a planar interface with gravity}

For $r_{12}\gg\sigma$, the quadratic buoyancy term is subleading in the two-point equation but contributes at the same order in gravity as the linear buoyancy term in the three-point equation. We will retain its leading contributions in Appendix~\ref{sec:nongaussian-planar-gravity}.

For the planar geometry, the error-function mean profile remains valid to leading order in $\sigma/\sqrt{D(t+\tau)}$. Buoyancy acts first on the concentration fluctuations at the longest wavelengths; the corresponding gravitational length is $k_g^{-1}$, defined in Sec.~\ref{sec:planar-gravity}. Advection by differences in the thermal velocities at the points dominates at separations much smaller than this length, whereas stable gravity suppresses the long-wavelength part of the fluctuation field. Numerical analysis of ~\cite{Bussolettietal2026} lies in this regime; the separation $r=50\sigma$ is about $0.5\,\mu\mathrm m$, and the maximum skewness occurs at $t\simeq4\,\mathrm{ms}$. For the parameters given in Appendix~\ref{sec:nongaussian-planar-gravity}, the estimated relative change in the pair correlations due to buoyancy is $10^{-5}$--$10^{-4}$. The crossover estimate of Sec.~\ref{sec:planar-gravity} gives roughly $18\,\mathrm{s}$, when the layer thickness is about $20\,\mu\mathrm m$; terrestrial gravity is estimated to be negligible for the simulations of ~\cite{Bussolettietal2026}.

Consider a small triangle centered near the mid-plane, with center height $Z$ and pair separations $r_{pq}$ satisfying
$$
 \sigma\ll r_{pq}\ll k_g^{-1},
\;|Z|\ll\ell(t),
\;\ell(t)=\sqrt{D(t+\tau)}.
$$
For small triangles near the mid-plane, the quasi-steady pair correlation has the form (Appendix~\ref{sec:nongaussian-planar-gravity})
\[
 C_{pq}\simeq C_{\rm out}(Z_{pq},t)-\frac{3}{16}\sigma |G_0|^2 r_{pq}(2+\sin^2\theta_{pq}),
\]
where $Z_{pq}$ is the pair midpoint height, $G_0=\partial_z\overline c(0,t)$ and $\theta_{pq}$ is the angle between the pair separation and the normal. The local third-cumulant source contains derivatives of the pair correlations due to the term $-\vct w\cdot\nabla\delta c$ (Appendix~\ref{app:blob-ng-duhamel}). It approaches its zero-gravity form under the restrictions in Appendix~\ref{sec:nongaussian-planar-gravity}. $C_{\rm out}$ contains the contribution from much larger, nearly common displacements of the interface. Stable gravity suppresses these large-scale displacements. Approximating the third cumulant by its zero-gravity value, for configurations with nonzero zero-gravity third cumulant and pair correlations dominated by $C_{\rm out}$, gives the following asymptotic estimate for $t\gg\tau$ and $k_g\sqrt{Dt}\gg1$ (Appendix~\ref{sec:nongaussian-planar-gravity}):
\begin{equation}
 \frac{|\mathcal S_{123}^{(g)}|}
 {|\mathcal S_{123}^{(0)}|}
 \simeq
 \left[2.19\,k_g\sqrt{Dt}\right]^{3/2}.
 \label{eq:nongaussian-summary-enhancement}
\end{equation}
Away from the mid-plane, $C_{\rm out}(Z,t)$ varies with height and contributes directly to the source of $C_{123}$. The change of the numerator is then of the same order, and no general sign follows without solving the inhomogeneous three-point problem.

For separations comparable with or larger than $k_g^{-1}$, the pair spectrum becomes nearly independent of $k$ for $k\ll k_g(t)$, and the production of three-point correlations is suppressed together with the giant fluctuations. Provided the connected correlations are sufficiently integrable, coarse-graining over many regions of size $k_g^{-1}$ is expected to restore Gaussian statistics. This large-scale limit is distinct from the limit $|\nabla\overline c(0,0)|\to0$ at fixed separation, in which non-Gaussian multipoint statistics can survive.

\subsection{Non-Gaussianity of a spherical blob without gravity}
\label{sec:blob-ng-main}

Let us consider a freely diffusing spherical blob in the absence of gravity. For three points contained in a small boundary region,
\[
 \sigma\ll r_{pq},\qquad
 r_{pq},\sqrt{Dt},\sqrt{D\tau}\ll a,
\]
the radial directions are nearly parallel and the spherical mean reduces locally to the planar error-function profile. A generic triangle then has the planar skewness to leading order, with corrections proportional to $r_{pq}/a$.

Consider an equilateral triangle whose center lies on the sphere of radius $a$ and whose plane is tangent to the sphere at that point (a tangential equilateral triangle). The corresponding triangle in the planar mid-plane has zero third cumulant by reflection symmetry. This reflection symmetry is absent for the spherical concentration profile, and the third cumulant is nonzero. Under the conditions of Eq.~\eqref{eq:app-curvature-range}, its skewness for triangle side $r$ has the form
\begin{equation}
 \mathcal S_{123}^{\rm tan}
 =\frac{r}{a}\,
 F_{\rm tan}\!\left(\frac{Dt}{r^2};\frac{r}{\sigma}\right)
 +O\!\left(\frac{r^2}{a^2}\right).
 \label{eq:blob-ng-main-curvature}
\end{equation}

The Duhamel calculation in Appendix~\ref{app:blob-ng-duhamel} gives, for a tangential equilateral triangle with $r=50\sigma$ (Fig.~\ref{fig:blob-ng-duhamel}),
\[
 \min F_{\rm tan}\simeq-1.92\times10^{-2}
 \quad\hbox{at}\quad \frac{Dt}{r^2}\simeq0.05.
\]
$(r/a)F_{\rm tan}$ changes sign between $Dt/r^2=0.6$ and $1$. For the planar vertical equilateral triangle with horizontal base and side $r=50\sigma$, the calculated maximum is $\mathcal S_{123}^{\rm planar}=9.19\times10^{-3}$ (Appendix~\ref{app:blob-ng-duhamel}). At that time,
\begin{equation}
 \frac{|\mathcal S_{123}^{\rm tan}|}
      {\mathcal S_{123}^{\rm planar}}
 \simeq1.66\,\frac{r}{a}.
 \label{eq:blob-ng-main-ratio}
\end{equation}
As an illustration of the leading-order formula, $a=10r$ gives a value of $|\mathcal S_{123}^{\rm tan}|$ of about $17\%$ of the planar maximum.

Since $\int\delta c\,d^3x=0$ in every realization, the third cumulant must contain positive and negative regions over the entire blob. Triangles with sides of order $a$, and configurations containing points on opposite sides of the blob, require the exact spherical mean and the full two-point correlation for the spherical blob in the Duhamel formula. These calculations lie outside the local expansion in Eq.~\eqref{eq:blob-ng-main-curvature}.

\subsection{Non-Gaussianity of a spherical blob with gravity}
\label{sec:blob-ng-gravity}

For a spherical initial concentration profile in an unbounded liquid, the full stochastic equation~\eqref{eq:dfv-ito-gravity} is invariant under spatial inversion accompanied by reversal of gravity. Thus
\begin{equation}
 \mathcal S_{123}(\{\vct x_p\},t;\vct g)
 =\mathcal S_{123}(\{-\vct x_p\},t;-\vct g),
 \label{eq:blob-ng-inversion}
\end{equation}
for configurations with positive pair correlations. For $\mathrm{Ra}_a\ll1$, assuming a regular expansion, the average of the skewnesses of two triangles related by inversion equals the zero-gravity value up to $O(\mathrm{Ra}_a^2)$; their half-difference gives the term linear in $\vct g$ up to $O(\mathrm{Ra}_a^3)$. For a tangential equilateral triangle, a rotation by $2\pi/3$ about the radius through its center permutes the vertices. Hence the term linear in gravity is proportional to $\vct g\cdot\hat{\vct x}_c$, where $\hat{\vct x}_c$ is the radial direction of the center. These symmetry results hold without linearizing the buoyancy terms.

To calculate the skewness at larger Rayleigh numbers, consider the tangential equilateral triangle of Sec.~\ref{sec:blob-ng-main}, centered initially at a pole of the blob. The triangle retains its side $r$ and orientation, but its center follows the local mean velocity $\overline{\vct u}$. This removes the leading effect of displacement of the mean profile: for the $r=10\,\mu\mathrm m$ initial-time example in Appendix~\ref{app:blob-ng-finite-gravity}, the relative rates of change of skewness due to gravity are $116\,\mathrm{s^{-1}}$ at fixed points and $0.06\,\mathrm{s^{-1}}$ for the translating triangle. We take $\beta\vct g$ along the outward normal at this pole, so that $\beta\vct g\cdot\nabla\overline c<0$ (the statically unstable front pole). The leading hydrodynamic approximation of Appendix~\ref{app:blob-ng-finite-gravity} is evaluated under the conditions
\begin{equation}
 \begin{gathered}
 \sigma\ll r\ll\sqrt{D\tau}\ll a,\qquad Dt/r^2=O(1),\\
 \mathrm{Ra}_a(r/a)^2\ll1,\qquad \mathrm{Re}\ll1.
 \end{gathered}
 \label{eq:blob-ng-gravity-range}
\end{equation}

Note that $\mathrm{Ra}_aDt/a^2\ll1$ limits the accumulated effect of spatial variations of the mean buoyancy flow during the time considered.

The calculation retains advection by the mean buoyancy flow and the linear and quadratic buoyancy terms in the cumulant equations, including the change of the pair correlations in the denominator of the skewness. Let $f'(1)=-a/(2\sqrt{\pi D\tau})$ denote the initial radial concentration gradient in units of $c_0/a$ at radius $a$. The leading result is
\begin{equation}
 \begin{aligned}
 \mathcal S_{123}^{\rm tan}(t;\vct g)\simeq{}&\frac ra F_{\rm tan}\!\left(\frac{Dt}{r^2};\frac r\sigma\right)\\
 &-\sqrt{\frac{3\sigma}{2r}}\,\mathrm{Ra}_a\left(\frac ra\right)^3\\
 &\times\bigg[A_u\!\left(\frac{Dt}{r^2}\right)\\
 &\qquad+f'(1)\frac ra A_{\rm b}\!\left(\frac{Dt}{r^2}\right)\bigg].
 \end{aligned}
 \label{eq:blob-ng-gravity-tan}
\end{equation}
Here $F_{\rm tan}$ is the zero-gravity function of Eq.~\eqref{eq:blob-ng-main-curvature}, evaluated to leading order for $r\gg\sigma$ as $-\sqrt{3\sigma/(2r)}\,A_0(Dt/r^2)$ in Appendix~\ref{app:blob-ng-finite-gravity}. The coefficients $A_u$ and $A_{\rm b}$ give the contributions from mean advection and the linear and quadratic buoyancy terms, respectively, and also depend on $\sqrt{D\tau}/a$. In evaluating the Stokes convolutions the spherical concentration profile is retained. At the opposite, statically stable pole ($\beta\vct g\cdot\nabla\overline c>0$), the term proportional to $\mathrm{Ra}_a$ changes sign, whereas the zero-gravity term is unchanged.

For $D=5.2\times10^{-10}\,\mathrm{m^2\,s^{-1}}$, $\nu=10^{-6}\,\mathrm{m^2\,s^{-1}}$, $|\beta|c_0=10^{-3}$ and $g=9.81\,\mathrm{m\,s^{-2}}$, take $a=200\,\mu\mathrm m$, $\sqrt{D\tau}=20\,\mu\mathrm m$ and $r=2.5\,\mu\mathrm m$. Then $\mathrm{Ra}_a\simeq151$, $\mathrm{Re}\simeq0.021$ and $\mathrm{Ra}_a(r/a)^2\simeq0.0236$. With the Stokes--Einstein radius $\sigma=\kb T/(6\pi\eta D)\simeq0.42\,\mathrm{nm}$ at $T=298\,\mathrm K$ and $\eta=10^{-3}\,\mathrm{Pa\,s}$, the factor $S_*=(r/a)\sqrt{3\sigma/(2r)}$ used in Table~\ref{tab:fe-skewness} is $S_*\simeq2.0\times10^{-4}$. At the four times in that table the largest magnitudes of the skewness and its gravitational change are about $2.2\times10^{-5}$ and $3.8\times10^{-7}$, respectively. The linear and quadratic buoyancy terms partly oppose the contribution from mean advection.

For comparison, we consider aqueous solutions of glycerol, glucose, sucrose and disodium fluorescein. Water--glycerol mixtures have been used in experiments on giant concentration fluctuations~\cite{CroccoloEtAl2007,CastelliniEtAl2023}, and both water--glycerol and water--fluorescein mixtures were considered in the analysis of turbulent mixing in Ref.~\cite{EyinkJafari2022}. We use representative dilute-solution diffusivities from Refs.~\cite{DErricoEtAl2004,RibeiroEtAl2006,EyinkJafari2022} and the approximate viscosities of water given in Table~\ref{tab:blob-ng-liquid-parameters}. In the reversible limit $D_0=0$, $\sigma$ is determined by $D$, $T$ and $\eta$ through the Stokes--Einstein relation. For glycerol this gives $\sigma\simeq0.21\,\mathrm{nm}$, rather than the measured hydrodynamic radius of $0.35\,\mathrm{nm}$ quoted in Ref.~\cite{EyinkJafari2022}. We take $|\beta|c_0=10^{-3}$ for all four solutions, $g=9.81\,\mathrm{m\,s^{-2}}$, $r/a=0.0125$ and $\sqrt{D\tau}/a=0.1$.

\begin{figure}[t]
 \centering
 \includegraphics[width=\columnwidth]{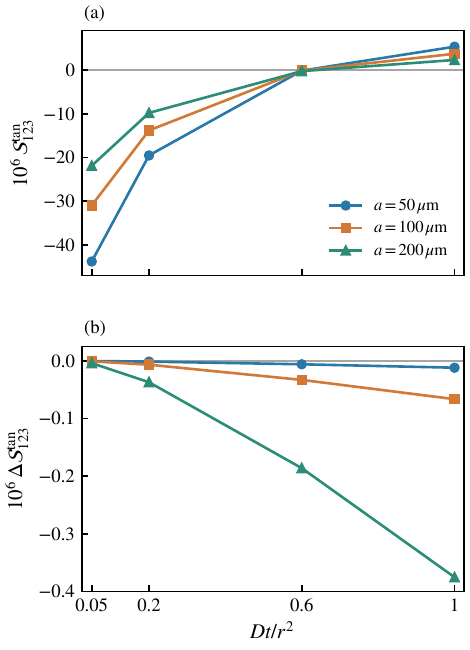}
 \caption{(a) Three-point skewness $\mathcal S_{123}^{\rm tan}(t;\vct g)$ and (b) its change $\Delta\mathcal S_{123}^{\rm tan}=\mathcal S_{123}^{\rm tan}(t;\vct g)-\mathcal S_{123}^{\rm tan}(t;0)$ for aqueous sucrose solutions with different blob radii. The zero-gravity curves are omitted in (a) because they are nearly indistinguishable on this scale. Terrestrial gravity is taken with $\beta\vct g$ along the outward normal (unstable pole); at the stable pole $\Delta\mathcal S_{123}^{\rm tan}$ reverses sign to the order retained. Only the four times at which the coefficients in Appendix~\ref{app:blob-ng-finite-gravity} were evaluated are plotted; lines are guides to the eye. The transport parameters are those of Table~\ref{tab:blob-ng-liquid-parameters}, with $r/a=0.0125$ and $\sqrt{D\tau}/a=0.1$.}
 \label{fig:blob-ng-skewness-time}
\end{figure}

Figure~\ref{fig:blob-ng-skewness-time} shows the skewness and its gravitational change for spherical blobs of aqueous sucrose solution with three different radii at the times calculated in Appendix~\ref{app:blob-ng-finite-gravity}. Table~\ref{tab:blob-ng-liquid-parameters} compares the four solutions at $a=200\,\mu\mathrm m$ and $Dt/r^2=1$. At fixed $r/a$, $\sqrt{D\tau}/a$ and $Dt/r^2$, the zero-gravity skewness in Eq.~\eqref{eq:blob-ng-gravity-tan} is proportional to $(\sigma/a)^{1/2}$, and its fractional change is proportional to $\mathrm{Ra}_a$, hence to $a^3/(\nu D)$ for fixed $|\beta|gc_0$. At $Dt/r^2=1$, after the change of sign, the positive zero-gravity skewness is only about $12\%$ of its largest calculated magnitude, at $Dt/r^2=0.05$. For $a=200\,\mu\mathrm m$ the reduction of the positive skewness is about $7$--$16\%$ at $Dt/r^2=1$, whereas the increase in the magnitude of the negative skewness is only about $0.2$--$0.4\%$ at $Dt/r^2=0.2$. Relative to the largest calculated magnitude of the zero-gravity skewness, the gravitational change at the four times is at most about $2\%$ for all the radii and solutions considered. For these examples, $\mathrm{Ra}_a(r/a)^2<0.028$ and $\mathrm{Re}<0.033$. These results are estimates to the orders stated in Eq.~\eqref{eq:blob-ng-gravity-range} and Appendix~\ref{app:blob-ng-finite-gravity}. Appendix~\ref{app:blob-ng-duhamel} compares the planar leading-order skewness with Monte Carlo results.

\begin{table*}[t]
 \caption{Transport parameters and leading three-point skewnesses at $a=200\,\mu\mathrm m$ and $Dt/r^2=1$ for dilute aqueous solutions. For glycerol, glucose and sucrose, we take $T=298\,\mathrm K$, $\eta=10^{-3}\,\mathrm{Pa\,s}$ and $\nu=10^{-6}\,\mathrm{m^2\,s^{-1}}$ as rounded water properties, with $D$ from Refs.~\cite{DErricoEtAl2004,RibeiroEtAl2006}. For disodium fluorescein we use $D$ at $T=303\,\mathrm K$ quoted in Ref.~\cite{EyinkJafari2022}, $\eta=0.797\times10^{-3}\,\mathrm{Pa\,s}$ and $\nu=0.801\times10^{-6}\,\mathrm{m^2\,s^{-1}}$. The radius $\sigma$ follows from Stokes--Einstein and $\mathrm{Re}=(4/15)\mathrm{Ra}_aD/\nu$. All rows use $|\beta|c_0=10^{-3}$, $g=9.81\,\mathrm{m\,s^{-2}}$, $r/a=0.0125$, $\sqrt{D\tau}/a=0.1$ and $\beta\vct g$ along the outward normal (unstable pole). At the stable pole $\Delta\mathcal S_{123}^{\rm tan}$ reverses sign to the order retained. The last column gives the magnitude of the gravitational change relative to the magnitude of the zero-gravity skewness at $t_{0.05}=0.05r^2/D$, in percent. Values are rounded independently.}
 \label{tab:blob-ng-liquid-parameters}
 \begin{ruledtabular}
 \begin{tabular}{lrrrrrrrr}
 Solute & $D$ ($10^{-10}\,\mathrm{m^2/s}$) & $\sigma$ (nm) & $\mathrm{Ra}_a$ & $\mathrm{Re}$ & $10^6\mathcal S_{123}^{\rm tan}(t;0)$ & $10^6\mathcal S_{123}^{\rm tan}(t;\vct g)$ & $10^6\Delta\mathcal S_{123}^{\rm tan}$ & $100|\Delta\mathcal S^{\rm tan}_{123}|/|\mathcal S^{\rm tan}_{123}(t_{0.05};0)|$ \\
 \hline
 Glycerol & 10.25 & 0.21 & 76.6 & 0.021 & 1.90 & 1.77 & -0.14 & 0.87 \\
 Glucose & 6.76 & 0.32 & 116 & 0.021 & 2.35 & 2.09 & -0.25 & 1.3 \\
 Sucrose & 5.20 & 0.42 & 151 & 0.021 & 2.67 & 2.30 & -0.38 & 1.7 \\
 Fluorescein & 5.54 & 0.50 & 177 & 0.033 & 2.93 & 2.44 & -0.48 & 2.0 \\
 \end{tabular}
 \end{ruledtabular}
\end{table*}

\section{Discussion and Conclusions}

The extension of the DFV theory presented here retains the nonlinear advection of concentration fluctuations by thermal velocity fluctuations while treating their buoyancy driven flow within a linear approximation for the mean and pair correlation. This allows the concentration correlation functions to be calculated from a closed hierarchy. For a stationary uniform mean gradient, the two-point spectrum agrees with that of linearized FHD to leading order in $\sigma/r$.

For planar free diffusion, the short-time correlations are essentially unaffected by stable buoyancy. The subsequent importance of gravity follows from the different growth rates of the diffusive and gravitational lengths, proportional to $t^{1/2}$ and $t^{1/8}$, respectively, and their comparison gives the crossover time $t_*$. The crossover from diffusive to buoyancy-dominated relaxation as a function of wavenumber has been observed experimentally~\cite{CroccoloEtAl2007}, and the transient spectra obtained here are consistent with the gravitational suppression described by linearized FHD~\cite{vailati1998nonequilibrium}. In the absence of gravity, our analytical calculation of the coefficient of the late-time $t^{-1/2}$ decay of $C_{\rm out}(\vct0,t)$ reproduces the previous numerical result~\cite{Bussolettietal2025}.

The finite amount of solute in a spherical blob accounts for several differences from planar free diffusion. At zero wavenumber, mass conservation requires the concentration fluctuations of the entire blob to vanish, while at small wavenumbers their spectrum is determined by the variance of the dipole moment $\vct P$. For $\sqrt{D(t+\tau)}\ll a$, the corresponding center-of-mass diffusivity is that of a Hadamard--Rybczynski drop of equal viscosity. As the mean concentration profile approaches the late-time Gaussian solution of the diffusion equation, the instantaneous diffusivity $D_{\rm blob}=\kb T/(6\pi\eta\sqrt{2\pi Dt})$ decreases as $t^{-1/2}$, giving subdiffusive motion of the center of mass. The $k^{-1}$ range of the spectrum of the entire blob results from integrating the long-range $1/r$ correlation across the diffusion layer, whereas the $k^{-4}$ range follows from the locally planar correlations at shorter separations. The spectral maximum occurs at wavelengths comparable with the blob radius and grows linearly in time for $\sqrt{D(t+\tau)}\ll a$, independently of the initial layer thickness.

The mean buoyancy force of a finite blob produces a Stokes flow that translates and deforms the concentration field, adding another complication absent in the planar interface problem. At large Rayleigh numbers $\mathrm{Ra}_a\gg 1$, the mean concentration must be obtained non-perturbatively. Nevertheless, the linear buoyancy term for short-wavelength fluctuations can remain small, since its relative importance is determined by the local concentration gradient and wavenumber. Mass conservation again gives a $k^2$ spectrum at small wavenumbers, but its coefficient is anisotropic.

For small Rayleigh numbers $\mathrm{Ra}_a$, both the buoyant drift and the growth rate of the variance of the dipole moment $\vct P$ are determined by the same average of the Oseen tensor weighted by concentration. The decay of the mean concentration gradient for $t\gg a^2/D$ compensates for the decrease of the characteristic wavenumber, so that the gravitational correction remains small at the characteristic length of the concentration profile. Furthermore, spatial inversion through the center of the initial sphere leaves the spectrum of the entire blob invariant while reversing gravity, therefore, the linear gravitational correction to this spectrum vanishes. 

The statistics of the fluctuations provide a further distinction between linearized FHD and the nonlinear DFV theory. For a planar interface, the latter predicts nonzero three-point cumulants even in the limit of a vanishing initial mean gradient, so that the normalized skewness $S_{123}$ remains finite. Stable gravity leaves the local production of the third cumulant nearly unchanged at short separations, but suppresses the large-scale pair correlations. For configurations with nonzero zero-gravity skewness and pair correlations dominated by $C_{\rm out}$, this leads to an asymptotic enhancement of the skewness. For a spherical blob, generic triangles in a small boundary region recover the planar result to leading order, with corrections due to curvature. In particular, curvature breaks the reflection symmetry that makes the skewness of a tangential equilateral triangle vanish for a planar interface, producing a nonzero skewness. The gravitational correction to this curvature-induced skewness is constrained by inversion symmetry and remains small for the aqueous solutions considered. Thus, non-Gaussian multipoint statistics occur in both geometries, although their response to gravity differs substantially.

\begin{acknowledgments}
The final text was proofread with the assistance of Claude (Anthropic, Sonnet 5.5) and the authors take full responsibility for the content of this paper.
\end{acknowledgments}

\appendix
\section{Linearized FHD}
\label{app_linear_fhd}

Consider an isothermal binary liquid with constant reference density $\rho$, shear viscosity $\eta$, kinematic viscosity $\nu=\eta/\rho$, and mass diffusivity $D$.  Here $c$ denotes the mass fraction.  Any spatially uniform part of $c$ produces a constant buoyancy force, which is a pressure gradient and may be absorbed into $p$.  In the Boussinesq approximation the Landau--Lifshitz equations are
\begin{align}
 \rho\left(\partial_t\vct v+\vct v\!\cdot\!\nabla\vct v\right)
 &=-\nabla p+\eta\nabla^2\vct v
   +\rho\beta c\,\vct g+\nabla\!\cdot\!\vct\Sigma,
 \nonumber\\
 \nabla\!\cdot\!\vct v&=0,
 \nonumber\\
 \partial_t c+\vct v\!\cdot\!\nabla c
 &=D\nabla^2c-\nabla\!\cdot\!\vct J^R.
 \label{eq:LL-concentration}
\end{align}
Here $\beta=\rho^{-1}(\partial\rho/\partial c)_{T,p}$, $\vct\Sigma=\sqrt{2\eta\kb T}\,\vct{\mathcal W}$ is the random stress with zero mean and spatial covariance given by (\ref{etav}). For an ideal equal-mass binary mixture, the equilibrium random mass flux is
\[
 \vct J^R=-\sqrt{2mD\rho^{-1}c(1-c)}\,\vct W_c,
\]
where $m$ is the molecular mass and $\vct W_c$ is a vector white noise with zero mean and covariance
given by (\ref{etac}). The amplitudes of the independent Gaussian white noises $\vct{\mathcal W}$ and $\vct W_c$ are fixed by the fluctuation-dissipation relation, ensuring energy equipartition among velocity modes (see Appendix A of Ref.~\cite{eyink2021dissipation}) and the equilibrium concentration statistics given by the Boltzmann--Einstein formula determined from the entropy of mixing.

We decompose both fields as
$$
 c=\overline c+\delta c,
 \;
 \vct v=\overline{\vct v}+\delta\vct v,
 \;
 \overline c=\avg c,
 \;
 \avg{\delta c}=0.$$
For the quiescent state considered here, $\overline{\vct v}=0$.  Substitution of the above decompositions into Eq.~\eqref{eq:LL-concentration} gives the term $-\delta\vct v\!\cdot\!\nabla\delta c$, which is quadratic in the fluctuations.  In linearized FHD, we neglect this term as well as $\delta\vct v\!\cdot\!\nabla\delta\vct v$ in the momentum equation.  The mean concentration satisfies $\partial_t\overline c=D\nabla^2\overline c$, while, neglecting equilibrium concentration noise, the fluctuations obey
\begin{align*}
 \rho\,\partial_t\delta\vct v
 &=-\nabla\delta p+\eta\nabla^2\delta\vct v
   +\rho\beta\delta c\,\vct g+\nabla\!\cdot\!\vct\Sigma,\\
 \nabla\!\cdot\!\delta\vct v&=0,\\
 \partial_t\delta c
 &=-\delta\vct v\!\cdot\!\nabla\overline c+D\nabla^2\delta c.
\end{align*}
With deterministic or Gaussian initial fluctuations, these linear equations driven by Gaussian random stress yield Gaussian concentration statistics.

Consider an imposed stationary uniform gradient with $\nabla\overline c\parallel\vct g$ and $\beta\vct g\!\cdot\!\nabla\overline c>0$.  Let $\widehat{\nabla\overline c}=\nabla\overline c/|\nabla\overline c|$.  After Fourier transformation and projection onto incompressible velocity fields,
\begin{eqnarray}\nonumber
 \partial_t\!
 \left[\widehat{\nabla\overline c}\!\cdot\!\delta\widehat{\vct v}(\vct k,t)\right]
&=&-\nu k^2
 \left[\widehat{\nabla\overline c}\!\cdot\!\delta\widehat{\vct v}(\vct k,t)\right]
 \\\nonumber
 &+&\beta(\vct g\!\cdot\!\widehat{\nabla\overline c})\left[1-(\widehat{\vct k}\!\cdot\!\widehat{\nabla\overline c})^2\right]
 \widehat{\delta c}(\vct k,t)
 \\\nonumber
 &+&\frac{i}{\rho}\widehat{\nabla\overline c}_i
 \left(\delta_{ij}-\widehat k_i\widehat k_j\right)
 k_\ell\widehat\Sigma_{j\ell}(\vct k,t),\\\nonumber
 \partial_t\widehat{\delta c}(\vct k,t)
 &=&-|\nabla\overline c|
 \left[\widehat{\nabla\overline c}\!\cdot\!\delta\widehat{\vct v}(\vct k,t)\right]
 -Dk^2\widehat{\delta c}(\vct k,t).
\end{eqnarray}
The projected random-stress term in the first equation has covariance
\[
 (2\pi)^3\delta(\vct k+\vct k')\,
 2\nu k^2\frac{\kb T}{\rho}
 \left[1-(\widehat{\vct k}\!\cdot\!\widehat{\nabla\overline c})^2\right]
 \delta(t-t').
\]

Suppressing the common Fourier delta function, the stationary covariance equations for the spectral densities are
\begin{widetext}
\begin{align*}
 0={}&-2\nu k^2
 \avg{\left|\widehat{\nabla\overline c}\!\cdot\!\delta\widehat{\vct v}\right|^2}
 +2\beta(\vct g\!\cdot\!\widehat{\nabla\overline c})\left[1-(\widehat{\vct k}\!\cdot\!\widehat{\nabla\overline c})^2\right]
 \operatorname{Re}\avg{(\widehat{\nabla\overline c}\!\cdot\!\delta\widehat{\vct v})\widehat{\delta c}^{\,*}}
 \\
 &+2\nu k^2\frac{\kb T}{\rho}
 \left[1-(\widehat{\vct k}\!\cdot\!\widehat{\nabla\overline c})^2\right],\\
 0={}&-(\nu+D)k^2
 \operatorname{Re}\avg{(\widehat{\nabla\overline c}\!\cdot\!\delta\widehat{\vct v})\widehat{\delta c}^{\,*}}
 +\beta(\vct g\!\cdot\!\widehat{\nabla\overline c})\left[1-(\widehat{\vct k}\!\cdot\!\widehat{\nabla\overline c})^2\right]S_{cc}
 \\
 &-|\nabla\overline c|
 \avg{\left|\widehat{\nabla\overline c}\!\cdot\!\delta\widehat{\vct v}\right|^2},\\
 0={}&-2Dk^2S_{cc}
 -2|\nabla\overline c|
 \operatorname{Re}\avg{(\widehat{\nabla\overline c}\!\cdot\!\delta\widehat{\vct v})\widehat{\delta c}^{\,*}}.
\end{align*}
\end{widetext}
Eliminating the two covariances involving velocity fluctuations, we find
\begin{equation}
\begin{split}
 S_{cc}(\vct k)
 &=\frac{\kb T}{\rho D(\nu+D)}|\nabla\overline c|^2
 \frac{1-(\widehat{\vct k}\!\cdot\!\widehat{\nabla\overline c})^2}
 {k^4+k_g^4[1-(\widehat{\vct k}\!\cdot\!\widehat{\nabla\overline c})^2]}
 \\
 &\simeq
 \frac{\kb T}{\eta D}|\nabla\overline c|^2
 \frac{1-(\widehat{\vct k}\!\cdot\!\widehat{\nabla\overline c})^2}
 {k^4+k_g^4[1-(\widehat{\vct k}\!\cdot\!\widehat{\nabla\overline c})^2]},
\end{split}
 \label{eq:linearized-structure-factor}
\end{equation}
where in the last expression we have assumed $\nu\gg D$ and
\[
 k_g^4=\frac{\beta\,\vct g\!\cdot\!\nabla\overline c}{\nu D}.
\]
For wave vectors perpendicular to the gradient,
\[
 S_{cc}(k)\simeq\frac{\kb T|\nabla\overline c|^2}{\eta D(k^4+k_g^4)}.
\]
Thus $S_{cc}\propto k^{-4}$ for $k\gg k_g$, whereas under stable buoyancy $S_{cc}$ becomes independent of $k$ for $k\ll k_g$.

In the high-Schmidt-number limit with negligible buoyancy, Eq.~\eqref{eq:linearized-structure-factor} reduces to
\begin{equation}
 S_{cc}(\vct k)
 =\frac{\kb T}{\eta D}|\nabla\overline c|^2
 \frac{1-(\widehat{\vct k}\!\cdot\!\widehat{\nabla\overline c})^2}{k^4}.
 \label{eq:kminusfour-structure-factor}
\end{equation}
In the reversible limit $D_0=0$, where $D=\kb T/(6\pi\eta\sigma)$, the previous DFV analysis in~\cite{EyinkJafari2024} gives, for $\sigma\ll r\ll\min(k_g^{-1},L)$,
\begin{equation}
\begin{split}
 C(\vct r)
 &=C_0-\frac{3}{16}\sigma|\nabla\overline c|^2r(2+\sin^2\theta)
 \\
 &=C_0-\frac{\kb T}{32\pi\eta D}|\nabla\overline c|^2r(2+\sin^2\theta),
\end{split}
 \label{eq:eyink-jafari-correlation}
\end{equation}
where $\theta$ is the angle between $\vct r$ and $\nabla\overline c$.  The constant $C_0$ is fixed by the large-scale cut-off and cannot be determined from the local $k^{-4}$ law alone.  Fourier transformation of Eq.~\eqref{eq:eyink-jafari-correlation} gives Eq.~\eqref{eq:kminusfour-structure-factor}. Its solid-angle average is $2/3$ of its value for $\vct k\perp\nabla\overline c$, reproducing the isotropic spectrum of Ref.~\cite{EyinkJafari2022}.

\section{DFV Theory without Gravity}
\label{sec:dfv}

Donev, Fai, and Vanden-Eijnden (DFV)~\cite{DonevFaiVandenEijnden2014} linearize the momentum equation about a liquid at rest while retaining the full concentration advection, including the product of the thermal velocity with \(\delta c\). The starting equations are (\ref{eq:DFV1}) and (\ref{eq:DFV2}), with gravity and inertial advection omitted. Consider tracer particles advected by the smoothed velocity $\vct{\sigma}\star\vct v$. We distinguish the mass fraction $c$ from the tracer density and let $n$ denote the empirical number density of independent tracers with positions $\vct q_i(t)$.  Their Langevin equations are
\[
\begin{gathered}
 \dd\vct q_i=\vct u(\vct q_i,t)\,\dd t+\sqrt{2D_0}\,\dd\vct B_i(t),
 \\
 n(\vct x,t)=\sum_{i=1}^{N}\delta\!\left(\vct q_i(t)-\vct x\right).
\end{gathered}
\]
Applying It\^o's formula to this empirical density and summing over the particles gives the Dean equation~\cite{Dean1996}
\begin{equation}\label{Dean1}
 \partial_t n
 =-\vct u\!\cdot\!\nabla n+D_0\nabla^2n
 +\nabla\!\cdot\!\left(\sqrt{2D_0n}\,\vct W_n\right).
\end{equation}

DFV used the isotropic Fourier filter
\[
 \widehat\sigma(k)
 =\frac{k^2L^2}
 {\sqrt{(1+k^4L^4)(1+k^2\sigma^2)}}
\]
for a system of size $L$. This kernel was chosen so that, in three dimensions and for $L\gg\sigma$, the thermal diffusivity has the conventional Stokes--Einstein coefficient $1/(6\pi)$.  The regularization at separations of order $\sigma$ determines the covariance there and the relation between the filter width and hydrodynamic radius, while the factor containing $L$ suppresses modes at wavelengths comparable to or larger than $L$. In the intermediate range $\sigma\ll r\ll L$, the covariance approaches the Oseen form independently of the smoothing kernel~\cite{DonevFaiVandenEijnden2014,EyinkJafari2022}. Subsequent work~\cite{EyinkJafari2022} also considered the smoother exponential choice
\[
 \widehat\sigma(k)=\exp(-k\sigma/\pi),
\]
with similar qualitative results. The factor $\pi$ gives the same normalization.

In the limit of large Schmidt number $\mathrm{Sc}_0\gg 1$, viscous modes relax on the time scale $(\nu k^2)^{-1}$, much faster than the concentration evolves. Thus we can scale $\eta\mapsto\epsilon^{-1}\eta$, $D_0\mapsto\epsilon D_0$, observing the concentration on the slow time $t\mapsto\epsilon^{-1}t$, so that $\mathrm{Sc}_0=O(\epsilon^{-2})$.  Adiabatic elimination of the fast velocity modes in the large-$\mathrm{Sc}_0$ limit gives a Gaussian, white-in-time thermal velocity; see Appendix A in \cite{DonevFaiVandenEijnden2014} or  Appendix B in \cite{EyinkJafari2022}. The effective velocity and its covariance are defined in Sec.~\ref{DFV_Theory}. Here $\mathsf G$ is the steady Oseen tensor with unit viscosity.
The stochastic mass-flux term is carried through unchanged in the DFV mode elimination with no contribution to the stochastic drift or the enhanced diffusivity generated by eliminating the fast velocity modes (Appendix A of Ref.~\cite{DonevFaiVandenEijnden2014}). We omit this term below to isolate the concentration fluctuations generated by advection by $\vct w$. With gravity set to zero, the Stratonovich and It\^o equations are Eqs.~\eqref{Kraichnan1} and \eqref{eq:dfv-ito-gravity} (with $\vct g=0$), respectively.
For a prescribed realization of $\vct w$, the Kraichnan equation is linear in $c$, with multiplicative stochastic advection. In It\^o form, the stochastic integral has zero mean.  Therefore
\begin{equation}
 \partial_t\overline c
 =\nabla\!\cdot\!\left(\vct D\nabla\overline c\right),
 \qquad \overline c=\avg c.
 \label{eq:dfv-mean-fick}
\end{equation}
Thus we recover Fick's law for the ensemble mean with the renormalized diffusivity defined in Sec.~\ref{DFV_Theory}.

In an unbounded homogeneous isotropic fluid, $\vct D=D\vct I$ and the diffusion term becomes $D\nabla^2$.  The covariance at separations $r\gg\sigma$ is the Oseen form
\begin{equation*}
 R_{ij}(\vct r)
 =\frac{\kb T}{4\pi\eta r}
 \left(\delta_{ij}+\frac{r_ir_j}{r^2}\right).
\end{equation*}
For an isotropic filter, $\vct D_{\rm th}=D_{\rm th}\vct I$. With $\sigma$ identified with the hydrodynamic radius, the DFV normalization gives the Stokes--Einstein diffusivity in Sec.~\ref{DFV_Theory}.
A filter with a different normalization changes the order-one numerical coefficient; the DFV and exponential filters quoted above are normalized to reproduce $1/(6\pi)$. In liquids, the argument is that $D_0$ can be much smaller than $D_{\rm th}$ and can be set to zero without changing the mesoscopic behavior---a reversible stochastic diffusion.  Equation~\eqref{Kraichnan1} is then pure Stratonovich advection by a divergence-free random velocity.  The flow map is volume preserving and invertible: reversing the stochastic flow recovers the initial concentration field without molecular diffusion.  Fine-grained scalar variance is conserved in each realization.  The ensemble average nevertheless obeys the irreversible Fick equation \eqref{eq:dfv-mean-fick}, with dissipation arising from averaging over the stochastic flow. With $D_0=0$, every one-point moment is transported by the same one-particle diffusion process.  In a homogeneous fluid,
\[
 \partial_t\avg{c^n}=D\nabla^2\avg{c^n},
 \qquad n=1,2,\ldots .
\]
The one-point moments are determined exactly from the initial concentration field.

To see how the giant fluctuations arise in the DFV theory, we write
\[
 c(\vct x,t)=\overline c(\vct x,t)+\delta c(\vct x,t),
 \qquad \avg{\delta c}=0.
\]
For zero gravity, the It\^o equation for the fluctuation is
\begin{equation}
 \partial_t\delta c
 =-\vct w\!\cdot\!\nabla\overline c
  -\vct w\!\cdot\!\nabla\delta c
  +\nabla\!\cdot\!(\vct D\nabla\delta c).
 \label{eq:dfv-fluctuation-no-gravity}
\end{equation}
where the products with $\vct w$ are understood as It\^o stochastic integrals.  The first stochastic term generates nonequilibrium fluctuations by thermal advection across the mean gradient, whereas the second describes the advection of these fluctuations (neglected in linearized FHD). Because the velocity is white in time (Kraichnan velocity), the equal-time correlation hierarchy closes.  For
the two point correlation function $ C(\vct x_1,\vct x_2,t)
 =\avg{\delta c(\vct x_1,t)\delta c(\vct x_2,t)}$, we find:
\begin{align}
 \partial_t C
 &=D_0(\nabla_1^2+\nabla_2^2)C
 +\frac12\sum_{a,b=1}^{2}
 \partial_{x_a^i}\!\left[
 R_{ij}(\vct x_a,\vct x_b)
 \partial_{x_b^j}C\right]
 \nonumber\\
 &+R_{ij}(\vct x_1,\vct x_2)
 \partial_{x_1^i}\overline c(\vct x_1,t)
 \partial_{x_2^j}\overline c(\vct x_2,t).
 \label{eq:dfv-connected-correlation}
\end{align}
The last term is the source of correlations due to thermal advection of the mean concentration at the two points. For a stationary uniform mean gradient and $D_0=0$, the previous DFV analysis~\cite{EyinkJafari2024} gives the correlation for $r\gg\sigma$ in Eq.~\eqref{eq:eyink-jafari-correlation}, whose Fourier transform recovers Eq.~\eqref{eq:kminusfour-structure-factor} for $k\sigma\ll1$.

\section{DFV Theory with Gravity}
\label{Buoyancy_DFV}

The linearized momentum equation is
\[
\begin{gathered}
 \rho\,\partial_t\vct v
 =-\nabla p+\eta\nabla^2\vct v
 +\rho\beta c\,\vct g
 +\sqrt{2\eta\kb T}\,\nabla\!\cdot\!\vct{\mathcal W},
 \\
 \nabla\!\cdot\!\vct v=0.
\end{gathered}
\]
The Stratonovich and It\^o equations obtained after eliminating the fast velocity modes are Eqs.~\eqref{eq:main1} and \eqref{eq:dfv-ito-gravity}, respectively. DFV use the opposite sign convention for the buoyancy force, \(-\rho\beta c\,\vct g\).

In the expansion of the buoyancy term in Sec.~\ref{DFVgravity}, the last term is quadratic in \(\delta c\).  Its average appears in the exact mean equation, while its fluctuation about that average appears in the exact equation for \(\delta c\).  Multiplying by a second concentration fluctuation and averaging, we obtain a third concentration moment, hence the full hierarchy with gravity is not closed at second order.

To obtain the closed hierarchy used for the mean concentration and two-point statistics, we retain the first three terms, neglecting the quadratic buoyancy contribution
\[
 \big[(\mathsf G_\sigma\star\delta c)\vct g\big]\!\cdot\!\nabla\delta c.
\]
Both thermal-advection terms are retained.  The approximation is used only at length scales \(\ell\gg\sigma\).  In the previous study of planar free diffusion~\cite{Bussolettietal2026}, the leading two-point correlation was first order in \(\sigma\), whereas the connected three-point correlation was second order in \(\sigma\). With this scaling, the neglected quadratic buoyancy term contributes to the two-point equation at relative order \(\sigma/\ell\). We assume this expansion in \(\sigma/\ell\) in the spherical calculation; it may fail at separations of order \(\sigma\) or under strong instability. The quadratic buoyancy term contributes to the leading gravitational correction to the third cumulant. The corresponding fourth-moment contributions are retained to leading order in $\sigma/\ell$ in Appendix \ref{sec:nongaussian-planar-gravity}.
The resulting mean and fluctuation equations are Eqs.~\eqref{eq:dfv-mean-gravity} and \eqref{eq:dfv-fluctuation-gravity}.
Setting \(\vct g=0\) recovers Eq.~\eqref{eq:dfv-fluctuation-no-gravity}.  

For a planar mean \(\overline c(z,t)\) with \(\vct g\parallel\widehat{\vct z}\), the mean buoyancy force is a gradient and is removed by the pressure projection.  After linearizing the buoyancy term, the mean therefore obeys Fick's equation. Consider first a spatially uniform mean concentration gradient $\vct b=\nabla\overline c$ parallel to gravity, with $\beta\vct g\cdot\vct b>0$. We take $\beta$ constant, as in the Boussinesq equations above, and $\vct D=D\vct I$. The fluctuation equation then contains only the two thermal-advection terms, ordinary diffusion and the linear buoyancy term. For the homogeneous connected pair correlation $C(\vct r,t)$, with $\vct r=\vct x_1-\vct x_2$, It\^o's product rule gives
\begin{align*}
 \partial_t C={}&2D\nabla_{\vct r}^2 C
 -R_{ij}(\vct r)\partial_{r_i}\partial_{r_j}C
 +R_{ij}(\vct r)b_i b_j\\
 &-\frac{2\beta}{\nu}b_i g_j
 (G_{\sigma,ij}\star C)(\vct r,t).
\end{align*}
Here the isotropic filter and the Oseen tensor are even in $\vct r$, so the two buoyancy contributions are equal. The term involving derivatives of $C$ arises from advection of $\delta c$ by $\vct w$. For $\sigma\ll r\ll L$, its coefficient relative to ordinary diffusion is of order $D_{\rm th}\sigma/(Dr)$. We neglect this term in calculating the two-point spectrum to leading order in $\sigma/r$.

With the Fourier convention $\widehat f(\vct k)=\int\dd^3r\,e^{-i\vct k\cdot\vct r}f(\vct r)$, define $S_{cc}(\vct k,t)=\widehat C(\vct k,t)$. In the hydrodynamic range $L^{-1}\ll k\ll\sigma^{-1}$, the filters approach unity and
\[
 \widehat G_{\sigma,ij}(\vct k)\simeq\frac{P_{ij}(\vct k)}{k^2},
 \qquad P_{ij}=\delta_{ij}-\widehat k_i\widehat k_j,
\]
\[
 \widehat R_{ij}(\vct k)\simeq\frac{2\kb T}{\eta k^2}P_{ij}(\vct k).
\]
Writing $A=1-(\widehat{\vct k}\cdot\widehat{\vct b})^2$, where $\widehat{\vct b}=\vct b/|\vct b|$, we have $b_iP_{ij}b_j=|\vct b|^2 A$ and $b_iP_{ij}g_j=(\vct b\cdot\vct g)A$. The Fourier-transformed pair equation is therefore
\begin{align*}
 \partial_t S_{cc}={}&-2\left[Dk^2+
 \frac{\beta\vct g\cdot\vct b}{\nu k^2}A\right]S_{cc}\\
 &+\frac{2\kb T}{\eta k^2}|\vct b|^2 A.
\end{align*}
For stable stratification the relaxation rate is positive for $k>0$. For an imposed stationary mean gradient, setting $\partial_t S_{cc}=0$ and dividing the source by twice the relaxation rate gives
\begin{equation}
 \begin{gathered}
 S_{cc}(\vct k)\simeq
 \frac{\kb T}{\eta D}|\vct b|^2
 \frac{A}{k^4+k_g^4 A},\\
 k_g^4=\frac{\beta\vct g\cdot\vct b}{\nu D}.
 \end{gathered}
 \label{eq:dfv-gravity-stationary-spectrum}
\end{equation}
The gravitational cutoff follows by balancing the diffusive and buoyant relaxation rates: $k^4=k_g^4 A$. For horizontal wave vectors $A=1$, this gives $k=k_g$. For fixed $A>0$, the spectrum crosses from $k^{-4}$ to the value for $k^4\ll k_g^4 A$, $\kb T|\vct b|^2/(\rho\beta\vct g\cdot\vct b)$, provided the crossover lies within the hydrodynamic range. For $A=0$ the thermal source vanishes. At finite Schmidt number, eliminating the fast velocity modes additionally requires viscous relaxation to be fast compared with buoyancy, i.e., $\nu k^2\gg\sqrt{\beta\vct g\cdot\vct b\,A}$.

Equation~\eqref{eq:dfv-gravity-stationary-spectrum} agrees with Eq.~\eqref{eq:structure} and the high-Schmidt-number limit of Eq.~\eqref{eq:linearized-structure-factor}, since $\rho(\nu+D)\simeq\eta$. In free diffusion the mean gradient varies in space and time. At wavelengths much shorter than the diffusion-layer thickness, $k\sqrt{D(t+\tau)}\gg1$, the spectral evolution equation applies locally with $\vct b(t)=\widehat{\vct z}\,\partial_z\overline c(0,t)$, yielding Eq.~\eqref{eq:planar-gravity-spectrum-evolution} without assuming a stationary mean concentration gradient. The stationary spectrum describes the local quasi-steady limit only when the mode relaxation is fast compared with the evolution of the mean gradient.

\section{Free Diffusion with Planar Interface}
\label{sec:bussoletti}
Following the previous analysis of planar free diffusion~\cite{Bussolettietal2025}, we consider an unbounded three-dimensional liquid with the mean concentration profile given in Sec.~\ref{Eyink-Jafari_Bussoletti}. The initial profile corresponds to a sharp step allowed to diffuse from the virtual time $-\tau$ to $0$.

In that work, we set $D_0=0$ and inserted this mean field into the exact closed DFV equation~\eqref{eq:dfv-connected-correlation}.  The correlation is generated by the source
\[
 R_{ij}(\vct x_1-\vct x_2)
 \partial_{x_1^i}\overline c(\vct x_1,t)
 \partial_{x_2^j}\overline c(\vct x_2,t).
\]
For a pair centered on the interface, let $r=|\vct x_1-\vct x_2|$ and let $\theta$ be the angle between the separation and the $z$-axis.

At short times and large separations, the differential terms acting on $C$ are smaller than the source by powers of $Dt/r^2$.  Integrating the source directly in time, we obtained, for an initially smooth concentration profile,
the early-time correlation in Sec.~\ref{Eyink-Jafari_Bussoletti}, for $Dt\lesssim\sigma^2\ll r^2\ll D\tau$.
These conditions are sufficient; the approximation neglecting diffusion of $C$ more generally requires $Dt\ll r^2$ and $t\ll\tau$ at separations $r\gg\sigma$. Its Fourier transform is
\[
 S_{cc}(\vct k,t)
 \simeq
 \frac{2\kb T}{\eta}\,
 t\,|\nabla\overline c(0,0)|^2
 \frac{1-(\widehat{\vct k}\!\cdot\!\widehat{\vct z})^2}{k^2}.
\]
The Lagrangian Monte Carlo calculation in~\cite{Bussolettietal2025} verified this asymptotic result.  This early-time regime requires $\tau>0$.

For $\sigma\ll r\ll\sqrt{Dt}$ at long times, the mean gradient varies little across the pair and the relaxation time of the correlation is short compared with the time over which the mean concentration gradient varies.  The quasi-steady solution obtained in~\cite{EyinkJafari2024} then gives
the quasi-steady correlation in Sec.~\ref{Eyink-Jafari_Bussoletti},
with the corresponding spectrum
\[
 S_{cc}(\vct k,t)
 \simeq
 \frac{\kb T}{\eta D}|\nabla\overline c(0,t)|^2
 \frac{1-(\widehat{\vct k}\!\cdot\!\widehat{\vct z})^2}{k^4}.
\]

\subsection{Analytical derivation of the $t^{-1/2}$ decay}

We derive analytically the $t^{-1/2}$ decay obtained from self-similarity and Monte Carlo data in the previous work~\cite{Bussolettietal2025}.  On the scale $r\sim\sqrt{Dt}$, the term $R_{ij}(\vct x_1-\vct x_2)\partial_{x_1^i}\partial_{x_2^j}C$ is smaller than ordinary diffusion by $\sigma/\sqrt{Dt}$.  To leading order one may therefore use
\[
 \partial_t\delta c
 =D\nabla^2\delta c-\vct w\!\cdot\!\nabla\overline c.
\]
For a sharp initial interface, $\tau=0$, the mean gradient is
\[
 \partial_z\overline c(z,s)
 =\frac{c_0}{\sqrt{4\pi Ds}}
 \exp\!\left(-\frac{z^2}{4Ds}\right).
\]
Duhamel's formula, together with the Oseen covariance of $\vct w$, gives
\[
\begin{aligned}
 C_{\rm out}(\vct 0,t)&
 =\frac{\kb T c_0^2}{2\pi\eta Dt}
 \int_0^t\!\dd s
 \int\!\frac{\dd^3k}{(2\pi)^3}
 \frac{k_\perp^2}{k^4}
 \\
 &\times\exp\!\left[-2D(t-s)k_\perp^2
 -\frac{2Ds(t-s)}{t}k_z^2\right].
\end{aligned}
\]
Rescaling $s$ by $t$ and $\vct k$ by $(Dt)^{-1/2}$ gives the $t^{-1/2}$ law directly.  Writing $u=s/t$ and $\mu=k_z/k$, radial integration gives the dimensionless integral
\[
 \begin{aligned} I&=\frac{1}{8\sqrt{2}\pi^{3/2}}
 \int_0^1\!\dd u\int_{-1}^{1}\!\dd\mu\,
 \frac{1-\mu^2}{\sqrt{(1-u)[1-(1-u)\mu^2]}}
 \\ &=\frac{4\ln2-1}{16\sqrt{2\pi}}.\end{aligned}
\]
The Stokes--Einstein relation then yields
\[
 C_{\rm out}(\vct 0,t)
 \simeq
 \frac{3(4\ln2-1)}{16\sqrt{\pi}}
 \frac{c_0^2\sigma}{\sqrt{2Dt}}
 \simeq0.188\,\frac{c_0^2\sigma}{\sqrt{2Dt}}.
\]
The coefficient $0.188$ agrees with the numerical value $0.19$ obtained from self-similarity in the previous work~\cite{Bussolettietal2025}.  For $D_0=0$ and a sharp initial step, each realization takes only the values $0$ and $c_0$, so at the mid-plane
\[
 \avg{\delta c(\vct 0,t)^2}
 =\overline c(\vct 0,t)\,[c_0-\overline c(\vct 0,t)]
 =\frac{c_0^2}{4}.
\]
The exact correlation must therefore connect $\avg{(\delta c)^2}$ of order $c_0^2$ to $C_{\rm out}(\vct 0,t)$ of order $\sigma c_0^2/\sqrt{Dt}$ at small separations where the regularization of the velocity covariance must be retained.

\subsection{Effects of buoyancy}

The equation for the local structure factor with gravity follows from Appendix~\ref{Buoyancy_DFV} and is given by Eq.~\eqref{eq:planar-gravity-spectrum-evolution}, with solution~\eqref{eq:planar-gravity-spectrum-solution}. The zero-gravity short-time result is recovered when
\[
 \frac{D}{k^2}\int_0^t k_g^4(s)\,\dd s\ll1
\]
(up to the angular factor). For $\tau>0$ and $t\ll\tau$, this reduces to $Dk_g^4(0)t/k^2\ll1$. The gravitational crossover and the validity of the local approximation are discussed in Sec.~\ref{sec:planar-gravity}.

\section{Non-Gaussianity for weak concentration gradients}
\label{sec:nongaussian-planar-gravity}

The non-Gaussian multipoint statistics found in ~\cite{Bussolettietal2026} arise from the advection of $\delta c$ by $\vct w$, represented by the term $-\vct w\!\cdot\!\nabla\delta c$. Stable buoyancy introduces a deterministic buoyancy driven flow without eliminating this term.

We consider stable stratification throughout this appendix.

\subsection{Non-Gaussianity as $|\nabla\overline c(0,0)|\to0$}\label{sec:ng-weak-gradient}

For independent, identically distributed random variables $X_i$ with finite mean $\mu$ and variance $s^2$,
\[
 \frac{1}{s\sqrt N}\sum_{i=1}^{N}(X_i-\mu)
 \xrightarrow{d}\mathcal N(0,1).
\]
Macroscopic fluctuation theory~\cite{BertiniEtAl2015} interprets Fick's equation as a law of large numbers in a hydrodynamic scaling limit, with concentration fluctuations appearing as central-limit corrections. Since microscopic concentration gradients become weak in this limit, this interpretation leads naturally to Gaussian fluctuation statistics.

Previous work~\cite{Bussolettietal2026} found a different result for multipoint concentration fluctuations. For weak initial gradients,
\[
 C_{12}\propto |\nabla\overline c(0,0)|^2,
 \qquad
 C_{123}\propto |\nabla\overline c(0,0)|^3,
\]
The three-point skewness defined in Eq.~\eqref{eq:nongaussian-summary-skewness}
remains nonzero as $|\nabla\overline c(0,0)|\to0$. Numerically, it reaches a maximum of order $10^{-2}$ and becomes independent of the preparation time $\tau$ as $\tau\to\infty$ with $c_0$ fixed. The single-point concentration becomes Gaussian in the same limit, whereas the multipoint statistics retain a nonzero skewness~\cite{Bussolettietal2026}. The central limit theorem requires independence, or sufficiently weak dependence, between the variables being averaged.  

Choose the $z$-axis along gravity and take the stable orientation,
\[
 \beta(\vct g\!\cdot\!\widehat{\vct z})\,\partial_z\overline c>0.
\]
For a planar mean profile, the force $\rho\beta\overline c(z,t)\vct g$ is a pressure gradient and its incompressible Stokes response vanishes. The exact mean equation still contains the flux produced by correlations between concentration fluctuations and their buoyancy driven flow. Let
\[
 \ell(t)=\sqrt{D(t+\tau)},
 \qquad
 \mathrm{Ra}_{\ell}=\frac{|\beta|\,|\vct g|\,c_0\ell^3}{\nu D}.
\]
Before the gravitational cut-off develops, the ratio of this flux to the diffusive flux is of order $(\sigma/\ell)\mathrm{Ra}_{\ell}$. When $\mathrm{Ra}_{\ell}\gg1$, the zero-gravity $k^{-4}$ range is cut off at $k_g$ and the ratio is instead of order $\sigma k_g$. The first estimate is small for $\mathrm{Ra}_{\ell}\lesssim1$. The second is small in the hydrodynamic range $k_g\sigma\ll1$. Thus the flux due to correlations between concentration and buoyancy driven velocity fluctuations gives only a small correction to the mean throughout the stable regime, and the mean concentration is taken to be the error-function profile. Within this accuracy the fluctuation equation is
\begin{align}
{}& \partial_t\delta c=D\nabla^2\delta c
 -\vct w\!\cdot\!\nabla\overline c
 -\vct w\!\cdot\!\nabla\delta c
 \nonumber\\
 &-\frac{\rho\beta}{\eta}
 \big[(\mathsf G_\sigma\star\delta c)\vct g\big]
 \!\cdot\!\nabla\overline c
 \nonumber\\
 &-\frac{\rho\beta}{\eta}
 \left\{
 \big[(\mathsf G_\sigma\star\delta c)\vct g\big]
 \!\cdot\!\nabla\delta c
 -\avg{
 \big[(\mathsf G_\sigma\star\delta c)\vct g\big]
 \!\cdot\!\nabla\delta c}
 \right\}.
 \label{eq:ng-planar-fluctuation}
\end{align}
The last line contains two concentration fluctuations in the buoyancy advection. Its contribution is higher order in the leading two-point equation. In the equation for the third cumulant, however, it enters at the same order in gravity as the linear buoyancy term.

The mean gradient can be weakened in two ways. First, let the concentration gradient be multiplied by a parameter $\varepsilon$ while the profile shape is kept fixed. Then
\[
 \nabla\overline c=\varepsilon\nabla\overline c^{(1)},
 \qquad
 \delta c=\varepsilon\delta c^{(1)}+O(\varepsilon^2).
\]
Both buoyancy terms in Eq.~\eqref{eq:ng-planar-fluctuation} are then $O(\varepsilon^2)$, whereas the two DFV thermal-advection terms are $O(\varepsilon)$. Hence
\[
 C_{12}=\varepsilon^2 C_{12}^{(0)}+O(\varepsilon^3),
 \qquad
 C_{123}=\varepsilon^3 C_{123}^{(0)}+O(\varepsilon^4),
\]
and
\begin{equation}
 \mathcal S_{123}=\mathcal S_{123}^{(0)}+O(\varepsilon).
 \label{eq:ng-small-contrast}
\end{equation}
This ordering applies to the limit $|\nabla\overline c(0,0)|\to0$ at fixed profile shape. In a layer of finite horizontal extent the correction in Eq.~\eqref{eq:ng-small-contrast} is $O(\varepsilon)$. In an ideal horizontally unbounded layer, modes with $k_\perp\sqrt{D(t+\tau)}\ll1$ may supply an additional factor $\ln(1/\varepsilon)$, suggesting a correction of order $\varepsilon\ln(1/\varepsilon)$, without a uniform bound.

Previous work~\cite{Bussolettietal2026} kept $c_0$ fixed while $\tau\to\infty$. The layer then broadens as the local gradient decreases, and the nonlocal Stokes response samples an increasing range of scales. The effect of buoyancy over time $t$ becomes of order one at the length
\begin{equation}
 r_g(t)=
 \left[
 \frac{\nu}
 {\beta(\vct g\!\cdot\!\widehat{\vct z})
 \partial_z\overline c(0,t)\,t}
 \right]^{1/2},
 \label{eq:ng-dynamic-length}
\end{equation}
and for $r\ll r_g(t)$, the wavenumbers responsible for the variation of the correlation across a fixed triangle are essentially unchanged. The long-wavelength part of the pair correlation may already change because it contains displacements common to the points on scales between the triangle and the layer thickness. Over the values of $\tau$ used in Ref.~\cite{Bussolettietal2026}, this gives an almost gradient-independent correction whose magnitude remains very small. When the gravity length exceeds every scale contributing to a fixed pair, the fraction of the zero-gravity correlation removed by buoyancy scales as
\[
 \frac{\max[r,\sqrt{Dt}]}{r_g(t)}
 \propto |\partial_z\overline c(0,t)|^{1/2},
\]
where $r$ is the pair separation. At the times used in Ref.~\cite{Bussolettietal2026}, $r>\sqrt{Dt}$ and the pair correlation has not yet reached the late-time form, Eq.~\eqref{eq:ng-Cout-zero}. At fixed separations $r\gg\sigma$ and fixed observation times, this scaling suggests recovery of the zero-gravity skewness as the gradient decreases. The limit $\tau\to\infty$ with $c_0$ fixed is nonuniform: the Rayleigh number $\mathrm{Ra}_{\ell}$ grows as $\tau^{3/2}$. In both limits, the three-point skewness can remain nonzero even as the third cumulant vanishes.

\subsection{Three-point equation at finite stable buoyancy}\label{sec:ng-three-point}

Let us first consider the constant-gradient regime used in the analytical calculation of Ref.~\cite{Bussolettietal2026}. The triangle lies well inside the interfacial layer and $t\ll\tau$, so that
\[
 G_0=\partial_z\overline c(0,t)
\]
is constant to leading order over the triangle and during the time considered. For $k\sigma\ll1$, the leading pair spectrum obeys
\begin{equation}
 \partial_tS_{cc}(\vct k,t)
 =-2[Dk^2+\gamma(\vct k)]S_{cc}(\vct k,t)+Q(\vct k),
 \label{eq:ng-pair-spectrum}
\end{equation}
with
\begin{align}
 \gamma(\vct k)
 &=\frac{\beta(\vct g\!\cdot\!\widehat{\vct z})G_0}{\nu k^2}
 \left(1-\frac{k_z^2}{k^2}\right),
 \nonumber\\
 Q(\vct k)
 &=\frac{2\kb T G_0^2}{\eta k^2}
 \left(1-\frac{k_z^2}{k^2}\right).
 \label{eq:ng-gamma-Q}
\end{align}
The gravitational cutoff in Eq.~\eqref{eq:dfv-gravity-stationary-spectrum} shows that stable gravity acts first on the largest fluctuations.

The calculation of the third cumulant requires the leading part of the quadratic buoyancy term. Multiplying the last line of Eq.~\eqref{eq:ng-planar-fluctuation} by two further concentration fluctuations produces a fourth moment. Subtraction of the mean part leaves
$$
 \avg{\delta c_y\delta c_p\delta c_q\delta c_r}
 -C_{yp}C_{qr}
 \simeq C_{yq}C_{pr}+C_{yr}C_{pq}.
$$
The two products of pair correlations on the right have the same order in gravity as the direct damping of $C_{123}$ and must be retained. The connected fourth cumulant is higher order in the DFV correlation equations for $r_{pq}\gg\sigma$ and is neglected here.

Define the bispectrum by
\[
 \avg{\widehat{\delta c}(\vct k_1,t)
 \widehat{\delta c}(\vct k_2,t)
 \widehat{\delta c}(\vct k_3,t)}
 =(2\pi)^3\delta(\vct k_1+\vct k_2+\vct k_3)B.
\]
For each cyclic triple $(p,q,r)=(1,2,3),(2,3,1),(3,1,2)$, let
\[
 A_{pq}
 =\frac{\widehat{\vct z}\!\cdot\!
 [\bI-\widehat{\vct k}_q\widehat{\vct k}_q]
 \!\cdot\!\vct k_p}{k_q^2}.
\]
The leading large-separation equation is
\begin{widetext}
\begin{align}
 \partial_tB={}&-
 \sum_{j=1}^{3}[Dk_j^2+\gamma(\vct k_j)]B
 \nonumber\\
 &+\frac{2i\kb T G_0}{\eta}
 \sum_{\mathrm{cyc}(p,q,r)}
 A_{pq}\,[S_{cc}(\vct k_r,t)-S_{cc}(\vct k_p,t)]
 \left[1-\frac{\gamma(\vct k_q)S_{cc}(\vct k_q,t)}{Q(\vct k_q)}\right].
 \label{eq:ng-bispectrum}
\end{align}
\end{widetext}
The first line contains diffusion and the direct buoyant damping of each Fourier component. The difference of pair spectra is the Fourier representation of the six zero-gravity DFV source terms. A spatially uniform velocity translates the three points together and cancels from this difference; a third cumulant is produced by relative motion. The factor in square brackets comes from the two products of pair correlations from the quadratic buoyancy term.

For constant $G_0$ and a deterministic initial concentration,
\[
 S_{cc}(\vct k,t)
 =\frac{Q(\vct k)}{2[Dk^2+\gamma(\vct k)]}
 \left\{1-e^{-2[Dk^2+\gamma(\vct k)]t}\right\},
\]
so that, for stable buoyancy and modes with $Q>0$,
\begin{equation}
 \frac12\leq
 1-\frac{\gamma S_{cc}}{Q}
 \leq1.
 \label{eq:ng-source-bound}
\end{equation}
Equation~\eqref{eq:ng-source-bound} follows from the constant-gradient problem. It also holds approximately for wavelengths shorter than the evolving layer thickness, where the local equation is valid and the gradient changes little during the relaxation time of the mode. Wavelengths comparable with or longer than the layer thickness require the full inhomogeneous pair and three-point equations, and Eq.~\eqref{eq:ng-source-bound} gives no information about the sign of the sum of their source terms.

 The spectrum approaches its zero-gravity form for $k\gg k_g$; the analogous bispectrum statement requires all three wavenumbers of the triad to be large compared with $k_g$. Triads containing wavenumbers above and below $k_g$ require separate analysis. For $k^4\ll k_g^4(1-\hat k_z^2)$, the pair spectrum becomes nearly independent of $k$. The differences of pair spectra then become small and the production of large-scale three-point correlations is suppressed. The denominator in Eq.~\eqref{eq:nongaussian-summary-skewness} remains more sensitive to the largest correlated scales.

\subsection{Small triangles and gravity}

For separations much shorter than the gravity length, the quasi-steady pair correlation near the center of the layer has the form
\[
 C_{pq}=C_{\rm out}(Z_{pq},t)
 -\frac{3}{16}\sigma |G_0|^2 r_{pq}
 (2+\sin^2\theta_{pq})+\cdots,
\]
where $Z_{pq}$ is the mean height of the pair. The six sources of $C_{123}$ contain derivatives with respect to the pair separation, its orientation, and its mean height. The height derivative becomes important when $C_{\rm out}(Z,t)$ varies across the layer, as it does for $t\gg\tau$. Reflection symmetry at the mid-plane makes $C_{\rm out}$ an even function of $Z$, and hence $\partial_ZC_{\rm out}=0$ there. For triangles in the central part of the layer, $|Z|\ll\ell(t)$, a smooth $C_{\rm out}(Z,t)$ varying on the scale $\ell(t)$ gives a relative height contribution of order $L_{\rm corr}|Z|/\ell(t)^2$, where $L_{\rm corr}$ is the length setting the magnitude of $C_{\rm out}$. This reduces to $|Z|/\ell(t)$ when $L_{\rm corr}\sim\ell(t)$. Under this restriction, and when
\[
 \sigma\ll r_{pq}\ll k_g^{-1},
\]
the source of $C_{123}$ due to advection of $\delta c$ by $\vct w$ approaches its zero-gravity form. The third cumulant also depends on its propagation, which may sample gravity-dominated scales. Gravity may already change the pair correlations in the denominator of Eq.~\eqref{eq:nongaussian-summary-skewness}. For off-center triangles, $\partial_Z C_{\rm out}$ is comparable with the derivative of the term proportional to $r_{pq}$. Gravity then changes the numerator at leading order. In the homogeneous regime $t\ll\tau$, $C_{\rm out}$ is independent of height and the mid-plane restriction is unnecessary. Integrating the zero-gravity constant-gradient transient spectrum from Eq.~\eqref{eq:ng-pair-spectrum} over wave vectors gives $C_{\rm out}\simeq 2\sqrt{2/\pi}\,\sigma |G_0|^2\sqrt{Dt}$ in the reversible limit, with coefficient $1.60$; the late-time value used below is $1.67$.

At zero gravity and $t\gg\tau$, Appendix~D gives
\begin{equation}
 C_{\rm out}^{(0)}
 \simeq1.67\,\sigma |G_0|^2\sqrt{Dt}.
 \label{eq:ng-Cout-zero}
\end{equation}
After the stable gravitational cut-off has developed, $k_g\sqrt{Dt}\gg1$, the quasi-steady spectrum gives
\begin{align}
 C_{\rm out}^{(g)}
 &\simeq
 \frac{3}{2\sqrt2}
 \left\langle(1-\widehat k_z^2)^{3/4}\right\rangle
 \frac{\sigma |G_0|^2}{k_g}
 \nonumber\\
 &\simeq0.762\,\frac{\sigma |G_0|^2}{k_g},
 \label{eq:ng-Cout-gravity}
\end{align}
where the angle brackets denote an average over wave-vector directions. For a small triangle centered near the mid-plane, whose three pair correlations are dominated by $C_{\rm out}^{(g)}$ and whose zero-gravity third cumulant is nonzero, assuming the leading third cumulant remains approximately unchanged by buoyancy,
\begin{equation}
 \frac{|\mathcal S_{123}^{(g)}|}
 {|\mathcal S_{123}^{(0)}|}
 \simeq
 \left(\frac{C_{\rm out}^{(0)}}{C_{\rm out}^{(g)}}\right)^{3/2}
 \simeq
 \left[2.19\,k_g\sqrt{Dt}\right]^{3/2}.
 \label{eq:ng-skewness-enhancement}
\end{equation}
Geometry-dependent corrections become important near $r_{pq}\sim k_g^{-1}$, for off-center triangles, and for configurations whose zero-gravity third cumulant is close to zero.

At the times used in Ref.~\cite{Bussolettietal2026}, the cut-off in Eq.~\eqref{eq:ng-Cout-gravity} has not yet developed. The pair correlation $C_{pq}$ contains contributions from displacements common to the points at scales larger than the triangle. Two ranges contribute to this early correction. Three-dimensional fluctuations with sizes between $r$ and $\ell(t)$ give an order-one contribution dominated by the layer scale. Displacements with horizontal wavelengths between $\ell(t)$ and the horizontal system size supply the logarithm. Consequently,
\begin{equation}
 \frac{|\Delta C_{pq}|}{C_{pq}}
 \sim
 \frac{|\beta|\,|\vct g|\,c_0 r t}{\nu}
 \left[
 A+B\ln\!\left(\frac{L_{\rm eff}}{\ell(t)}\right)
 \right],
 \label{eq:ng-early-correction}
\end{equation}
where $A$ and $B$ are order-one coefficients in this scaling estimate and
\[
 L_{\rm eff}=\min\!\left[L,\frac{\nu}{|\beta|\,|\vct g|\,c_0t}\right].
\]
The logarithmic term is present only when $L_{\rm eff}>\ell(t)$. With $\sigma=10\,\mathrm{nm}$, $r=50\sigma=0.5\,\mu\mathrm m$, $D=2.2\times10^{-11}\,\mathrm{m^2\,s^{-1}}$, $t=4\,\mathrm{ms}$, $\nu=10^{-6}\,\mathrm{m^2\,s^{-1}}$, $\beta c_0=10^{-3}$, $g=9.81\,\mathrm{m\,s^{-2}}$, and $L\simeq1\,\mathrm{cm}$, Eq.~\eqref{eq:ng-early-correction} gives an order-of-magnitude relative correction of $10^{-5}$--$10^{-4}$ for order-one coefficients. The correction decreases mildly as $\tau$ increases because the layer becomes thicker. Gravity is negligible in the simulations of Ref.~\cite{Bussolettietal2026}. The estimate includes contributions from scales larger than the triangle.

With the same physical parameters, $k_g\sqrt{Dt}\sim1$ after roughly $18\,\mathrm{s}$, when the layer is about $20\,\mu\mathrm m$ thick. Beyond this time Eq.~\eqref{eq:ng-skewness-enhancement} estimates the skewness enhancement under the assumptions stated above. Large triangles enter the crossover and gravity-dominated ranges.

\subsection{Large-scale concentration fluctuations}

For separations $r_{pq}\gtrsim k_g^{-1}$, the suppression of three-point correlations for nonvertical modes was discussed in Appendix~\ref{sec:ng-three-point}.

Let $\xi_g=k_g^{-1}$ and let $\ell$ be the thickness of the diffusing layer. If the spatial averaging size $L_{\rm av}$ satisfies
\[
 \xi_g\ll L_{\rm av}\ll\ell,
\]
the averaging samples a three-dimensional volume and the three-point skewness is expected to scale as
\[
 \left(\frac{\xi_g}{L_{\rm av}}\right)^{3/2}.
\]
For an averaging region much wider than the layer, $L_{\rm av}\gg\ell$, the number of effectively independent regions grows as the area times the finite layer thickness, and the corresponding estimate is
\[
 \frac{\xi_g}{L_{\rm av}}
 \left(\frac{\xi_g}{\ell}\right)^{1/2}.
\]
The estimates require integrable connected correlations and exclude the nearly vertical modes for which the buoyancy factor vanishes. If gravitational suppression produces a finite effective correlation volume, these estimates predict approximately Gaussian statistics of the spatially averaged concentration. The weak-gradient limit assumed in macroscopic fluctuation theory contains no such cut-off.

The DFV equation obtained after eliminating the fast velocity modes also requires viscous relaxation to remain faster than buoyancy dynamics,
\[
 \nu k^2\gg\sqrt{\beta(\vct g\!\cdot\!\widehat{\vct z})G_0},
 \qquad
 k\gg k_g\,\mathrm{Sc}^{-1/4}.
\]
Below this range the full velocity--concentration equations must be used. The unstable orientation is excluded because the buoyant rate changes sign and sufficiently long modes grow.

\section{Leading-order three-point calculation for the spherical blob}
\label{app:blob-ng-duhamel}

We evaluate the leading equation for the third cumulant at $r_{pq}\gg\sigma$ using
the Duhamel representation, first for the planar geometry studied in previous analysis~\cite{Bussolettietal2026} and then for the spherical blob.

\subsection{Duhamel representation}
\label{app:blob-ng-duhamel-method}

For $r_{pq}\gg\sigma$, the term in which $R_{ij}$ acts on the third cumulant
is smaller than ordinary diffusion by $O(\sigma/r_{pq})$. At this order the
pair correlation is given by Eq.~\eqref{eq:sphere-duhamel}, with the heat kernel
$$
K(\mathbf x,t)=\frac{\exp[-|\mathbf x|^2/(4Dt)]}{(4\pi Dt)^{3/2}}.
$$
The corresponding third cumulant is
\begin{widetext}
\begin{align}
C_{123}(t)\simeq{}&\int_0^t du
\int d^3y_1\,d^3y_2\,d^3y_3
\prod_{p=1}^{3}K(\mathbf x_p-\mathbf y_p,t-u)
\nonumber\\
&\times\sum_{(p,q,r)}R_{ij}(\mathbf y_p-\mathbf y_q)
\left[
\partial_{y_p^i}\overline c(\mathbf y_p,u)
\partial_{y_q^j}C(\mathbf y_q,\mathbf y_r,u)
+
\partial_{y_q^j}\overline c(\mathbf y_q,u)
\partial_{y_p^i}C(\mathbf y_p,\mathbf y_r,u)
\right],
\label{eq:app-blob-C3}
\end{align}
\end{widetext}
with $(p,q,r)=(1,2,3),(1,3,2),(2,3,1)$. Equation~\eqref{eq:app-blob-C3}
is the Duhamel solution of the six source terms in the DFV three-point
equation.

For $\max(r,\sqrt{Dt})\ll\sqrt{D\tau}$, the pair correlation and its derivatives reduce
to one-dimensional integrals. These functions were tabulated first and then
used in Eq.~\eqref{eq:app-blob-C3}. We evaluate the source terms of the correlation equations by sampling the Gaussian heat kernels. The tabulated pair
functions agree with direct quadrature to six digits, the heat-kernel sampling
reproduces the pair correlation within $4\times10^{-4}$, and the result for
the spherical triangle agrees with the short-time expression below within
$1\%$.

\subsection{Planar comparison and reflection symmetry}
\label{app:blob-ng-planar-check}

\begin{figure*}[t]
\includegraphics[width=\textwidth]{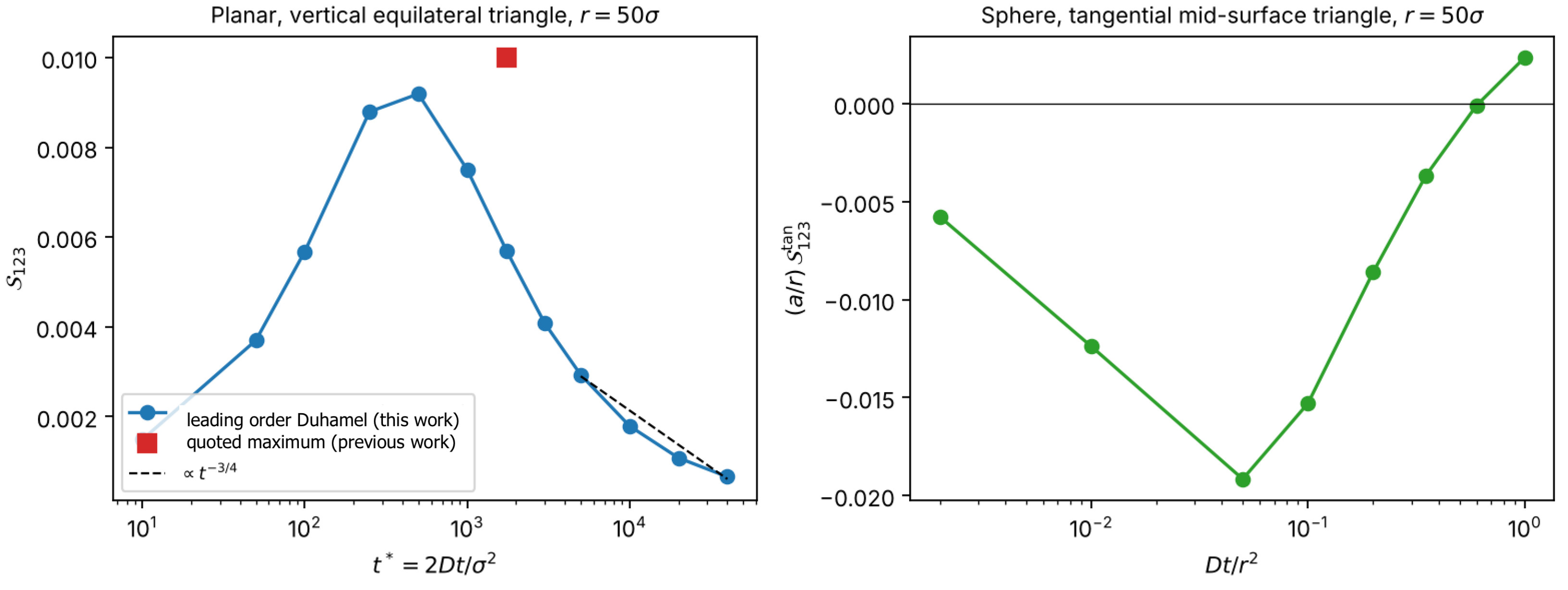}
\caption{Leading-order skewness from the Duhamel calculation. Left: planar
vertical equilateral triangle with a horizontal base and side $r=50\sigma$.
The red square marks the maximum of about $0.01$ and the approximate time
quoted in Ref.~\cite{Bussolettietal2026}. The dashed
line is proportional to $t^{-3/4}$. Right: $F_{\rm tan}$ for a
tangential equilateral triangle whose center lies on the sphere of radius $a$.}
\label{fig:blob-ng-duhamel}
\end{figure*}

We first use Eq.~\eqref{eq:app-blob-C3} for the planar error-function profile
for $\max(r,\sqrt{Dt})\ll\sqrt{D\tau}$. The triangle is equilateral, has side
$r=50\sigma$, lies in a vertical plane, and has a horizontal base. Time is
reported as
$$
t^*=\frac{2Dt}{\sigma^2}=5000\,\frac{Dt}{r^2}.
$$
The result is shown in the left panel of Fig.~\ref{fig:blob-ng-duhamel}. The
skewness reaches
\[
\mathcal S_{123}^{\max}=9.19\times10^{-3}
\]
at $Dt/r^2=0.10$, or $t^*=500$. No coefficient was fitted. The magnitude
agrees with the maximum of about $10^{-2}$ reported in
Ref.~\cite{Bussolettietal2026}.

In previous calculations~\cite{Bussolettietal2026}, the maximum occurs
near $4\,\mathrm{ms}$, corresponding to $t^*\simeq1760$, whereas the present
calculation gives $t^*=500$. The agreement is in magnitude rather than peak time.

The planar profile also gives an exact symmetry check. Let $\mathsf P$ denote
reflection in the mid-plane. Since
$\overline c(-z,t)=c_0-\overline c(z,t)$ and the thermal-velocity statistics
are invariant under reflection,
\begin{equation}
C_{123}(\mathbf x_1,\mathbf x_2,\mathbf x_3,t)
=-C_{123}(\mathsf P\mathbf x_1,\mathsf P\mathbf x_2,
\mathsf P\mathbf x_3,t).
\label{eq:app-planar-reflection}
\end{equation}
Consequently, $C_{123}=0$ when the unordered set of the three vertices is
unchanged by $\mathsf P$. A vertical equilateral triangle with one vertical
side has this property when it is centered on the mid-plane: reflection
exchanges the two endpoints of the vertical side and leaves the third vertex
fixed. The triangle used in the numerical calculation has a horizontal base and is not
invariant under this reflection.

At late times the calculated planar skewness decreases rather than approaching
a nonzero constant. A logarithmic fit to the last four calculated points gives
\begin{equation*}
\mathcal S_{123}\propto t^{-0.72},
\end{equation*}
consistent with the $t^{-3/4}$ reference slope shown in
Fig.~\ref{fig:blob-ng-duhamel}.

\subsection{Calculation of $\mathcal S_{123}^{\rm tan}$}
\label{app:blob-ng-curvature}

We next consider an equilateral triangle of side $r=50\sigma$ in the plane
tangent to the sphere of radius $a$ at the center of the triangle. The planar skewness of this
configuration vanishes by Eq.~\eqref{eq:app-planar-reflection}. In the local
regime
\begin{equation}
\sigma\ll r,\qquad \max(r,\sqrt{Dt})\ll\sqrt{D\tau}\ll a,
\label{eq:app-curvature-range}
\end{equation}
Outside this
ordering the scaling function can also depend on $D\tau/r^2$. Under the conditions of Eq.~\eqref{eq:app-curvature-range}, the calculated skewness has the form
\begin{equation}
\mathcal S_{123}^{\rm tan}
=\frac{r}{a}\,
F_{\rm tan}\!\left(\frac{Dt}{r^2};\frac{r}{\sigma}\right)
+O\!\left(\frac{r^2}{a^2}\right).
\label{eq:app-curvature-form}
\end{equation}
To identify the terms entering a calculation to first order in $1/a$, let
$\boldsymbol\rho$ and $z$ be local tangential and normal coordinates at
a point on the initial sphere. For fixed local coordinates,
\begin{align*}
|\mathbf x|-a&=z+\frac{|\boldsymbol\rho|^2}{2a}+O(a^{-2}),\\
\widehat{\mathbf x}&=\widehat{\mathbf z}+\frac{\boldsymbol\rho}{a}+O(a^{-2}).
\end{align*}
Writing the radial mean as $f_0(z,t)+a^{-1}f_1(z,t)+O(a^{-2})$,
the radial diffusion equation gives
\begin{align*}
\partial_t f_0&=D\partial_z^2 f_0,\\
\partial_t f_1&=D\partial_z^2 f_1+2D\partial_z f_0.
\end{align*}
For the initial profile used here, $f_1(z,0)=0$, so locally
$f_1=2Dt\partial_z f_0$. Thus the mean in local Cartesian coordinates is
\[
\overline c=f_0+\frac{1}{a}\left(f_1+
\frac{|\boldsymbol\rho|^2}{2}\partial_z f_0\right)+O(a^{-2}).
\]
Define the gradient coefficients by
\begin{align*}
\mathbf G^{(0)}&=\widehat{\mathbf z}\,\partial_z f_0,\\
\mathbf G^{(1)}&=\boldsymbol\rho\,\partial_z f_0
+\widehat{\mathbf z}\left(2Dt+\frac{|\boldsymbol\rho|^2}{2}\right)\partial_z^2 f_0.
\end{align*}
Writing $C_{pq}=C_{pq}^{(0)}+a^{-1}C_{pq}^{(1)}+O(a^{-2})$, the first-order pair source is
\begin{align*}
Q_{pq}^{(1)}={}&R_{ij}(\mathbf y_p-\mathbf y_q)\\
&\times(G_{p,i}^{(1)}G_{q,j}^{(0)}+G_{p,i}^{(0)}G_{q,j}^{(1)}).
\end{align*}
Its heat-kernel convolution gives
\[
C_{pq}^{(1)}=\int_0^t du\int d^3y_p\,d^3y_q\,K_pK_q Q_{pq}^{(1)},
\]
where $K_p=K(\mathbf x_p-\mathbf y_p,t-u)$ and the source is evaluated at time $u$. The coefficient of $a^{-1}$ in the source of Eq.~\eqref{eq:app-blob-C3} is
\begin{align*}
Q_{123}^{(1)}={}&\sum_{(p,q,r)}R_{ij}(\mathbf y_p-\mathbf y_q)\big[\\
&G_{p,i}^{(1)}\partial_{y_q^j}C_{qr}^{(0)}
+G_{p,i}^{(0)}\partial_{y_q^j}C_{qr}^{(1)}\\
&+G_{q,j}^{(1)}\partial_{y_p^i}C_{pr}^{(0)}
+G_{q,j}^{(0)}\partial_{y_p^i}C_{pr}^{(1)}\big].
\end{align*}
The coefficient $C_{123}^{(1)}$ is its convolution with the three heat kernels in Eq.~\eqref{eq:app-blob-C3}. Since the third cumulant vanishes at zeroth order in $1/a$,
\[
\mathcal S_{123}^{\rm tan}=\frac{1}{a}\frac{C_{123}^{(1)}}{(C_{12}^{(0)}C_{13}^{(0)}C_{23}^{(0)})^{1/2}}+O(a^{-2}).
\]

The right panel of Fig.~\ref{fig:blob-ng-duhamel} shows $F_{\rm tan}$ for
$r=50\sigma$. Its minimum is
\begin{equation}\nonumber
F_{\rm tan}\simeq-1.92\times10^{-2}
\end{equation}
at $Dt/r^2\simeq0.05$. $(r/a)F_{\rm tan}$ reaches its
largest magnitude before the planar skewness reaches its maximum.

The short-time expansion obtained by neglecting the diffusion term gives
\begin{equation}
\mathcal S_{123}^{\rm tan}
\simeq-0.92\,\frac{(\sigma Dt)^{1/2}}{a\,r^{1/2}},
\qquad Dt\ll r^2.
\label{eq:app-curvature-short}
\end{equation}
For $r=50\sigma$ and $Dt/r^2=0.002$,
Eq.~\eqref{eq:app-curvature-short} gives
$(a/r)\mathcal S_{123}^{\rm tan}=-5.82\times10^{-3}$, compared with
$-5.77\times10^{-3}$ from the calculation with diffusion retained. The term independent of $1/a$ is zero within the numerical accuracy of the calculation.

The calculated $(r/a)F_{\rm tan}$ changes sign during the evolution. It is still
slightly negative at $Dt/r^2=0.6$ and is positive at $Dt/r^2=1$.

At the maximum of the calculated planar curve, $Dt/r^2=0.10$,
\begin{equation}
\frac{|\mathcal S_{123}^{\rm tan}|}
     {\mathcal S_{123}^{\rm planar}}
\simeq1.66\,\frac{r}{a}.
\label{eq:app-curvature-ratio}
\end{equation}
 Equation~\eqref{eq:app-curvature-form} applies in the local regime defined by Eq.~\eqref{eq:app-curvature-range}.

\subsection{Numerical cost and range of validity}
\label{app:blob-ng-next}

The Lagrangian Monte Carlo calculation in~\cite{Bussolettietal2026} required about
$10^{14}$ realizations to resolve a planar skewness of order $10^{-2}$. Resolving
the $O(r/a)$ term in $\mathcal S_{123}^{\rm tan}$ at fixed relative accuracy increases the
sampling cost by approximately $(a/r)^2$, assuming comparable estimator variance.
Equation~\eqref{eq:app-blob-C3} avoids this difficulty because it averages the
source terms of the third cumulant equation.

The present calculation concerns triangles satisfying
Eq.~\eqref{eq:app-curvature-range}. Triangles with sides comparable with $a$
and configurations containing points on opposite sides of the blob require
the exact spherical mean and the full two-point correlation for the spherical blob in
Eq.~\eqref{eq:app-blob-C3}. The leading gravitational correction for triangles
satisfying Eq.~\eqref{eq:blob-ng-gravity-range} is calculated in
Appendix~\ref{app:blob-ng-finite-gravity}, retaining mean advection, linear
buoyancy and the two products of pair correlations of the quadratic buoyancy term.

\section{Skewness of a spherical blob with buoyancy}
\label{app:blob-ng-finite-gravity}

We calculate the leading gravitational correction to the skewness of a tangential equilateral triangle considered in Sec.~\ref{sec:blob-ng-main}. The calculation retains mean advection and both the linear and quadratic buoyancy terms. 

\subsection{Leading equations for the second and third cumulants}
Write
\begin{equation*}
 \begin{aligned}
 \mathcal G_{\sigma,i}(\vct x-\vct y)&=\frac{\beta}{\nu}\mathsf G_{\sigma,ij}(\vct x-\vct y)g_j,\\
 u_i[h](\vct x)&=\int \mathcal G_{\sigma,i}(\vct x-\vct y)h(\vct y)\,d^3y.
 \end{aligned}
\end{equation*}
Multiply the thermal-velocity covariance $R$ by a formal expansion parameter $\epsilon_R$ (distinct from the parameter $\epsilon$ in Appendix~\ref{sec:dfv} and $\varepsilon$ in Appendix~\ref{sec:ng-weak-gradient}), keeping $D$ fixed in the It\^o equation ($D_0=D-\epsilon_R D_{\rm th}$). For the deterministic initial condition the leading mean, pair correlation and third cumulant are denoted by $\overline c^{[0]}$, $\epsilon_R C^{[1]}$ and $\epsilon_R^2 C_{123}^{[2]}$, respectively. With $\overline{\vct u}^{[0]}=\vct u[\overline c^{[0]}]$ as in Eq.~\eqref{eq:blob-buoyancy-velocity}, the leading mean obeys
\begin{equation*}
 \begin{aligned}
 \partial_t \overline c^{[0]}&=D\nabla^2\overline c^{[0]}-\overline{\vct u}^{[0]}\cdot\nabla \overline c^{[0]},\\
 \overline c^{[0]}(\vct x,0)&=c(\vct x,0).
 \end{aligned}
\end{equation*}
The exact mean equation also contains the term involving the pair correlation $C$, $-\int \mathcal G_{\sigma,i}(\vct x-\vct y)\partial_{x_i}C(\vct x,\vct y,t)\,d^3y$, which is of higher order in this expansion. Define the operator acting on coordinate $p$ by
\begin{align*}
 A_p F={}&D\nabla_p^2F-\overline{\vct u}^{[0]}(\vct x_p)\cdot\nabla_p F\nonumber\\
 &-\partial_{p,i}\overline c^{[0]}_p\int \mathcal G_{\sigma,i}(\vct x_p-\vct y)
 F(\ldots,\vct y,\ldots,t)\,d^3y,
\end{align*}
where $\overline c^{[0]}_p=\overline c^{[0]}(\vct x_p,t)$ and $\vct y$ replaces coordinate $p$ in $F$. The leading cumulant equations are
\begin{align*}
 (\partial_t-A_1-A_2)C^{[1]}_{12}
 &=R_{ij}(\vct x_1-\vct x_2)\partial_{1,i}\overline c^{[0]}_1\partial_{2,j}\overline c^{[0]}_2,
 (\partial_t-\textstyle\sum_p A_p)C_{123}^{[2]}&=Q^{\rm th}[\overline c^{[0]},C^{[1]}]_{123}+Q^{\rm b}[C^{[1]}]_{123}.
\end{align*}
It\^o's product rule gives the two sources
\begin{widetext}
\begin{align*}
 Q^{\rm th}[\overline c^{[0]},C]_{123}={}&\sum_{(p,q,r)}R_{ij}(\vct x_p-\vct x_q)
 [\partial_{p,i}\overline c^{[0]}_p\partial_{q,j}C_{qr}
 +\partial_{q,j}\overline c^{[0]}_q\partial_{p,i}C_{pr}],
 Q^{\rm b}[C]_{123}={}&-\sum_{\mathrm{cyc}(p,q,r)}\int d^3y\,\mathcal G_{\sigma,i}(\vct x_p-\vct y)
 [C_{yq}\partial_{p,i}C_{pr}+C_{yr}\partial_{p,i}C_{pq}].
\end{align*}
\end{widetext}
Here the first sum uses $(p,q,r)=(1,2,3),(1,3,2),(2,3,1)$ and the second the three cyclic permutations. The subtraction of the mean quadratic term cancels the remaining Gaussian fourth-moment contraction. The connected fourth cumulant, the mixed spatial derivatives of the cumulants due to thermal advection and the quadratic buoyancy term in the pair equation enter at higher orders in $\epsilon_R$. Both cumulants vanish at $t=0$. Thus, for positive pair correlations,
$$
 \mathcal S_{123}=\epsilon_R^{1/2}\frac{C_{123}^{[2]}}{(C^{[1]}_{12}C^{[1]}_{13}C^{[1]}_{23})^{1/2}}+O(\epsilon_R^{3/2}).
$$
For the finite-time calculation we retain the leading terms in $\epsilon_R$ and then set $\epsilon_R=1$ and $D=D_{\rm th}$, as a leading hydrodynamic approximation. We note that this should not be considered as an exact closure of the correlation equations for $D_0=0$: in particular the ordering at well-separated points does not imply small cumulants at coincident points. The initial-time check below follows directly from the cumulant equations at $\epsilon_R=1$.

The Stokes convolution in $Q^{\rm b}$ requires the spherical concentration profile. For a locally uniform gradient the zero-gravity transient pair spectrum is proportional to $(1-e^{-2Dk^2t})[1-(\hat{\vct k}\cdot\widehat{\nabla \overline c^{[0]}})^2]/k^4$. The Stokes convolution adds a factor $k^{-2}$ and its radial integral diverges at small $k$ if this uniform gradient is extended to all space. We therefore retain the initial spherical profile in evaluating the convolutions. 

\subsection{Skewness for a triangle translating with the mean flow}
\label{sec:fe-local-time}
We consider an equilateral triangle of fixed side $r$ whose center follows the leading mean velocity from an initial pole at radius $a$. We take
\begin{equation*}
 \begin{gathered}
 \delta=\frac{r}{a}\ll\ell_0=\frac{\sqrt{D\tau}}a\ll1,\qquad\sigma\ll r,\\
 \zeta=\frac{Dt}{r^2}=O(1),\qquad\lambda=\mathrm{Ra}_a\delta^2\ll1.
 \end{gathered}
\end{equation*}
We first take the leading terms in $\epsilon_R$ and use the Oseen kernels. The expansion in $r/a$ is then made at fixed finite $\mathrm{Ra}_a$, fixed $\ell_0>0$, and bounded $\zeta$. The expansion about the initial mean requires $\mathrm{Ra}_aDt/a^2\ll1$ and $t\ll\tau$. We restrict attention to the unstable pole at $a\widehat{\vct z}$, with $\beta\vct g$ along $+\widehat{\vct z}$. The coefficients linear in gravity reverse sign at the opposite, stable pole. 

Using $a$, $a^2/D$ and $c_0$ as the units of length, time and concentration, the initial profile is $f(q)=\tfrac12\operatorname{erfc}[(q-1)/(2\ell_0)]$, $q=|\vct x|$. Let $\vct x_0=\widehat{\vct z}$ and $f'(1)=-1/(2\sqrt\pi\ell_0)$, and introduce local coordinates $\vct\xi$ in units of $r$ about the point translating from $\vct x_0$ with the mean velocity. At the initial time, $\vct x=\vct x_0+\delta\vct\xi$. The equilateral triangle in these coordinates is $\vct\xi_p=(\cos\phi_p,\sin\phi_p,0)/\sqrt3$, where $\phi_p=2\pi(p-1)/3$. Normalize concentration differences by $c_0f'(1)\delta$, including the sign of $f'(1)$. Introduce
\begin{align*}
 \mathcal R_{ij}(\vct d)&=\frac{\delta_{ij}+\hat d_i\hat d_j}{d},&
 \mathcal G_i(\vct d)&=\frac{\mathcal R_{iz}(\vct d)}{8\pi},\nonumber\\
 \kappa&=\mathrm{Ra}_a f'(1)\delta^4.
\end{align*}
In local units the thermal covariance is $[3\sigma/(2r)]\mathcal R$ and the fluctuation velocity due to the concentration is the convolution with $\kappa\vct{\mathcal G}$. In the remainder of this subsection we factor out $3\sigma/(2r)$ from the leading pair coefficient and $[3\sigma/(2r)]^2$ from the leading third-cumulant coefficient. The resulting leading approximation to the skewness is $\operatorname{sgn}(f'(1))\sqrt{3\sigma/(2r)}$ times the ratio of these coefficients defining the skewness.

We separate the effect of mean advection from that of linear and quadratic buoyancy in the fluctuation equations. Denote their contributions by $A_u(\zeta)$ and $A_{\rm b}(\zeta)$, respectively, with $A_0(\zeta)$ the zero-gravity coefficient. The expansion calculated below is
\begin{align*}
 \frac{\mathcal S_{123}(t;0)}{\operatorname{sgn}(f'(1))\sqrt{3\sigma/(2r)}}&\simeq\delta A_0(\zeta),\label{eq:fe-finite-base}\\
 \frac{\mathcal S_{123}^{\rm tan}(t;\vct g)-\mathcal S_{123}(t;0)}{\operatorname{sgn}(f'(1))\sqrt{3\sigma/(2r)}}
 &\simeq\lambda\delta A_u(\zeta)+\kappa A_{\rm b}(\zeta).
\end{align*}
Here the mean-advection coefficient is evaluated to first order in $\lambda$ and first order in $\delta$, and the contribution from the Stokes convolution is evaluated to its first nonzero order in $\delta$. At fixed finite $\mathrm{Ra}_a$ these terms are of orders $\delta^3$ and $\delta^4$, respectively, in the displayed ratio. The higher terms in the mean-advection expansion include $O(\lambda\delta^3)$ and $O(\lambda^2\delta)$ at fixed $\ell_0$ and bounded $\zeta$, for a smooth mean velocity. The triangle retains its shape and follows the mean velocity at its center.

Combining the two expressions, with $f'(1)<0$, gives
\begin{equation}
 \begin{aligned}
 \mathcal S_{123}^{\rm tan}(t;\vct g)\simeq{}&-\sqrt{\frac{3\sigma}{2r}}\,\delta\,\big[A_0(\zeta)\\
 &+\lambda\big(A_u(\zeta)+f'(1)\delta A_{\rm b}(\zeta)\big)\big].
 \end{aligned}
 \label{eq:fe-total-skewness}
\end{equation}
Here $-\sqrt{3\sigma/(2r)}\,A_0$ is the leading approximation to $F_{\rm tan}$ in Eq.~\eqref{eq:blob-ng-main-curvature} for $r\gg\sigma$. The coefficients $A_u$ and $A_{\rm b}$ also depend on $\ell_0$. The gravitational corrections have opposite signs at the two poles, whereas the zero-gravity term is unchanged.

\subsubsection{Zero-gravity pair and third-cumulant coefficients}
Write $\mathsf E=\operatorname{diag}(1,1,0)$ and $\vct\xi=(\vct\rho,Z)$. To first order in $\delta$, the normalized local initial concentration, up to an additive constant, is $Z+\delta|\vct\rho|^2/2$. At zero gravity, diffusion adds the constant $2\delta s$ at local elapsed time $s$, so the gradient is $\widehat{\vct z}+\delta\mathsf E\vct\xi$ at this order. This retains the term linear in $r/a$ from the radial direction of the concentration gradient. Variations of its magnitude across the layer enter higher powers of $r/a$ at fixed $\ell_0$.

Define the heat operator on pair separations $\mathcal H_s=\exp(2s\nabla_d^2)$, and
$$
 \vct F_s(\vct d)=\int_0^s\mathcal H_v\mathcal R(\vct d)\widehat{\vct z}\,dv,
 \qquad P_s(\vct d)=\widehat{\vct z}\cdot\vct F_s(\vct d).
$$
For two points near the triangle, the leading pair coefficient through first order in $r/a$ is
\begin{equation}\label{eq:fe-pair-local}
 C^{(0)}(\vct\xi,\vct Y,s)=P_s(\vct\xi-\vct Y)+\delta[\mathsf E(\vct\xi+\vct Y)]\cdot\vct F_s(\vct\xi-\vct Y)+\cdots .
\end{equation}
Indeed the pair heat operator acts on the relative coordinate with diffusivity $2$ and on the midpoint with diffusivity $1/2$, so that the linear dependence on the midpoint in the first-order source is unchanged by diffusion. Let $P=P_\zeta(\widehat{\vct x})$ for a horizontal unit separation. The coefficient of $\delta$ in the third-cumulant heat integral is
\begin{widetext}
\begin{align*}
 N_0(\zeta)=6\int_0^\zeta ds\,\mathbb E\bigg\{&
 [\mathcal R(\vct Y_1-\vct Y_2)\widehat{\vct z}]\cdot
 \nabla_{Y_1}\left[\mathsf E(\vct Y_1+\vct Y_3)\cdot\vct F_s(\vct Y_1-\vct Y_3)\right]\nonumber\\
 &+[\mathcal R(\vct Y_1-\vct Y_2)\mathsf E\vct Y_2]\cdot\nabla_d P_s(\vct Y_1-\vct Y_3)\bigg\},
 \qquad A_0=N_0/P^{3/2}.
\end{align*}
\end{widetext}
Here the three $\vct Y_p$ are independent Gaussian variables of means $\vct\xi_p$ and covariance $2(\zeta-s)\mathsf I$. The term independent of $r/a$ in the third cumulant vanishes by planar reflection symmetry. This is the leading result for $r\gg\sigma$ in Appendix~\ref{app:blob-ng-duhamel}. In particular $A_0\sim(3/4)\sqrt\zeta$ as $\zeta\to0$, giving $-(3/4)\sqrt{3/2}\simeq-0.919$ for the coefficient in Eq.~\eqref{eq:app-curvature-short}.

For evaluating the heat integrals, let $d=|\vct d|$ and write $\vct F_s=(a_s\mathsf I+b_s\widehat{\vct d}\widehat{\vct d})\widehat{\vct z}$. Using $\mathcal R_{ij}=2\delta_{ij}/d-\partial_i\partial_j d$ gives
\begin{align*}
 a_s&=2\Phi_s-H_s,\qquad b_s=3H_s-2\Phi_s,\nonumber\\
 \Phi_s(d)&=\frac{s}{d}\operatorname{erf}(x)+\sqrt{\frac{s}{2\pi}}e^{-x^2}\nonumber\\
 &\quad-\frac{d}{4}\operatorname{erfc}(x),\nonumber\\
 H_s(d)&=\frac{2}{d^3}\int_0^d q^2\Phi_s(q)\,dq,
 \qquad x=\frac{d}{\sqrt{8s}} .
\end{align*}
The derivatives required in the integral follow from $H_s'=(2\Phi_s-3H_s)/d$; second derivatives follow from $\Phi_s''=-\operatorname{erfc}(x)/(2d)-2\Phi_s'/d$. Thus neither the pair correlation nor its gradient needs to be tabulated over a spatial grid.

\subsubsection{Mean advection}
The initial velocity can be evaluated by radial integration. In units of $D/a$, after dividing the velocity by $\mathrm{Ra}_a$,
\begin{align*}
 M_j(q)&=\int_0^q w^j f(w)\,dw,\qquad
 N_1(q)=\int_q^\infty w f(w)\,dw,\\
 \widetilde{\vct u}[f](\vct x)&=U_1(q)\widehat{\vct z}+U_2(q)n_z\vct n,\qquad \vct n=\vct x/q,\\
 U_1(q)&=\tfrac12\left[\frac{M_2(q)}q+\frac{M_4(q)}{3q^3}+\frac43N_1(q)\right],\\
 U_2(q)&=\tfrac12\left[\frac{M_2(q)}q-\frac{M_4(q)}{q^3}\right].
\end{align*}
These expressions follow from writing the Oseen tensor as $(2\delta_{ij}/d-\partial_i\partial_j d)/(8\pi)$ and integrating over angles for a radial $f$. In particular $\widetilde u_z[f](\widehat{\vct z})=4/15$ for a uniform unit sphere, as required by the initial Hadamard--Rybczynski velocity.
Here \(q=|\vct x|\) is the radial distance in units of $a$. Let $B_0=U_2(1)$ and $B_1=U_2(1)-U_2'(1)$. Incompressibility gives $(U_1+U_2)'(1)=-2U_2(1)$. Expanding the velocity about the translating pole through second spatial order gives the mean velocity relative to the center of the triangle
\begin{align*}
 &\lambda[\mathsf M\vct\xi+\delta\vct W(\vct\xi)],\nonumber\\
 &\mathsf M=\operatorname{diag}(B_0,B_0,-2B_0),\nonumber\\
 &\vct W_\rho=-B_1Z\vct\rho,\qquad W_z=B_1Z^2-2B_0|\vct\rho|^2.
\end{align*}
Both polynomial velocity terms are divergence-free. Changes in these velocity derivatives due to the evolving mean are of higher order in elapsed time in units of $a^2/D$. In the local mean equation the first variation in $\lambda$ follows by advecting the diffusing initial profile by the velocity field defined above. Consequently the gradient through the required orders is
\begin{align*}
 \vct G_s(\vct\xi)={}&\widehat{\vct z}+\delta\mathsf E\vct\xi+2B_0\lambda s\widehat{\vct z}\nonumber\\
 &+\lambda\delta(2B_0s\mathsf E\vct\xi-2B_1sZ\widehat{\vct z}).
\end{align*}
The coefficient $B_1$ must be retained: it describes the spatial variation of the mean velocity gradient, and its term contributes to the odd part of the third cumulant. 

To calculate $A_u$, define $p_\lambda(h;\vct\xi,\vct Y)$ as the kernel of $\exp\{h[\nabla_\xi^2-\lambda(\mathsf M\vct\xi+\delta\vct W)\cdot\nabla_\xi]\}$ to first order in $\lambda$. The unperturbed kernel is $p_0=(4\pi h)^{-3/2}\exp[-|\vct Y-\vct\xi|^2/(4h)]$. Its first variation can be written
\begin{align*}
 p_\lambda&=p_0[1+\lambda\mathcal L(\vct\xi,\vct Y,h)],\nonumber\\
 \mathcal L&=-\tfrac12(\vct Y-\vct\xi)\cdot\left[\int_0^1\vct v((1-q)\vct\xi+q\vct Y)\,dq+\frac h6\nabla^2\vct v\right],\nonumber\\
 \vct v(\vct\xi)&=\mathsf M\vct\xi+\delta\vct W(\vct\xi).
\end{align*}
The formula follows by taking the conditional mean of the first-order drift displacement along a Brownian bridge with diffusivity one. Its endpoint displacement is divergence-free, so differentiating the heat density gives the displayed first variation. For the derivative of the source of the pair correlation one uses
\[
 \nabla_\xi p_\lambda=p_0\left[\frac{\vct Y-\vct\xi}{2h}(1+\lambda\mathcal L)+\lambda\nabla_\xi\mathcal L\right].
\]
The polynomial $\mathcal L$ and its derivative can therefore be evaluated directly in the heat-kernel integrals. Define
\begin{widetext}
\begin{align*}
 C^u_s(\vct\xi,\vct Y)&=\int_0^s dv\int d^3z_1d^3z_2\,p_\lambda(s-v;\vct\xi,\vct z_1)p_\lambda(s-v;\vct Y,\vct z_2)
 \vct G_v(\vct z_1)\cdot\mathcal R(\vct z_1-\vct z_2)\vct G_v(\vct z_2),\\
 N^u(\zeta)&=6\int_0^\zeta ds\int\prod_{p=1}^3[d^3Y_p\,p_\lambda(\zeta-s;\vct\xi_p,\vct Y_p)]
 [\mathcal R(\vct Y_1-\vct Y_2)\vct G_s(\vct Y_2)]\cdot\nabla_{Y_1}C^u_s(\vct Y_1,\vct Y_3).
\end{align*}
\end{widetext}
In these integrals, we expand products before quadrature and retain the coefficient $N_u=[\lambda\delta]N^u$ and $P_u=[\lambda\delta^0]C^u_\zeta(\vct\xi_1,\vct\xi_2)$, where the square brackets here mean coefficient extraction in the displayed local parameters. Then
\begin{equation}\label{eq:fe-mean-time}
 A_u=\frac{N_u}{P^{3/2}}-\frac{3N_0P_u}{2P^{5/2}}.
\end{equation}
This retains the gravitational change in the normalization. For example, direct differentiation of the short-time formulas using these polynomial gradients and velocity yields $A_u/\zeta^{3/2}\to -B_0/16-5B_1/2$. For $\ell_0=0.1$ one obtains $B_0\simeq0.0633$, $B_1\simeq-0.0331$ and this limit is approximately $0.0788$.

\subsubsection{Linear and quadratic buoyancy terms}
In the terms containing the Stokes convolution the spherical concentration profile must be retained outside the neighborhood of the triangle. The needed coefficients can be obtained from the initial profile. With positions in units of $a$, write $\vct G_f(\vct y)=\nabla f(\vct y)/f'(1)$, and define
\begin{align}\nonumber
 \vct V_f(\vct x,\vct z)&=\int d^3y\,\vct{\mathcal G}(\vct x-\vct y)[\vct G_f(\vct y)\cdot\mathcal R(\vct y-\vct z)\vct G_f(\vct z)],\\\nonumber
 v_0&=V_{f,z}(\vct x_0,\vct x_0),\quad
 v_x=\left.\partial_{x_z}V_{f,z}(\vct x,\vct z)\right|_{\vct x=\vct z=\vct x_0},\\\nonumber
 v_y&=\left.\partial_{z_z}V_{f,z}(\vct x,\vct z)\right|_{\vct x=\vct z=\vct x_0}.
\end{align}
The derivatives in this formula denote the coefficients of the smooth terms linear in the displacement of either argument, obtained by differentiating the kernels outside a sphere of radius $h$ about $\vct x_0$ and then taking $h\to0$. For the smooth derivatives the leading singular integrand is odd on spheres about $\vct x_0$, and subtracting that term leaves an integrable integrand. The constant-gradient part has planar reflection symmetry and does not contribute to the order of the third cumulant calculated below. It can affect higher orders in the pair correlations in the denominator of the skewness. This distinction is needed when passing from the expression with the coarse-grained Oseen tensor to these Oseen coefficients.

For an integration point at a physical distance of order $a$ from the triangle, the diffusion displacement is $O(\delta)$ in units of $a$. To the leading orders needed in the Stokes convolution the pair correlation with one point at a distance of order $a$ from the triangle is therefore given by its initial source times $s$. For the two nearby arguments, propagation is retained using Eq.~\eqref{eq:fe-pair-local}. The resulting leading and smooth linear terms of the Stokes convolution of the pair coefficient, before multiplication by $\kappa$, are
\begin{equation}\label{eq:fe-V-local-expansion}
 \frac{s}{\delta}v_0\widehat{\vct z}+s(\mathsf P\vct\xi+\mathsf Q\vct Y),
\end{equation}
where $\mathsf P$ and $\mathsf Q$ are the smooth derivatives of $\vct V_f$ with respect to its first and second arguments. The $1/\delta$ arises from the product of two inverse-distance kernels and a three-dimensional integral. The $zz$ entries of $\mathsf P$ and $\mathsf Q$ are $v_x$ and $v_y$. Axisymmetry and incompressibility give $\mathsf P=v_x\mathsf J$ with $\mathsf J=\operatorname{diag}(-1/2,-1/2,1)$; no assumption about the trace of $\mathsf Q$ is needed. The terms in the Stokes convolution at coincident points from the neighborhood of the vertices which are not displayed in Eq.~\eqref{eq:fe-V-local-expansion} have reflection symmetry for a uniform gradient at order $\delta^0$. One way to obtain the expansion is to split the integral over the spherical profile at $h$ with $\delta\ll h\ll\ell_0$, expand the integral outside this sphere, and use reflection for the leading integral inside this sphere. After subtraction of the term odd in the angular variable the omitted integral inside this sphere in the smooth derivative tends to zero with $h$.

For the pair at the observation points the linear buoyancy term gives the leading correction $-\kappa v_0\zeta^2/\delta$. Its smooth linear part in the local variables at intermediate time $s$ is $-\kappa(v_x+v_y)s^2(\xi_z+Y_z)/2$. To see this, contract Eq.~\eqref{eq:fe-V-local-expansion} with the two local mean gradients in the pair equation. The constant term contracts with $\widehat{\vct z}$, whereas $\mathsf E\vct\xi$ has zero contraction with it. The linear terms then propagate unchanged under the pair heat operator. Thus the change in the source due to advection by thermal velocity fluctuations of the third cumulant, at the order required, is
$$
 -\kappa(v_x+v_y)s^2\sum_{p<q}\mathcal R_{zz}(\vct\xi_p-\vct\xi_q).
$$
For the quadratic buoyancy source the constant term in Eq.~\eqref{eq:fe-V-local-expansion} contracts with the sum of derivatives of the pair correlations. The zeroth-order pair depends only on separation, and its term linear in $r/a$ in Eq.~\eqref{eq:fe-pair-local} is independent of the normal component of the midpoint. Hence the sum of their normal derivatives is zero. In the smooth linear part the terms containing $\mathsf Q$ cancel on exchanging the two arguments of the differentiated pair. We are left with
$$
 -\kappa v_x s\sum_{p<q}\mathcal D P_s(\vct\xi_p-\vct\xi_q),\qquad
 \mathcal D=(\mathsf J\vct d)\cdot\nabla_d.
$$
This is the leading nonzero quadratic buoyancy source.

There is also a linear buoyancy term in the propagation of the three-point function. It involves a third cumulant with one argument at a distance of order $a$ from the triangle. For such a point $\vct y$, define the vector $\vct b_y=\mathcal R(\vct x_0-\vct y)\vct G_f(\vct y)$ and the matrix $(\mathsf B_y)_{ij}=\partial_{x_j}[\mathcal R_{ik}(\vct x-\vct y)G_{f,k}(\vct y)]|_{\vct x=\vct x_0}$. The first derivative of the pair source with respect to the argument near the triangle is $\vct d_y=\mathsf E\vct b_y+\mathsf B_y^T\widehat{\vct z}$. In the third-cumulant source the term of order $\delta$ cancels: the same $\vct b_y$ multiplies both derivatives of the pair correlation, which depends at zeroth order only on the separation. For the remaining terms, with $\vct d$ the separation between the two local arguments, the source due to advection by thermal velocity fluctuations at order \(\delta^2\) is
\begin{equation*}
 \delta^2\left[2s(\mathcal R(\vct d)\widehat{\vct z})\cdot\vct d_y+2\vct b_y\cdot\mathsf E\vct F_s(\vct d)+(\mathsf B_y\vct d)\cdot\nabla_d P_s(\vct d)\right].
\end{equation*}
For fixed $\vct y$, the terms containing derivatives with respect to this argument are of higher order in $r/a$. After applying the Stokes convolution to this expression, axisymmetry and incompressibility give
\begin{align}\nonumber
 \int d^3y\,\mathcal G_z(\vct x_0-\vct y)\vct d_y&=v_y\widehat{\vct z},\nonumber\\
 \int d^3y\,\mathcal G_z(\vct x_0-\vct y)\mathsf B_y&=v_y\mathsf J,
\end{align}
with the angular subtraction used to define the smooth derivatives of the convolution. The integral of $\mathcal G_z\vct b_y$ is normal to the plane, so the term containing $\mathsf E\vct F_s$ vanishes. Applying the pair heat operator to this third-cumulant source and then including the contribution from the linear buoyancy term in the three-point equation for the triangle yields
\begin{equation}\nonumber
 -\kappa v_y\sum_{p<q}\int_0^s du\,\mathcal H_{s-u}[2u\mathcal R_{zz}(\vct d)+\mathcal D P_u(\vct d)].
\end{equation}
Here the factor $\delta^2$ of the third cumulant with one argument at a distance of order $a$ has canceled the inverse square of $\delta$ from the single Stokes convolution. Reflection cancels the constant-gradient terms at the small-distance end of the integral, as for the pair convolution. The integral near the triangle involving the next gradient term is of higher order in $r/a$. The cancellation of the terms of order $\delta$ requires summing the terms related by exchange of the two arguments near the triangle.

All three resulting source terms depend on a single separation. Their heat propagation to the equilateral triangle gives three equal contributions, and the double time integral of the propagation term can be reduced using the heat semigroup property. Combining them with the contribution from the pair correlations in the denominator gives the required finite-time coefficient
\begin{widetext}
\begin{align}
 A_{\rm b}(\zeta)={}&-\frac{3}{P^{3/2}}\int_0^\zeta ds\,\bigg\{
 [(v_x+v_y)s^2+2v_y s(\zeta-s)]\,\mathcal H_{\zeta-s}\mathcal R_{zz}
 +[v_x s+v_y(\zeta-s)]\,\mathcal H_{\zeta-s}\mathcal D P_s\bigg\}_{\vct d=\widehat{\vct x}}\nonumber\\
 &+\frac{3v_0\zeta^2}{2P}A_0(\zeta).
 \label{eq:fe-feedback-time}
\end{align}
\end{widetext}
The first term contains the linear and quadratic buoyancy contributions to the numerator and the second term gives the contribution from the pair correlations in the denominator. The last convolution in the integrand can be evaluated without an additional spatial integral:
$$
 \mathcal H_{\zeta-s}\mathcal D P_s=\left[\mathcal D+4(\zeta-s)\mathsf J:\nabla_d\nabla_d\right](P_\zeta-P_{\zeta-s}),
$$
by the commutator of the Laplacian with the linear spatial derivative operator. For a horizontal separation of length one, $\mathcal D P_s=-a_s'/2$ and $\mathsf J:\nabla\nabla P_s=-a_s''/2+a_s'/2+2b_s$ at $d=1$. Thus Eq.~\eqref{eq:fe-feedback-time} requires only one-dimensional time quadratures once the three spherical convolution integrals and $A_0$ have been evaluated.

For an explicit quadrature of those three integrals put $\vct y=\vct x_0+d\vct n$, $\mu=n_z$, $s_y=\sqrt{1+d^2+2d\mu}$, and $g_z=G_{f,z}(\vct y)$, $g_n=\vct G_f(\vct y)\cdot\vct n$. The azimuthal integral can be performed exactly. With $F_y=g_z+\mu g_n$, one obtains
\begin{align}\nonumber
 v_0&=\frac14\int_0^\infty dd\int_{-1}^1d\mu\,(1+\mu^2)F_y,\nonumber\\
 v_x&=\frac14\int_0^\infty\frac{dd}{d}\int_{-1}^1d\mu\,(3\mu^3-\mu)F_y,\nonumber\\
 v_y&=\frac14\int_0^\infty\frac{dd}{d}\int_{-1}^1d\mu\,(1+\mu^2)(3\mu^2-1)g_n.
\end{align}
For the profile with $\ell_0=0.1$, $g_z=e^{-(s_y-1)^2/(4\ell_0^2)}(1+d\mu)/s_y$ and $g_n=e^{-(s_y-1)^2/(4\ell_0^2)}(\mu+d)/s_y$. Subtract $1+\mu^2$ from $F_y$ and $\mu$ from $g_n$ in the second and third integrals only, respectively; the subtracted angular integrals vanish for every $d$. Integrating to $d=3.5$ with the radial change of variable $d=0.02[\exp(q\log(1+3.5/0.02))-1]$, $0\leq q\leq1$, gives
\begin{align*}
 v_0&\simeq0.244,\qquad v_x\simeq0.0306,\nonumber\\
 v_y&\simeq-0.0570.
\end{align*}
Gauss--Legendre quadratures with 128 and 256 nodes in each coordinate give the same displayed values and the omitted tail of the initial gradient is exponentially small. The corresponding initial-time Stokes convolution in units of $a$, with the factors $3\sigma/(2a)$ and $\mathrm{Ra}_a$ removed, tends to $f'(1)^2v_0\simeq1.94$ as the triangle shrinks.

As a check on signs and normalization, Eq.~\eqref{eq:fe-feedback-time} gives
\begin{equation*}
 \lim_{\zeta\to0}\frac{A_{\rm b}(\zeta)}{\zeta^{3/2}}
 =-\frac32v_x-\frac94v_y+\frac98v_0\simeq0.357.
\end{equation*}
Indeed $P_\zeta\sim\zeta$ and $\mathcal D\mathcal R_{zz}=1/2$ at a horizontal unit separation. The corresponding mean-advection limit is $\lim_{\zeta\to0} A_u/\zeta^{3/2}\simeq0.0788$. Both limits are checked independently below.

\subsubsection{Evaluation at finite $Dt/r^2$}
The integrals for $A_0$ and $A_u$ were evaluated by quadrature over the heat-kernel variables. For $N_0$ the analytic pair gradient above and nine standard Gaussian variables suffice. For $N_u$ there are two time variables and fifteen independent standard Gaussian variables (three outer and two inner three-dimensional heat kernels). We used scrambled Sobol points, the inverse normal distribution to integrate the heat kernels, $s=\zeta u_1$ and $v=s(1-u_2^2)$ for the two times, and the corresponding Jacobian $2\zeta s u_2$. The latter cancels the inverse square-root time factor from the derivative of the inner heat kernel. The coefficients in Eq.~\eqref{eq:fe-mean-time} were integrated directly. For small $\zeta$ one may subtract the terms multiplying $(\vct z_1-\vct Y_1)/(2(s-v))$ evaluated at $\vct z_p=\vct Y_p$ in their other factors, since the subtracted conditional expectation is zero. The four independent scrambled quadratures of $2^{19}$ points yield the following estimates for $\ell_0=0.1$. Parentheses denote estimated standard errors in the last displayed digits of $A_0$ and $A_u$ from those four scrambles. The time integrals in Eq.~\eqref{eq:fe-feedback-time} are evaluated by one-dimensional adaptive quadrature; the error in $A_{\rm b}$ is dominated by that in $A_0$ through the normalization.
\[
\begin{array}{c|rrr}
 \zeta&A_0&A_u&A_{\rm b}\\\hline
 0.05&0.1104(2)&0.00091(2)&0.00273\\
 0.20&0.0492(4)&0.0083(2)&0.0106\\
 0.60&0.0003(4)&0.0413(9)&0.0435\\
 1.00&-0.0135(3)&0.0836(12)&0.0951
\end{array}
\]
At $\zeta=0.05$ and \(r=50\sigma\), the coefficient of $r/a$ in the zero-gravity skewness is $F_{\rm tan}=-\sqrt{3/100}\,A_0\simeq-0.0191$, consistent with Appendix~\ref{app:blob-ng-curvature}. At $\zeta=0.002$ the quadratures give $A_0   \simeq0.0333$ and \(A_u\simeq(7.4\pm  0.2)\times10^{-6}\), consistent with the short-time limits. At $\zeta=0.6$ the zero-gravity coefficient is close to zero and is not resolved from zero by the quadrature. As an example of the contributions to $A_{\rm b}$, at \(\zeta=1\) the change in the pair correlation in the source due to advection by thermal velocity fluctuations, the quadratic buoyancy source, the contribution from the linear buoyancy term and the normalization contribute $0.0379$, $-0.00514$, $0.0690$ and $-0.00666$, respectively.

For the liquid parameters $D=5.2\times10^{-10}\,\mathrm{m^2\,s^{-1}}$, $\nu=10^{-6}\,\mathrm{m^2\,s^{-1}}$, \(|\beta|c_0=10^{-3}\) and $g=9.81\,\mathrm{m\,s^{-2}}$, take $a=200\,\mu\mathrm m$, $\ell_0=0.1$ and \(r=2.5\,\mu\mathrm m\). Then $\mathrm{Ra}_a\simeq151$, $\mathrm{Re}\simeq0.021$, $\delta=0.0125$, $\lambda\simeq0.0236$ and $r^2/D\simeq0.012\,\mathrm s$. Table~\ref{tab:fe-skewness} gives the estimated skewness normalized by the common positive factor $S_*=\delta\sqrt{3\sigma/(2r)}$. With $T=298\,\mathrm K$ and $\eta=10^{-3}\,\mathrm{Pa\,s}$, the Stokes--Einstein relation gives $\sigma=\kb T/(6\pi\eta D)\simeq0.42\,\mathrm{nm}$ and $S_*\simeq2.0\times10^{-4}$. At the four times in the table, $|\mathcal S_{123}^{\rm tan}|$ is at most \(2.2\times10^{-5}\) and $|\Delta\mathcal S_{123}^{\rm tan}|$ is at most $3.8\times10^{-7}$. The two contributions to the gravitational correction are obtained from $-\lambda A_u$ and $-\lambda f'(1)\delta A_{\rm b}$, respectively. Only these contributions
reverse sign at the opposite pole.
\begin{table}[t]
 \caption{Leading skewness from Eq.~\eqref{eq:fe-total-skewness} for $\ell_0=0.1$, $\delta=0.0125$ and $\mathrm{Ra}_a\simeq151$, with $\beta\vct g$ along the outward normal (unstable pole). At the stable pole $\Delta\mathcal S_{123}^{\rm tan}$ reverses sign to the order retained. The values are divided by $S_*$, with $\Delta\mathcal S_{123}^{\rm tan}(t;\vct g)=\mathcal S_{123}^{\rm tan}(t;\vct g)-\mathcal S_{123}^{\rm tan}(t;0)$; quadrature uncertainties in the zero-gravity and mean-advection coefficients are given above. The zero-gravity value at $\zeta=0.6$ is not resolved from zero by the quadrature. Values are rounded independently.}
 \label{tab:fe-skewness}
 \begin{ruledtabular}
 \begin{tabular}{c r r r}
 $\zeta$ & $\mathcal S_{123}^{\rm tan}(t;0)/S_*$ & $\Delta\mathcal S_{123}^{\rm tan}(t;\vct g)/S_*$ & $\mathcal S_{123}^{\rm tan}(t;\vct g)/S_*$\\
 \hline
 0.05 & $-0.110$ & $-1.9\times10^{-5}$ & $-0.110$\\
 0.20 & $-0.0492$ & $-1.9\times10^{-4}$ & $-0.0494$\\
 0.60 & $-0.0003$ & $-9.4\times10^{-4}$ & $-0.0013$\\
 1.00 & $+0.0135$ & $-1.9\times10^{-3}$ & $+0.0116$\\
 \end{tabular}
 \end{ruledtabular}
\end{table}
At this separation, the contribution from mean advection is larger than that from the linear and quadratic buoyancy terms, which partly oppose it. At $\zeta=0.2$ the magnitude of the negative skewness increases by about $0.4\%$, while at $\zeta=1$, after the change of sign, the positive skewness is reduced by about $14\%$. The largest gravitational change in the table is about $1.7\%$ of the largest magnitude of the zero-gravity skewness ($\zeta=0.05$). A relative change at a given time is not meaningful when the zero-gravity skewness approaches zero. These estimates refer to the leading hydrodynamic approximation and expansion in $r/a$ in Eq.~\eqref{eq:fe-total-skewness}, with $\sigma\ll r$, $\delta\ll\ell_0\ll1$, $\lambda\ll1$, $\mathrm{Re}\ll1$ and bounded $\zeta$.

\subsection{Independent initial-time check}
The leading initial-time gravitational correction can also be derived directly with $\epsilon_R=1$ and fixed regularization, starting from the smooth deterministic initial concentration $f(\vct x)=c(\vct x,0)$ of Eq.~\eqref{eq:sphere-initial}, with $\tau>0$. For the time derivatives below we take the initial profile to be smooth also at the origin (the exponentially small cusp of the radial error function may be smoothed there). In this subsection $C_{pq}$ and $C_{123}$ denote the connected cumulants at $\epsilon_R=1$. Write
\begin{align*}
 \Pi_{pq}&=R_{ij}(\vct x_p-\vct x_q)\partial_{p,i}f_p\partial_{q,j}f_q,\\
 \dot f_g&=-\vct u[f]\cdot\nabla f,\\
 A_p^g F&=-\vct u[f](\vct x_p)\cdot\nabla_p F\nonumber\\
 &\quad-\partial_{p,i} f_p\int d^3y\,\mathcal G_{\sigma,i}(\vct x_p-\vct y)
 F(\ldots,\vct y,\ldots).
\end{align*}
Let $Q^{\rm th}[f,C]$ and $Q^{\rm b}[C]$ denote the thermal and quadratic buoyancy sources above with $\overline c^{[0]}=f$ and pair correlation $C$; $Q^{\rm th}$ is bilinear in its arguments, whereas $Q^{\rm b}$ is quadratic in $C$ and linear in gravity. Define
\begin{align*}
 L_{123}&=Q^{\rm th}[f,\Pi]_{123},\\
 H_{pq}&=(A_p^g+A_q^g)\Pi_{pq}
 +R_{ij}(\vct x_p-\vct x_q)(\partial_{p,i}\dot f_{g,p}\partial_{q,j}f_q\\
 &+\partial_{p,i}f_p\partial_{q,j}\dot f_{g,q}),\\
 J_{123}&=\tfrac12\sum_p A_p^g L_{123}+\tfrac12 Q^{\rm th}[f,H]_{123}
 +Q^{\rm th}[\dot f_g,\Pi]_{123}\\
 &+Q^{\rm b}[\Pi]_{123}.
\end{align*}
At $t=0$ the exact mean derivative differs from its zero-gravity value by $\dot f_g$, since the term involving the pair correlation $C$ vanishes initially. For a deterministic initial condition the leading fluctuations are Gaussian and of order $t^{1/2}$; the third and connected fourth cumulants begin at orders $t^2$ and $t^3$, respectively. The operator from the mixed spatial derivatives of thermal advection $\sum_{p<q}R_{ij}(\vct x_p-\vct x_q)\partial_{p,i}\partial_{q,j}$ must be retained in the exact moment equations, but its contribution cancels in the differences of the time coefficients computed here. Differentiating the exact centered moment equations at the initial time gives
\begin{align*}
 C_{pq}(t)&=t\Pi_{pq}+O(t^2),\\
 C_{123}(t)&=\tfrac12t^2 L_{123}+O(t^3),\\
 C_{pq}(t;\vct g)-C_{pq}(t;0)&=\tfrac12t^2H_{pq}+O(t^3),\\
 C_{123}(t;\vct g)-C_{123}(t;0)&=\tfrac13t^3J_{123}+O(t^4).
\end{align*}
In particular the connected fourth cumulant enters the third-cumulant time derivative through the quadratic buoyancy term only at order $t^3$. The gravitational correction to the mean due to the term involving the pair correlation $C$ starts at order $t^2$ without entering these coefficients. The resulting leading gravitational change of the skewness, for fixed distinct points with $\Pi_{pq}>0$, is

\begin{eqnarray}\nonumber
 &&\mathcal S_{123}(t;\vct g)-\mathcal S_{123}(t;0)
=\frac{t^{3/2}}{(\Pi_{12}\Pi_{13}\Pi_{23})^{1/2}}\\\nonumber
&&\qquad\qquad\times
 \left[\frac{J_{123}}{3}-\frac{L_{123}}8
 \left(\frac{H_{12}}{\Pi_{12}}+\frac{H_{13}}{\Pi_{13}}+\frac{H_{23}}{\Pi_{23}}\right)\right]\\\label{eq:fe-short-skewness}
 &&\qquad\qquad+O(t^{5/2}).
\end{eqnarray}

All quantities in this coefficient are evaluated at the initial profile. In particular, $Q^{\rm b}[\Pi]$ contains the Stokes convolution $V_i^\Pi(p,q)=\int \mathcal G_{\sigma,i}(\vct x_p-\vct y)\Pi_{yq}\,d^3y$, the coefficient of $t$ in the Stokes convolution of the pair correlation at $\epsilon_R=1$. For an equilateral triangle at the pole, $\Pi_{pq}=\Pi$ and $H_{pq}=H$, so the bracket in Eq.~\eqref{eq:fe-short-skewness} reduces to $J_{123}/3-3L_{123}H/(8\Pi)$. Neither an expansion in $\epsilon_R$ nor the assumption $\mathrm{Ra}_a\ll1$ is needed for the initial-time coefficient at fixed regularization. It is linear in gravity because only one buoyancy term can enter at the indicated time order. This result pertains to fixed observation points; a translating triangle requires the additional change from translating the leading zero-gravity skewness. The following initial-time coefficients are evaluated in the Oseen approximation.

\subsubsection{Evaluation of the initial-time coefficients}
For a tangential equilateral triangle initially centered at the unstable pole $a\widehat{\vct z}$, take $\beta\vct g$ along $+\widehat{\vct z}$ and use length, time and concentration units $a$, $a^2/D$ and $c_0$, respectively. Denote the resulting elapsed time by $\theta=Dt/a^2$ and the initial layer thickness in units of $a$ by $\ell_0=\sqrt{D\tau}/a$. In this subsection all positions and distances inside the coefficient integrals are dimensionless. The initial profile is $f(q)=\tfrac12\operatorname{erfc}[(q-1)/(2\ell_0)]$, $q=|\vct x|$. In the reversible limit and for distances large compared with the molecular length $\sigma$, the two kernels in dimensionless units are
\begin{align*}
 R_{ij}(a\vct d)/D&\simeq\frac{3\sigma}{2a}\frac{\delta_{ij}+\hat d_i\hat d_j}{d},\\
 \frac{a^3c_0}{D/a}\mathcal G_{\sigma,i}(a\vct d)&\simeq\frac{\mathrm{Ra}_a}{8\pi}\frac{\delta_{iz}+\hat d_i\hat d_z}{d}.
\end{align*}
In the first line $R_{ij}$ is evaluated at physical separation $a\vct d$. Each term in $L$ contains two factors of $R$ and each term in $J$ contains two factors of $R$ and one of $\vct{\mathcal G}_\sigma$, including the factor in $\vct u[f]$. Accordingly the coefficients can be evaluated with $3\sigma/(2a)$ and $\mathrm{Ra}_a$ factored out of the kernels. We denote the quantities evaluated using the kernels with these prefactors removed by tildes, and write the two leading coefficients of interest as
\begin{align*}
 \mathcal S_{123}(t;0)&\simeq\left(\frac{3\sigma}{2a}\right)^{1/2}s_0\theta^{1/2},\\
 \Delta\mathcal S_{123}(t)&\simeq\left(\frac{3\sigma}{2a}\right)^{1/2}\mathrm{Ra}_a s_g\theta^{3/2}.
\end{align*}
The gravitational correction changes sign when $\beta\vct g$ is reversed. The Oseen approximation to the coefficient is taken after deriving the initial-time expansion with the regularization at separations of order $\sigma$ held fixed. For distinct vertices the convolutions below, including their first spatial derivatives, have locally integrable singularities in three dimensions. Their integrands contain gradients of the initial profile and decay rapidly outside the blob. This yields finite coefficients in the Oseen approximation.

The initial velocity is given by the radial integrals for $U_1(q)$ and $U_2(q)$ above, and $\widetilde{\dot f}_g=-f'(q)[U_1(q)+U_2(q)]n_z$.

Separate $A_p^g$ into the mean-advection part $A_{p,u}^g F=-\vct u[f](\vct x_p)\cdot\nabla_p F$ and the linear buoyancy part $A_{p,{\rm b}}^g F=-\partial_{p,i}f_p\int \mathcal G_{\sigma,i} F$. In the same notation $H=H_u+H_{\rm b}$, where $H_u$ includes the two terms containing $\dot f_g$, and
\begin{align*}
 H_{{\rm b},pq}={}&-\nabla_p f_p\cdot\vct V^\Pi(p,q)
 -\nabla_q f_q\cdot\vct V^\Pi(q,p),\\
 \vct V^\Pi(p,q)={}&\int d^3y\,\vct{\mathcal G}_\sigma(\vct x_p-\vct y)\Pi_{yq}.
\end{align*}
The terms containing the Stokes convolution in the initial-time coefficient are therefore $H_{\rm b}$, its first spatial derivatives, $Q^{\rm b}[\Pi]$, and $\sum_p A_{p,{\rm b}}^gL$. These require only three-dimensional integrals over a single integration point each. For example, writing $\vct G_p=\nabla_p f_p$ and $\mathsf H_p=\nabla_p\nabla_p f_p$, one has
\begin{widetext}
\begin{align*}
 \nabla_p H_{{\rm b},pq}={}&-\mathsf H_p\vct V^\Pi(p,q)\nonumber\\
 &-\int d^3y\,\left\{\left[\nabla_p(\vct G_p\cdot\vct{\mathcal G}_\sigma(\vct x_p-\vct y))\right]_{\vct G_p\,\mathrm{fixed}} \Pi_{yq}
 +[\vct G_q\cdot\vct{\mathcal G}_\sigma(\vct x_q-\vct y)]\nabla_p \Pi_{py}\right\},\\
 \sum_p A_{p,{\rm b}}^g L={}&-3\vct G_1\cdot\int d^3y\,\vct{\mathcal G}_\sigma(\vct x_1-\vct y)L(\vct y,\vct x_2,\vct x_3),\\
 Q^{\rm b}[\Pi]={}&-6\vct V^\Pi(1,2)\cdot\nabla_1 \Pi_{13}.
\end{align*}
\end{widetext}
The last two equalities use the symmetry of the equilateral triangle at the pole.  The skewness coefficient, including the change in the pair correlations in its denominator, splits as $s_g=s_{g,u}+s_{g,{\rm b}}$, with
\begin{widetext}
\begin{align*}
 s_0&=\frac{\widetilde L}{2\widetilde \Pi^{3/2}},\\
 s_{g,u}&=\frac{1}{\widetilde \Pi^{3/2}}\left[\frac{\tfrac12\sum_p\widetilde A_{p,u}^g\widetilde L+\tfrac12\widetilde Q^{\rm th}[f,\widetilde H_u]+\widetilde Q^{\rm th}[\widetilde{\dot f}_g,\widetilde \Pi]}3-\frac{3\widetilde L\widetilde H_u}{8\widetilde \Pi}\right],\\
 s_{g,{\rm b}}&=\frac{1}{\widetilde \Pi^{3/2}}\left[\frac{\tfrac12\sum_p\widetilde A_{p,{\rm b}}^g\widetilde L+\tfrac12\widetilde Q^{\rm th}[f,\widetilde H_{\rm b}]+\widetilde Q^{\rm b}[\widetilde \Pi]}3-\frac{3\widetilde L\widetilde H_{\rm b}}{8\widetilde \Pi}\right].
\end{align*}
\end{widetext}
Here all quantities carrying tildes are computed with kernels with these prefactors removed, and $\widetilde \Pi$ and $\widetilde H$ are the common pair coefficients for the three pairs. No space-time evolution of the pair or third cumulant is required for these coefficients.

As a first example take $r/a=0.05$, $\ell_0=0.1$, with vertices $\vct x_p=(r/(a\sqrt{3})\cos\phi_p,r/(a\sqrt{3})\sin\phi_p,1)$ and $\phi_p=2\pi(p-1)/3$. We evaluate the radial velocity integrals and the three-dimensional initial-time convolutions by deterministic quadrature. To handle the Oseen singularities, partition each integral with the weights
\[
 w_p(\vct y)=\frac{|\vct y-\vct x_p|^{-4}}{\sum_q|\vct y-\vct x_q|^{-4}},
\]
use spherical coordinates about vertex $p$ in its weighted integral, and transform the radial distance as $d=d_0(e^{\alpha v}-1)$, $0\le v\le1$, $d_0=(r/a)/4$, $\alpha=\log(1+d_{\max}/d_0)$. We use $d_{\max}=|\vct x_1|+1+13\ell_0$, beyond which the integrands are exponentially small; the negligible cusp at the origin of the error-function radial profile is left as written in the numerical integrals. Gauss--Legendre quadrature with $n$ nodes in $v$ and in the polar cosine and $2n$ equally spaced azimuthal nodes gives the following convergence for the contribution $s_{g,{\rm b}}$, including the terms from the denominator and from the quadratic buoyancy source:
\[
\begin{array}{c|rr}
 n&s_{g,{\rm b}}&\widetilde Q^{\rm b}[\widetilde \Pi]/(3\widetilde \Pi^{3/2})\\\hline
 24&0.1925&-0.003990\\
 36&0.1931&-0.003829\\
 48&0.1929&-0.003848\\
 72&0.1929&-0.003848
\end{array}
\]
Changing the weights to inverse sixth powers, the radial scale to $(r/a)/2$ and the azimuthal offset, with $n=96$, gives the same values as $n=72$ to the displayed precision. The Stokes convolution is
\begin{equation}
 \widetilde{\vct V}^{\Pi}(1,2)\simeq(4.92\times10^{-4},-6.51\times10^{-3},1.72).
\end{equation}
The vector for pair $(1,3)$ has the opposite $y$ component. We obtain $\widetilde \Pi\simeq159$, $\widetilde L\simeq-1.25\times10^4$, $\widetilde H_u\simeq53.6$, $\widetilde H_{\rm b}\simeq9.68$ and $\widetilde Q^{\rm b}[\widetilde \Pi]\simeq-23.1$. The contributions to $s_{g,{\rm b}}$ from propagation, the thermal source through $H_{\rm b}$, the quadratic buoyancy term, and the normalization are, respectively, $0.0423$, $0.0120$, $-0.00385$ and $0.142$. For fixed points the resulting coefficients are
\begin{align*}
 s_0&\simeq-3.11,\qquad s_{g,u}\simeq-184.732,\nonumber\\
 s_{g,{\rm b}}&\simeq0.193,\qquad s_g\simeq-184.539.
\end{align*}
The much larger absolute value of $s_{g,u}$ arises principally from translation of the blob. To distinguish translation, consider the triangle with all vertices shifted by $\vct u[f](a\widehat{\vct z})t$ in the calculation with gravity, with the corresponding triangle fixed in the calculation without gravity. The leading change due to this shift is obtained by differentiating the initial-time coefficient $s_0(\vct x_1,\vct x_2,\vct x_3)$:
$$
 s_g^{\rm tr}=s_g+\widetilde u_z[f](\widehat{\vct z})\sum_p\partial_{p,z}s_0.
$$
The dimensionless local initial speed is $\widetilde u_z[f](\widehat{\vct z})\simeq0.274$ and the shift contribution to $s_g$ is $184.439$. The cancellation is evaluated before rounding. Hence in the frame translating at this specified initial local speed,
\begin{align*}
 s_{g,u}^{\rm tr}&\simeq-0.293,\\
 s_g^{\rm tr}&\simeq-0.101.
\end{align*}
The contributions from the nonuniform mean flow and from linear and quadratic buoyancy are of comparable magnitude and opposite sign. Omitting all terms involving linear or quadratic buoyancy would change the resulting coefficient significantly. The quadratic term alone contributes $-0.00385$ to this coefficient. As checks on the local derivatives, direct centered differences of the exact radial-integral formulas agree with differentiation of the expressions for $\Pi$, $L$ and $H_u$ to relative errors below $2\times10^{-9}$ at the stated triangle, replacing the initial flow by a constant translation cancels its contribution to $s_g^{\rm tr}$ to numerical precision, and reducing the triangle side to $r/a=0.005$ at the same $\ell_0$ gives $s_0\sqrt{3r/(2a)}\simeq-0.918$, consistent with the $-0.92$ coefficient in Eq.~\eqref{eq:app-curvature-short}.

For the liquid parameters of Table~\ref{tab:fe-skewness}, the triangle in this initial-time example has side $10\,\mu\mathrm m$. The initial relative rates $\lim_{t\to0}(\Delta\mathcal S_{123}/\mathcal S_{123}^{(0)})/t$ are $116\,\mathrm{s^{-1}}$ for fixed points and $0.063\,\mathrm{s^{-1}}$ for the translating triangle. The difference is due to the displacement of the mean profile. 

The connection with the finite-time expansion in $r/a$ follows from $\zeta=\theta/\delta^2$ and the short-time limits of the coefficients. In the notation of this subsection,
\begin{align*}
 s_{g,u}^{\rm tr}\sqrt\delta&\longrightarrow B_0/16+5B_1/2,\nonumber\\
 s_{g,{\rm b}}/\sqrt\delta&\longrightarrow |f'(1)|\left(-\frac32v_x-\frac94v_y+\frac98v_0\right)
\end{align*}
as $\delta\to0$, giving $-0.0788$ and $1.01$, respectively, at $\ell_0=0.1$. Direct evaluation of the initial-time integrals over the spherical concentration profile gives, at $\delta=0.025$ and $0.0125$, respectively, $s_{g,u}^{\rm tr}\sqrt\delta\simeq-0.0755,-0.0780$ and $s_{g,{\rm b}}/\sqrt\delta\simeq0.925,0.962$. These provide checks of the signs and dependence on $r/a$ of the finite-time coefficients; the quadratures of the Stokes integrals at smaller $r/a$ have lower numerical accuracy than the $\delta=0.05$ example. The finite-time result is given by Eq.~\eqref{eq:fe-total-skewness}.

\bibliography{GCF}

\end{document}